\documentclass[journal]{IEEEtran}
\usepackage[T1]{fontenc}
\usepackage[utf8]{inputenc}
\usepackage{textcomp}
\usepackage{cite}
\usepackage{amsmath,amssymb}
\usepackage{graphicx}
\usepackage{booktabs,array,multirow,tabularx,makecell}
\usepackage[table]{xcolor}
\usepackage{tikz}
\usepackage{url}
\usepackage[hidelinks]{hyperref}
\usepackage{placeins}  
\graphicspath{{figs/}}
\newcommand{\NRows}{434}
\newcommand{\NSearchRows}{302}
\newcommand{\NCore}{269}
\newcommand{\NCoreFT}{151}
\DeclareRobustCommand{\cF}{\tikz[baseline=-0.6ex]\fill (0,0) circle (0.6ex);}
\DeclareRobustCommand{\cH}{\tikz[baseline=-0.6ex]{\draw (0,0) circle (0.6ex);\fill (0,0) -- (90:0.6ex) arc (90:270:0.6ex) -- cycle;}}
\DeclareRobustCommand{\cN}{\tikz[baseline=-0.6ex]\draw (0,0) circle (0.6ex);}

\newcommand{\pth}[2]{#1$\to$#2}

\makeatletter
\newcommand{\secmark}[1]{\leavevmode\pdfsavepos\write\@auxout{\string\secpos{#1}{\thepage}{\the\pdflastxpos}{\the\pdflastypos}}}
\newcommand{\secpos}[4]{}
\newcommand{\ftop}[2]{\pdfsavepos\write\@auxout{\string\fpos{top}{#1}{#2}{\thepage}{\the\pdflastxpos}{\the\pdflastypos}}}
\newcommand{\fbot}[1]{\pdfsavepos\write\@auxout{\string\fpos{bot}{#1}{0}{\thepage}{\the\pdflastxpos}{\the\pdflastypos}}}
\newcommand{\fpos}[6]{}
\AtBeginDocument{\write\@auxout{\string\pagegeom{\the\paperheight}{\the\textheight}{\the\topmargin}{\the\headheight}{\the\headsep}{\the\voffset}{\the\paperwidth}}}
\newcommand{\pagegeom}[7]{}
\makeatother

\begin{document}
\title{On the Spectrum Coexistence of High-Altitude Platform
Stations-based Networks}
\author{Changhao~He,~\IEEEmembership{Graduate Student Member,~IEEE,} Ahmed~M.~Eltawil,~\IEEEmembership{Senior Member,~IEEE,} and Mohamed-Slim~Alouini,~\IEEEmembership{Fellow,~IEEE}%
\thanks{The authors are with the Computer, Electrical and Mathematical Sciences and Engineering (CEMSE) Division,
King Abdullah University of Science and Technology (KAUST), Thuwal 23955-6900, Saudi Arabia (e-mail: changhao.he@kaust.edu.sa; ahmed.eltawil@kaust.edu.sa; slim.alouini@kaust.edu.sa).}}
\markboth{IEEE Communications Surveys \& Tutorials}{He \MakeLowercase{\textit{et al.}}: Spectrum Coexistence of High-Altitude Platform Stations}
\maketitle

\footnote{This is an extended version of the paper submitted to IEEE Communications Surveys \& Tutorials, serving as its companion technical report.}

\begin{abstract}
High-altitude platform stations (HAPSs) operate in bands shared with terrestrial, satellite, and other aerial
systems. The access and feeder links of HAPSs create interference relationships that differ from those of terrestrial
or satellite networks alone in terms of victim receiver, geometry, and aggregation. This article surveys the spectrum
coexistence of HAPSs as a single problem. It first defines the HAPS systems, bands, and regulatory conditions, along
with a common interference representation, protection criteria, and evaluation methods that apply to every scenario. Four scenario
groups are then reviewed on a common basis, namely access links with terrestrial mobile and fixed systems, feeder links
with terrestrial systems, spectrum coexistence with satellite services, and inter- and intraplatform interference. In each group,
the dominant interference paths are identified based on the transmitter, victim receiver, and wanted link,
and the sharing mechanisms are compared based on the information, control authority, and cost they require as well as on
their reported gains. A cross-scenario comparison yields design guidelines in which deployment planning sets the
basic coupling, operational control handles state variation, and coordination depth is based on the information
and hardware actually available. A case study compares how the rules that protect geostationary-satellite-orbit (GSO) networks constrain HAPS
and non-GSO satellite systems across bands and in a shared band. We conclude by discussing open problems in two-way aggregate interference, joint access--feeder design, robust and
multioperator coordination, constraint-aware learning, hardware limits, and comparable validation.
\end{abstract}
\section{Introduction}\label{sec:intro}

\subsection{Motivation and Background}
\label{sec:intro-motivation}

\begin{figure*}[!tp]
\centering
\includegraphics[width=\textwidth]{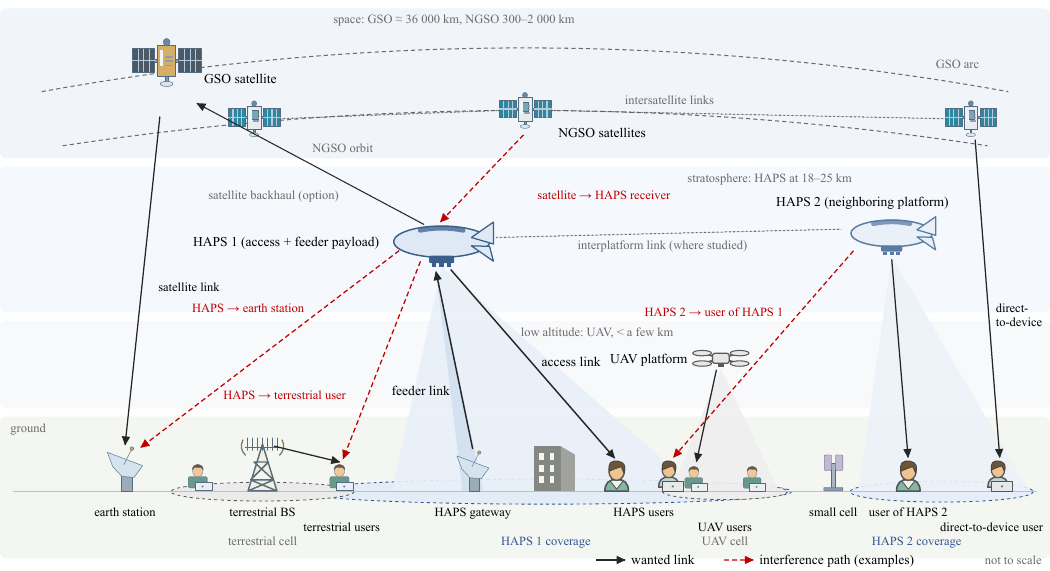}
\caption{HAPSs in a multilayer network (not to scale). A platform at 18--25 km serves users over the access link and reaches the core network over the feeder link to a ground gateway, with satellite backhaul as an architectural option. The bands of such a platform are shared with terrestrial mobile and fixed systems present below, GSO and non-GSO satellite systems present above and their earth stations present below, and neighboring platforms. Meanwhile, UAV and terrestrial cells operate underneath. Solid lines denote wanted links, and dashed red lines represent exemplary interference paths reviewed in Sections IV--VII. GSO: geostationary-satellite orbit; NGSO: nongeostationary-satellite orbit; UAV: unmanned aerial vehicle; BS: base station.}
\label{fig:overview}
\end{figure*}

High-altitude platform stations (HAPSs) in the stratosphere have been explored as infrastructure for wide-area coverage, terrestrial capacity supplementation, remote and hard-to-reach area connection, and post-disaster service restoration~\cite{V3,V4,A35,A73}. When the platform carries an International Mobile Telecommunications (IMT) base station (HIBS), it serves compatible user equipment directly~\cite{V5,R25}. In a gateway-connected HAPS architecture, the delivery of these services relies on two interrelated links: the access link between the platform and its users and the feeder link between the platform and ground gateways, through which traffic reaches the core network~\cite{R46,R3} (Fig.~\ref{fig:overview}). Both links determine the end-to-end service capability of a HAPS, and both operate in spectrum that is already in use. HIBSs operate in terrestrial IMT bands under conditions protecting IMT and other services in neighboring territories~\cite{R7,R25}. Meanwhile, the fixed service bands identified for HAPS gateway and terminal links are shared with terrestrial fixed links and satellite services, with each band having its own set of protected services~\cite{R6,B3,V24}. The specific bands and conditions are reviewed in Section II.

Spectrum coexistence is an entry condition that bounds what a HAPS can deliver. HAPSs are late entrants into bands whose incumbents, including terrestrial IMT and fixed links and the earth stations of geostationary fixed-satellite networks, hold prior allocations. The identifications grant HAPSs access on terms that protect these incumbents, as exemplified by per-platform power flux-density (pfd) masks on other administrations' territory, aggregate limits toward the geostationary arc, transmission- or reception-only subbands, and, in several bands, no claim to protection from the services already present~\cite{R22,R6,R36}. These terms are not a formality: the permitted emission toward a protected receiver sets the power a platform may radiate and hence the signal quality and capacity it can offer. Thus, a sharing condition is also a service limit. The same bands are sought by other entrants. Nongeostationary satellite constellations and satellite direct-to-device systems serve overlapping user populations under their own protection conditions. The agenda of the 2027 World Radiocommunication Conference (WRC-27) includes items on the fixed-satellite use of 37.5--42.5 and 47.2--50.2 GHz and on earth stations in motion operating at 47.2--50.2 GHz that overlap with the 38 and 47 GHz HAPS bands~\cite{R11}. Meanwhile, satellite downlinks into HIBS receivers are under study in the ITU Radiocommunication Sector (ITU-R)~\cite{S57}. The service a HAPS can deliver compared to that delivered by such systems depends on the conditions each is granted in the same band. Given that a revision of one entrant's limits changes this relation, comparisons are meaningful only when made on a common band and under the applicable rules of each system, a point addressed in the case study of Section IX. Thus, spectrum coexistence analysis determines not only whether a deployment is admissible but also how much service it can provide and how this service compares with those of the alternatives.

The coverage and propagation characteristics of HAPSs make their spectrum coexistence spatially asymmetric: the region in which interference must be assessed differs from the region the platform serves. A platform at about 20 km altitude with near-line-of-sight paths serves an area of tens of kilometers in radius, whereas the region relevant to interference protection can be much larger. For one HAPS next to a 2.6-GHz terrestrial network, the required cochannel separation ranged from 60 to 185 km depending on the duplexing synchronization and protection criterion~\cite{A62}. Further, the cross-border protection of terrestrial IMT is specified through per-platform pfd limits~\cite{A107,R25}. In the reverse direction, the platform receiver collects the aggregate of terrestrial emissions over a wide area, weighted by its antenna pattern and traffic activity. In one 2-GHz trial, uplink interference from terrestrial user equipment measured at 20 km altitude was about 18.5 dB above the noise floor in an urban area~\cite{A9}. Spectrum coexistence analysis must encompass both the effect of HAPSs on other systems and the limits that external interference places on HAPS links, with the realized interference depending on antenna directivity, transmit power, propagation environment, and traffic activity~\cite{A8,A70}. As the number of platforms, beams, and gateways increases, frequency reuse introduces interference coupling between platforms~\cite{O2,A32,O6}, between beams of one platform~\cite{A53,N4}, and between gateways sharing a feeder frequency~\cite{R46,N1}. Consequently, the protection condition of a single link and the resource allocation of the whole network become interdependent.

In this domain, the sharing and compatibility studies of the ITU-R and 3GPP~\cite{A10,R12,B3,R33} provide the foundation of spectrum coexistence design, although network operation further requires coordinating frequency, time, power, and spatial resources across links and systems. Reported schemes range from coordinated nulling with terrestrial scheduling~\cite{A18} and protected subbands~\cite{A33} to reversed duplexing~\cite{A36} and joint power--subcarrier allocation~\cite{A61}. These mechanisms must satisfy the applicable protection requirements while balancing HAPS coverage, capacity, and link availability. Nulling toward terrestrial base stations (BSs) can reduce HAPS coverage in the affected directions, motivating the adoption of schemes that relax the nulls on selected resources~\cite{A52}. Cell design under an interference constraint trades user coverage against area coverage~\cite{A57}. Implementation also depends on the available channel and position information~\cite{A28}, the scope for cross-system coordination~\cite{A25,A34,V3}, and computational and signaling costs. Compact parameter exchange and local coordination can reduce the amount of information that must be shared between systems~\cite{A21,A38}. These considerations motivate a unified review of HAPS spectrum coexistence scenarios, interference mechanisms, protection requirements, and coordination methods.

\subsection{What Makes the Spectrum Coexistence of HAPSs Distinctive?}
\label{sec:intro-distinct}

The spectrum coexistence of HAPSs is governed by the interaction among three features: the geometry of a deployment at stratospheric altitude, which gives near-line-of-sight paths to receivers over a wide area; the access and feeder links carried by one platform; and the heterogeneity of the neighboring systems. These features influence both the interference experienced by different receivers and the extent to which the systems involved can coordinate to manage it, through the information they can share and the resources they can control. Six characteristics follow.

An airborne receiver and a ground receiver see different regions, different blockage conditions, and different antenna orientations. In access-link coexistence, a small number of platforms may affect many terrestrial receivers, while each platform receiver may be exposed to transmissions from numerous ground terminals whose activity follows user traffic~\cite{A59,A9}. Compliance in one direction does not establish compliance in the reverse direction. Each coexistence scenario needs its interference source, victim receiver and link direction stated explicitly, with protection conditions established separately for each.

The geometry also depends on whether the receiver serves an access or a feeder function. The access link faces dispersed users whose positions, activity and demand change over time, while the feeder link connects the platform to a small number of gateways whose sites and antennas can be planned and which carry the aggregated access traffic~\cite{R46,R3}. The two links differ in directivity, deployment control, load structure, and availability requirements. Because both support the end-to-end service, a protection or resource limit on one link constrains what the other can deliver. Their distinct characteristics should be represented explicitly, while their coupling is assessed at the end-to-end service level.

Individually weak interferers can collectively determine whether a receiver's protection requirement is met. The aggregate depends on the number and spatial distribution of transmitters, their activity, and the beams at both ends~\cite{B19,A35}. Shared scheduling and correlated traffic can make interference contributions statistically dependent, so independence cannot always be assumed. Aggregate interference must be evaluated at the relevant scale, from simultaneous user or beam transmissions to multigateway and multiplatform deployments~\cite{O6,A53,N1}, so that single-entry and aggregate protection are distinguished, with the statistical time window and spatial extent made explicit.

The relevant interference sources and protection criteria also vary with the coexisting service. HAPS coexist with terrestrial mobile, terrestrial fixed, satellite, and other HAPS systems, whose receivers differ in location, antenna characteristics, bandwidth, service requirements, and protection criteria~\cite{B3,S23,O7}. Measures designed for a few known fixed receivers may require substantial adaptation when protection involves many distributed, active terminals~\cite{B30,A107}. Applicable protection requirements depend on the frequency band and the services involved~\cite{R25,V24}.

Coexistence decisions operate over different timescales, even when the applicable protection requirements remain unchanged. Band selection, gateway siting, and antenna configuration are deployment-stage choices; network configuration and load distribution are adjusted operationally; beam, power, and time--frequency allocation may be controlled on a faster cycle~\cite{A13,A18,A39,V77}. Deployment-stage decisions bound the feasible space of operational coordination, and fast coordination cannot arbitrarily compensate for limits set at deployment. Effective coordination requires matching the update rate to the dynamics of the controlled variables and the delay of the information available.

Coordination is bounded not only by update rate but by whether the parties can share information, change resource allocations, or execute joint decisions. A common operator generally offers greater scope for joint scheduling and information exchange, although practical interfaces and transport constraints still limit coordination; across systems or operators, only limited position, load, interference, or resource information may be available. Feasible coordination also depends on operational authority, disclosure constraints, interface support, and signaling cost. The literature accordingly spans centralized joint optimization~\cite{A25}, distributed optimization on local channel information~\cite{A38}, autonomous decentralized decisions~\cite{A34}, and compressed parameter exchange between systems~\cite{A21}, which are approaches with different information and control requirements. Any coordination method should be assessed by its performance target, its information requirement, and its control scope together.

Together, these characteristics link interference modeling to the information and control available in each deployment. They provide a common basis for comparing coexistence scenarios and assessing the applicability of coordination mechanisms.

\subsection{Scope and Boundaries}
\label{sec:intro-scope}

This survey addresses interference arising from cochannel, partially overlapping, or adjacent-channel operation involving HAPS access and feeder links, including interplatform spectrum coexistence and intraplatform spectrum reuse. Within this definition, we cover compatibility analysis, affected-service protection, and spectrum-sharing mechanisms. Network interconnection, coverage complementarity, or service cooperation between HAPSs and other systems does not by itself constitute spectrum coexistence in the present context, and such works are cited only where they pertain to an interference relationship.

The review is organized around four groups: access-link coexistence with terrestrial systems, feeder-link coexistence with terrestrial systems, coexistence with satellite services, and inter-HAPS coexistence together with intraplatform reuse. For intersystem coexistence, access and feeder identify the HAPS link role, whereas terrestrial, satellite, and other HAPS identify the coexisting system; the two dimensions are kept separate throughout. Studies involving satellite services are treated in the satellite group with their link role retained, and work spanning several scenarios is discussed under its principal interference relationship and cross-referenced elsewhere.

Coexistence between systems remains the central subject. Intraplatform reuse is included because it determines internal interference and resource allocation, and can also affect intersystem interference and the resources available for coordination. Work on the throughput of a single HAPS link, on generic beamforming, or on user scheduling without an explicit sharing or interference question is not treated as core material, and joint access--feeder designs are reviewed in depth only where they involve spectrum reuse, interference coupling, or protection constraints.

Three categories of supporting material complete the scope. Optical links are considered where RF/optical feeder architectures affect RF spectrum use or sharing requirements, without a full treatment of optical link technology. Coexistence methods developed for satellite--terrestrial, low-altitude UAV--terrestrial, or purely terrestrial systems are cited only where their applicability to HAPS is clear, with the conditions for transfer stated where the methods are discussed. Regulatory documents and standards are used to establish spectrum conditions, protected services, and technical constraints, with the focus on their implications for modeling and coordination design. This scope provides the basis for the comparison with existing surveys in the following subsection.

\subsection{Related Surveys and Positioning}
\label{sec:intro-related}

Existing surveys approach the spectrum coexistence of HAPSs from four directions. Broad surveys of HAPSs and nonterrestrial networks~\cite{V4,V15,V10,V57} present the identified HAPS bands using tables or figures and cite individual sharing or interference studies within sections discussing regulation, interference management, or open challenges. Reviews with substantive content on spectrum coexistence go further on particular links. One devotes a subsection to access-link coexistence with terrestrial systems, encompassing protection criteria, spectrum etiquettes, and separation distance, and highlights coordination between operators as a future direction~\cite{V3}. Another review~\cite{V24} dealt with the sharing conditions of the WRC-19 fixed service bands, with the thresholds applied to fixed, satellite, and passive services, and added its own compatibility analysis of a HIBS against terrestrial IMT. The spectrum-sharing survey of aerial and space networks~\cite{V7} provided a detailed list of HAPS fixed service bands and the systems sharing each band. Meanwhile, a recent review~\cite{V91} summarized methods of managing interference between HAPSs and terrestrial tiers. Magazine and industry overviews on HIBSs and terrestrial--HAPS--satellite integration~\cite{V5,V39,V11} have explained why spectrum coexistence is a precondition for deploying HIBSs and integrated terrestrial--HAPS--satellite networks and highlighted cross-border protection, dynamic sharing, or interlayer coordination as open issues. Program overviews from HAPS developers~\cite{V77,V75} and the HeliNet review~\cite{V90} have described frequency sharing with terrestrial systems, multigateway feeder links, and intraplatform reuse from a system-development perspective, the last with a cochannel interference model for spot-beam reuse.

Table~\ref{tab:surveys} compares these documents based on the scenarios and questions defined in Sections I-B and I-C. Collectively, they provide foundations for access-link coordination, spectrum regulation, and network architecture development. The sharing conditions and results pertaining to the WRC-19 fixed service bands are reviewed in~\cite{V24}; access-link coordination mechanisms are summarized in~\cite{V3,V75} and~\cite{V91}; intraplatform reuse is modeled in~\cite{V90}; multigateway feeder reuse is described in~\cite{V77}; and inter-HAPS interference studies are cited in~\cite{V57}. These contributions are, however, distributed across documents with different aims and, within the literature we examined, have not been brought into one comparison spanning access, feeder, satellite, and multiplatform scenarios. Feeder-link coexistence with terrestrial systems and HAPS--satellite spectrum coexistence are rarely distinguished by link role. The selected reviews provide a limited synthesis of the methods and results of the HIBS sharing and compatibility studies supporting WRC-23 agenda item 1.4. Coordination mechanisms are introduced within a single scenario rather than compared across scenarios against the available information and authority. Moreover, several of the documents closest to the subject predate the WRC-23 outcomes~\cite{V3,V24,V7,V5}.

The present survey builds on these foundations in three respects. First, it treats the four scenario groups defined in Section I-C within one framework organized by interference path and protection condition, linking the interference models and coordination mechanisms of the academic literature to the protection requirements and sharing conditions that apply in each case. Second, it reviews the methods and results of the sharing and compatibility studies underlying the HAPS identifications, including the WRC-23 outcomes. Third, it compares coordination mechanisms across scenarios in terms of their information requirements, operating timescales, and control scope, with a case study comparing the GSO protection rules that apply to HAPSs and to low Earth orbit (LEO) satellite systems. The organization of the remaining sections is detailed in Section I-E.

\begin{table*}[!tp]
\caption{Coverage of the spectrum coexistence of HAPSs in existing surveys and overviews}
\label{tab:surveys}
\centering\footnotesize
\setlength{\tabcolsep}{3pt}
\begin{tabular}{@{}lcccccccc@{}}
\toprule
Document & \multicolumn{2}{c}{HAPS--terrestrial} & HAPS-- & Inter- & Intra-HAPS & Spectrum & Sharing studies & Mechanism \\
\cmidrule(lr){2-3}
 & Access & Feeder & satellite & HAPS & reuse & regulation$^{a}$ & reviewed$^{b}$ & comparison$^{c}$ \\
\midrule
\multicolumn{9}{@{}l}{\textit{Broad HAPS and nonterrestrial-network surveys}}\\
Karabulut Kurt et al., 2021 \cite{V4}  & \cH & \cH & \cH & \cN & \cN & \cH & \cN & \cN \\
Svistunov et al., 2026 \cite{V15}      & \cH & \cH & \cH & \cN & \cH & \cN & \cN & \cN \\
Ahmad and Alouini, 2026 \cite{V10}     & \cH & \cH & \cH & \cN & \cN & \cF & \cN & \cN \\
Cao et al., 2026 \cite{V57}            & \cH & \cN & \cN & \cH & \cN & \cH & \cN & \cN \\
\multicolumn{9}{@{}l}{\textit{Reviews with substantive coexistence content}}\\
Arum et al., 2020 \cite{V3}            & \cF & \cH & \cH & \cN & \cN & \cH & \cN & \cN \\
Zhou et al., 2020 \cite{V24}           & \cF & \cF & \cF & \cN & \cN & \cF & \cF & \cN \\
Zhang et al., 2023 \cite{V7}           & \cH & \cH & \cH & \cN & \cN & \cH & \cN & \cN \\
Odekuoye et al., 2026 \cite{V91}       & \cF & \cN & \cN & \cN & \cN & \cH & \cN & \cN \\
\multicolumn{9}{@{}l}{\textit{Magazine and industry overviews}}\\
Euler et al., 2022 \cite{V5}           & \cH & \cN & \cN & \cN & \cN & \cH & \cN & \cN \\
Kuikel et al., 2025 \cite{V39}         & \cH & \cH & \cH & \cN & \cN & \cF & \cN & \cN \\
HAPS Alliance, 2026 \cite{V11}         & \cN & \cN & \cN & \cN & \cN & \cH & \cN & \cN \\
\multicolumn{9}{@{}l}{\textit{Program and project overviews}}\\
Thornton et al., 2001 \cite{V90}       & \cN & \cN & \cN & \cN & \cF & \cH & \cN & \cN \\
Nagate et al., 2021 \cite{V77}         & \cH & \cN & \cN & \cN & \cH & \cH & \cN & \cN \\
Nagate et al., 2025 \cite{V75}         & \cF & \cN & \cN & \cN & \cH & \cH & \cN & \cN \\
\midrule
\textbf{This survey}              & \cF & \cF & \cF & \cF & \cF & \cF & \cF & \cF \\
\bottomrule
\end{tabular}
\begin{flushleft}\scriptsize
\cF\ sustained, substantive discussion (models, methods, conditions, or results); \cH\ brief mention, band list, or a few cited studies; \cN\ not discussed. Ratings are our interpretation of each document.\\
$^{a}$ \cF\ when sharing conditions or protection limits are discussed; \cH\ when bands are only listed.\\
$^{b}$ Review of the methods or results of the ITU-R sharing and compatibility studies behind the identified bands. \cite{V4} cites these reports only for bandwidth requirements and \cite{V75} only for a propagation model; such a citation, without a review of the study methods or results, is not counted as coverage.\\
$^{c}$ \cF\ compares coordination mechanisms across more than one coexistence scenario; \cH\ compares mechanisms within one scenario, with their applicability, information requirements, or trade-offs; \cN\ mechanisms introduced without comparison, or absent.
\end{flushleft}
\end{table*}

\subsection{Contributions and Organization}
\label{sec:intro-contrib}

Building on the preceding comparison, this survey treats the spectrum coexistence of HAPSs as a single problem across terrestrial, satellite, and multiplatform scenarios and makes four contributions. First, it defines a taxonomy that classifies each study by HAPS link role, coexisting system, interference direction, and spectral relationship so that studies with different system assumptions become comparable. Second, it compares interference models and protection conditions across scenarios, relating the criteria of ITU-R sharing studies to the assumptions and constraints of academic work and keeping regulatory requirements, study assumptions, and performance metrics apart. Third, it compares sharing mechanisms based on the information, control authority, update timescale, and cost they require and not only based on their reported gains. Fourth, it draws design principles from these comparisons and identifies the open problems that result from specific limits of the reviewed work, including two-way aggregate interference, coordination among platforms and operators under limited information, and joint access--feeder coexistence under end-to-end service and protection constraints. A common finding is that the feasibility and gain of a sharing mechanism are jointly governed by the interference geometry, the protection requirement, the obtainable information, and the control authority held; hence, the same mechanism changes from feasible to infeasible and from profitable to costly as these conditions vary across the scenarios of Sections IV--VII (Fig.~\ref{fig:landscape}). The case study of Section IX isolates one of these factors, namely the protection requirement, and shows that it alone reverses the outcome between two systems with the same physics.

The literature was collected in October 2026 from IEEE Xplore, Google Scholar, OpenAlex, Semantic Scholar, Crossref, and arXiv; from the regional databases J-STAGE and CNKI; and from the document repositories of the ITU-R, 3GPP, and national regulators, followed by forward and backward citation tracing from nine seed studies. Each query combined a HAPS term (high-altitude platform, stratospheric platform, HAPS, or HIBS), a communication-context term, and one scenario-specific term set: terrestrial coexistence (terrestrial, IMT, cellular, or 5G together with spectrum sharing, coexistence, cochannel, compatibility, or interference); fixed service and feeder links (fixed service, gateway, feeder link, or backhaul, and the frequencies of the identified bands); satellite services (FSS, MSS, EESS, GSO, NGSO, or direct-to-device); multiple platforms or operators; frequency reuse within one system; regulation; and surveys. A study was included when it explicitly addressed interference, compatibility, protection requirements, or spectrum sharing concerning a HAPS access or feeder link; studies of association or resource allocation without an interference or sharing model, news releases, and documents without technical coexistence content were excluded. The literature matrix behind this survey holds \NRows{} records, of which \NSearchRows{} were obtained through the systematic search and the rest through citation tracing and regulatory sources. Among the \NCore{} coexistence studies in the four scenario groups, \NCoreFT{} were read in full. Studies read in full are distinguished from records screened at the abstract or bibliographic level, and quantitative results are quoted only from the former.

\begin{figure*}[!tp]
\centering
\includegraphics[width=\textwidth]{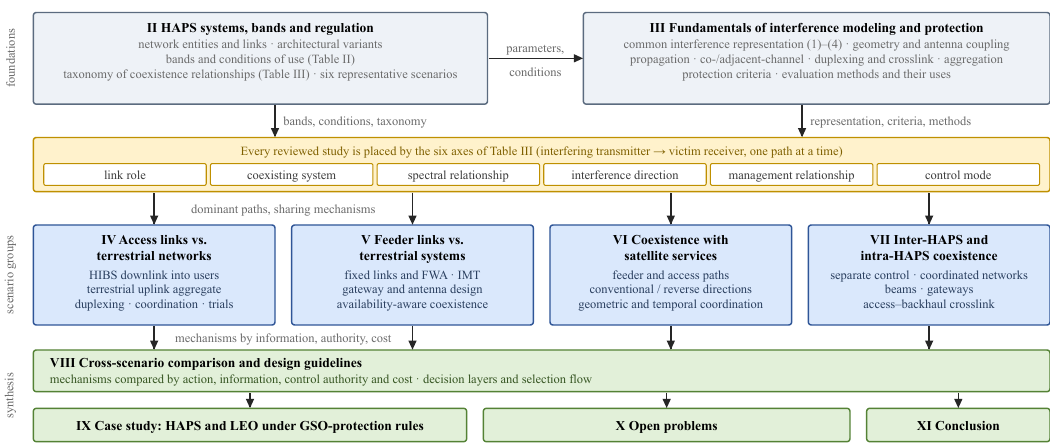}
\caption{Organization of this survey. Sections II and III provide the bands, conditions, interference representation, protection criteria, and evaluation methods shared by all scenarios; each reviewed study is placed according to the six axes of Table~\ref{tab:taxonomy}. Sections IV--VII review the four scenario groups on this common basis, and Section VIII compares their sharing mechanisms across scenarios and distills design guidelines, with subsequent sections presenting the case study, the open problems, and the conclusion. FWA: fixed wireless access; IMT: International Mobile Telecommunications; HIBS: HAPS as IMT base station; LEO: low Earth orbit; GSO: geostationary-satellite orbit.}
\label{fig:roadmap}
\end{figure*}

The remainder of the article follows the structure shown in Fig.~\ref{fig:roadmap}. Table~\ref{tab:acronyms} lists the acronyms used. Section II discusses the HAPS systems, bands, and regulatory framework, and Section III presents the spectrum coexistence fundamentals common to all scenarios. Sections IV--VII review the four scenario groups in turn: access links with terrestrial networks, feeder links with terrestrial systems, coexistence with satellite services, and inter-HAPS coexistence with intraplatform reuse. Section VIII compares sharing mechanisms across scenarios and provides design guidelines, Section IX presents the case study, Section X states the open problems, and Section XI concludes the article.

\section{HAPS Systems, Bands, and Regulation}\label{sec:reg}

The HAPS spectrum is defined by a set of band-specific WRC resolutions: fixed service bands identified between WRC-97 and WRC-19 and HIBS bands identified mainly during WRC-23. The conditions attached to each identification protect the stations of other administrations and the space and passive services, one platform at a time. Spectrum coexistence within a country is left to national rules, and the links between HAPSs and from HAPSs to satellites have no identified spectrum. This section introduces the systems and links to which these rules apply, traces the evolution of the rules, summarizes the conditions they impose and the aspects they leave open, and concludes with the ITU-R characteristics and 3GPP work that provide the parameters used in sharing studies.

\subsection{Network Entities and Link Definitions}
\label{sec:sys-entities}

A HAPS places a communication payload on a platform with a nominal fixed position in the stratosphere. Given that the platform determines the location of the payload and the way its antennas point, platform drift and attitude changes translate into coverage and beam-pointing variations~\cite{R3,R49}. The payload hosts two functions that are kept apart throughout: an access function, which transmits to and receives from users, and a feeder function, which transmits to and receives from ground gateways. Both may sit on the same platform and, in some designs, share antennas or a band~\cite{N4}, but they have different endpoints and link roles.

Several ground and space entities surround this payload. Access users, whether handsets served by a HIBS or fixed terminals served by a fixed service HAPS, obtain service through the access link; a terminal being fixed does not make it part of the feeder link~\cite{R47,R25}. Feeder gateways connect the HAPS to the terrestrial transport or core network and are distinguished from access terminals by function, not by location; several gateways may serve one platform on the same frequency~\cite{R46}. Terrestrial base stations and their users form the terrestrial mobile network, and either may act as interfering transmitter or victim receiver, so they are identified separately. Terrestrial fixed-link stations form point-to-point or point-to-multipoint links whose two ends and transmit directions are stated. Satellites and their earth stations form the space and ground segments of satellite systems; a satellite earth station and a HAPS feeder gateway are named separately even where co-located. Neighboring HAPSs, with their own users and gateways, form other HAPS systems under the same or a different operator and need not have any communication link to the HAPS under study.

Access and feeder links are defined by communication function and endpoints, and then by direction (Fig.~\ref{fig:overview}). In a gateway--HAPS--user architecture, network-to-user traffic traverses the feeder uplink and access downlink, whereas user-to-network traffic traverses the access uplink and feeder downlink. Link directions are specified separately for access and feeder links. Other links are named by their endpoints, such as a HAPS--HAPS link or a satellite-to-earth-station link.

%

Coexistence analysis distinguishes the wanted link, which carries information from a transmitter to its intended receiver, from an interference path, by which the same transmission reaches a receiver for which it is not intended. Interference is described as interfering transmitter $\to$ victim receiver, naming the link each serves: for example, a HAPS access-downlink transmitter $\to$ a terrestrial user receiving its own downlink. Interference between neighboring HAPSs does not imply a HAPS--HAPS communication link, and interference within one HAPS system is described by naming the beams, users, and gateways involved. The full classification of interference paths is given in Section III.

Coordination operates at three levels. Within one HAPS system, access and feeder resources may be managed on the platform, on the ground, or jointly, depending on the payload processing and the deployment of control functions~\cite{N4,R46}. Across HAPSs operated by the same operator, coordination may rely on common planning, shared control, or information exchange; the available mechanisms must be specified~\cite{R49,A32,A38}. Across operators or systems, coordination depends on agreed information sharing and resource constraints, while external transmitters generally remain outside the system's direct control~\cite{A21,A25,V3}. The control capability assumed by each scheme is stated as a condition when schemes are compared. The next subsection turns to the spectrum environment of each link and the sharing relationships it entails.

\subsection{Architectural Variants and Their Consequences for Coexistence}
\label{sec:sys-arch}

The entities of Section II-A can be deployed in several configurations, each of which changes the interference relationships and the receive-processing or coordination capability available to manage them. Four groups of differences recur in the reviewed literature.

Several platforms may introduce crossplatform interference on the access and feeder links and may contribute aggregate interference at one receiver~\cite{O6,A32}; whether they do depends on spectral overlap, simultaneous activity, and spatial coupling rather than on platform count alone~\cite{O7}. Simultaneous frequency reuse across multiple feeder links may create interference at HAPS or gateway receivers, depending on transmission directions and spatial isolation~\cite{R46,N1}. Joint processing can help separate intended streams and suppress interference~\cite{N1}.

Multibeam payloads can reuse frequencies across beams to raise resource utilization, while beam overlap and sidelobe leakage introduce interbeam interference; the reuse pattern and the set of simultaneously active beams determine both the internal and the external interference~\cite{A53,R49,R47}. Multiantenna transmission can shape the radiation toward served users and away from external victim receivers, within limits set by the number of controllable antenna dimensions, the RF architecture, and the channel information available~\cite{A17,A52}. Multiantenna reception can provide spatial suppression of uplink interference, and joint processing of several beams or users depends on the exchange of received signals or information, on synchronization, and on processing resources~\cite{N1}. Platform position and attitude changes alter beam pointing and interference coupling, potentially making previously acquired geometric or channel information outdated~\cite{R3}. Multibeam describes coverage and reuse; multiantenna describes spatial processing capability.

Two independent dimensions describe where signals are processed and where decisions are made. Transparent and regenerative payloads differ in their onboard processing functions~\cite{R21,O7}. Local interference handling depends on the implemented functions, processing resources, and available information. Regenerative processing does not by itself imply distributed control, and a transparent payload does not leave the platform without control functions. Centralized control coordinates multiplatform, multigateway, or multibeam resources within the controller's authority and information reach, at the cost of information aggregation, update delay, and control signaling; distributed control relies on local or limited exchanged information, so the content, update, and consistency of that exchange become the determining conditions~\cite{A25,A38,A34}.

An RF feeder link has its own interference relationships with cochannel or adjacent-channel systems, and where access and feeder share spectrum the cross-interference within the system must be identified~\cite{N4}. Optical feeder links have been studied for HAPSs~\cite{V19,V60}; in a hybrid RF/optical feeder, only the active RF feeder transmitters act as RF interference sources, while RF feeder receivers remain exposed to external interference whenever they operate, so the operating mode and any traffic redistribution between media change the RF interference state. Optical feeder links alter the RF interference relationships of the feeder segment; they do not remove the coexistence question on the access link.

When coexistence schemes are compared in later sections, each is characterized by its active transmitting nodes, its victim receivers and their processing capability, its payload function split, its coordination interfaces, and its feeder operating mode.

\subsection{Spectrum and Service Context}
\label{sec:reg-bands}\label{sec:protection}

\begin{figure*}[!tp]
\centering
\includegraphics[width=\textwidth]{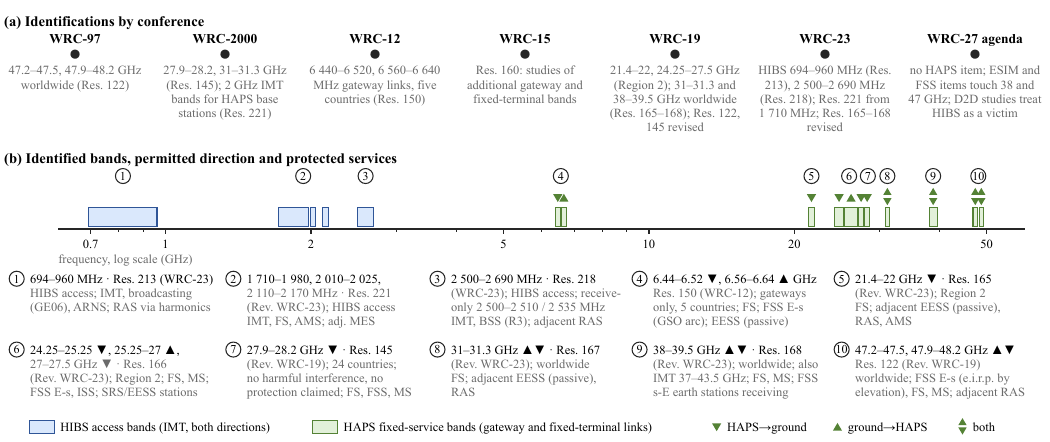}
\caption{Spectrum identified for HAPSs and HIBSs. (a) The conferences at which the identifications and their revisions were adopted. (b) The bands on a logarithmic frequency axis (narrow bands widened to a minimum printable width), HIBS access bands in blue and fixed service bands in green; a downward triangle marks HAPS$\to$ground, an upward triangle ground$\to$HAPS, both triangles both directions. Each numbered entry gives the resolution, the regional scope, and the services the conditions protect; the numerical limits and the sources are in Table~\ref{tab:bands}.}
\label{fig:bands}
\end{figure*}

Four layers of regulatory and technical information are kept apart when reading the band table (Table~\ref{tab:bands}). An \emph{allocation} states which radiocommunication services may use a band and does not by itself authorize HAPS deployment. An \emph{identification} names the bands, footnotes, and resolutions under which HAPSs or HIBSs may operate, along with their regional and directional scope. \emph{Technical recommendations and study models} supply the system parameters, interference metrics, and assessment methods on which sharing studies rest; whether a given recommendation is also invoked by an applicable rule depends on the provision concerned~\cite{R3,R46,R12}. \emph{Conditions of use} are the directional, regional, protection, and coordination requirements applicable to a band, a service, and a deployment, each recorded with its source. Fig.~\ref{fig:bands} places the identified bands on one frequency axis, with the conference at which each arrived, the permitted direction, and the protected services; the limits themselves are listed in Table~\ref{tab:bands}.

HIBSs operate in IMT bands below 2.7 GHz identified between WRC-2000 and WRC-23~\cite{R25,R7,R8}. The identifications carry no priority over terrestrial IMT and no protection from existing primary services, with their conditions protecting the stations of other administrations through per-HIBS pfd limits, coordination thresholds, and receive-only subbands~\cite{R25,R27,R22}. Within one range, the regulatory conditions, the duplex arrangement, and the direction a study simulates are distinct: The ITU-R cochannel studies behind the WRC-23 limits evaluated HIBS transmission toward terrestrial IMT stations with a criterion on the ratio of interference power to receiver noise power, $I/N\le-6$~dB, for the ground component of IMT~\cite{R12}, whereas academic studies addressed HIBS downlink into terrestrial users, terrestrial uplink into the HIBS receiver, or both~\cite{A12,A62,A59}. HIBS transmission and reception in the same range thus involve different interference paths and affected receivers.

The FS identifications are a set of discrete bands between 6 and 48 GHz whose directional and regional conditions differ and are listed per band in the table~\cite{R2,R6}. The ground end in a given study may be a fixed access terminal or a feeder gateway, and the FS status of a band does not make every link a feeder link: The 21.4--22 GHz study models both gateway and terminal links~\cite{B3}, whereas the 6-GHz characteristics and the 38-GHz national conditions concern gateways~\cite{R46,R14}. Bands adopted in studies are recorded separately from those formally identified~\cite{B2,A5}.

Several of these bands are shared with satellite services, and the direction of the satellite link determines which nodes meet. Where the earth station transmits, as at 6 and 47 GHz, the rules limit HAPS emissions toward the GSO arc~\cite{R36,R38}; where the satellite transmits, as at 38--39.5 GHz, the rules protect GSO and non-GSO earth stations and deny HAPS ground stations protection from the fixed-satellite service (FSS)~\cite{R43}; where space research service (SRS) and Earth exploration-satellite service (EESS) earth stations receive, as in 25.5--27 GHz, HAPS gateways coordinate above pfd thresholds~\cite{R41}. Separately from these protected receivers, sharing studies also analyze interference into HAPS receivers from transmitting earth stations~\cite{S20,S22}, and the WRC-27 direct-to-device studies analyze satellite emissions into HIBS receivers~\cite{S57}. Being analyzed as a victim in a study does not confer regulatory protection.

Several conditions protect receivers outside the HAPS band: passive Earth exploration sensors, radio astronomy (also against harmonic emissions from the lowest HIBS range), space research, the FS, and mobile earth stations (MESs)~\cite{R40,R41,R42,R43,R38,R25,R28}. In the resolutions, these protection conditions take the form of unwanted-emission limits, equivalent isotropically radiated power (e.i.r.p.) masks, or minimum distances, which are distinguished from the adjacent-channel interference assumptions of studies, where transmitter leakage and receiver selectivity are modeled separately~\cite{A59}. Absence of cochannel overlap does not remove the need for a protection assessment.

The bands, service identities, and conditions above fix the combinations of systems to be considered, which the next subsection organizes by interfering transmitter, victim receiver, and link relationship.

\begin{table*}[!tp]
\caption{Bands, services, and conditions of use for HAPSs}
\label{tab:bands}
\centering\scriptsize
\begin{tabularx}{\textwidth}{@{}>{\hsize=.85\hsize}X>{\hsize=.9\hsize}X>{\hsize=.8\hsize}X>{\hsize=1.0\hsize}X>{\hsize=1.25\hsize}X>{\hsize=1.15\hsize}X>{\hsize=1.05\hsize}X@{}}
\toprule
Frequency range & Services & HAPS link use & Coexisting systems & Direction & Regional scope & Source and nature \\
\midrule
694--960 MHz (broadcasting provisions 694/698--862 MHz) & Mobile (IMT), broadcasting, ARNS; RAS via 2nd harmonics & HIBS access & Terrestrial IMT; broadcasting (GE06); ARNS; RAS 1\,610.6--1\,613.8 MHz & Rule: both directions; HIBS receive-only in 694--728, 830--835, and 805.3--806.9 MHz~\cite{R27}; per-HIBS pfd limits (Res. 213); studies: HIBS $\to$ IMT~\cite{R12} & Regions 1 (694--960) and 2 (698--960 MHz), No. 5.312B; 14 Region 3 countries, No. 5.314A; No. 9.21 agreement for ARNS of Nos. 5.312/5.323 & Res. 213 (WRC-23), Nos. 5.312B/5.314A (regulatory)~\cite{R7,R11,R27,R28}; CPM report (study)~\cite{R12} \\
1\,710--1\,885 MHz & Mobile (IMT), FS, AMS 1\,780--1\,850 MHz & HIBS access & IMT mobile/base stations, FS, AMS & Rule: HIBS receive-only in 1\,710--1\,785 MHz (R1, R2) and 1\,710--1\,815 MHz (R3), No. 5.388A; studies: CPM report~\cite{R12} & All Regions (No. 5.388A) & Res. 221 (Rev.WRC-23), No. 5.388A (regulatory)~\cite{R25,R11,R32}; CPM report (study)~\cite{R12} \\
1\,885--1\,980 / 2\,010--2\,025 / 2\,110--2\,170 MHz & Mobile (IMT); adjacent FS 2\,025--2\,110, MES 2\,160/2\,170--2\,200 MHz & HIBS access & IMT mobile/base stations, FS, MES (adjacent) & Rule: 2\,110--2\,170 MHz HIBS transmit-only (No. 5.388A); studies: HIBS downlink $\to$ terrestrial users, terrestrial uplink $\to$ HIBS~\cite{A62,A59,R33} & Regions 1 and 3; Region 2 1\,885--1\,980 and 2\,110--2\,160 MHz (No. 5.388A); stricter masks for 11 countries & Res. 221 (Rev.WRC-23) (regulatory)~\cite{R25}; 3GPP RAN4 assumptions (study)~\cite{R33} \\
2\,500--2\,690 MHz & Mobile (IMT), BSS (Region 3); adjacent radars, RAS & HIBS access & IMT mobile/base stations; BSS 2\,520--2\,630 MHz (R3); RAS; ARNS; MSS & Rule: 2\,500--2\,510 MHz (R1, R2) / 2\,500--2\,535 MHz (R3) HIBS receive-only & Regions 1--2: 2\,500--2\,690; Region 3: 2\,500--2\,655 MHz & Res. 218 (WRC-23), No. 5.409A (regulatory)~\cite{R8,R11,R27,R22}; IMT pfd values not recorded \\
6\,440--6\,520 MHz (HAPS $\to$ ground) / 6\,560--6\,640 MHz (ground $\to$ HAPS) & FS, FSS (E-s), and MS & Feeder (gateway only) & FSS satellites (GSO arc); FS of other administrations; EESS (passive) over oceans & Rule: as listed; gateway elevation $\ge$ 30$^\circ$; $\le$ 5 gateways per platform & Five countries (No. 5.457); explicit agreement within 1\,000 km; $\ge$ 100/150 km from coast & No. 5.457, Res. 150 (WRC-12) (regulatory)~\cite{R2,R36}; F.1891 (technical)~\cite{R46} \\
5\,850--7\,075 MHz & FS, FSS (E-s), and MS & Feeder (gateway; research assumption) & Terrestrial FS, WiMAX, and FSS & Study range of WRC-12 agenda item 1.20 & Not stated & Research assumption~\cite{B2,B10,B11,S18} \\
3.4--3.6 GHz & FS/MS (WiMAX deployments) & Access (research assumption) & Terrestrial WiMAX & Studies: HAPS downlink $\to$ terrestrial users & Not stated & Research assumption~\cite{A2,A5,A100} \\
21.4--22 GHz & FS; adjacent EESS (passive) 21.2--21.4 / 22.21--22.5, RAS 22.21--22.5, AMS 21.2--21.5 GHz & Fixed access and feeder & FS of other administrations; EESS (passive), RAS, AMS (adjacent) & Rule: HAPS $\to$ ground only & Region 2 & Res. 165 (Rev.WRC-23), No. 5.530E (regulatory)~\cite{R6,R40}; sharing study~\cite{B3} \\
24.25--25.25 GHz; 27--27.5 GHz & FS, MS, FSS (E-s), ISS & Fixed access and feeder & FS, MS of other administrations; FSS, ISS (e.i.r.p. limits at off-nadir > 85.5$^\circ$) & Rule: HAPS $\to$ ground only & Region 2 & Res. 166 (Rev.WRC-23), Nos. 5.532AA/5.534A (regulatory)~\cite{R6,R11,R41} \\
25.25--27 GHz (25.5--27 GHz gateway only) & FS, ISS, SRS/EESS (s-E) & Feeder (gateway only in 25.5--27 GHz) & SRS/EESS earth stations (receiving); non-GSO ISS; GSO arc & Rule: ground $\to$ HAPS only; gateway coordination under No. 9.18 above earth station pfd thresholds & Region 2 & Res. 166 (Rev.WRC-23), No. 5.534A (regulatory)~\cite{R6,R41}; sharing study~\cite{S20} \\
27.9--28.2 GHz & FS, FSS (E-s), and MS & Fixed access and feeder (HAPS $\to$ ground) & FS, FSS, and MS & Rule: HAPS $\to$ ground only; no harmful interference, no protection; no numerical limits & 24 countries of Regions 1 and 3, No. 5.537A~\cite{R6}; no Region 2 identification & Res. 145 (Rev.WRC-19), No. 5.537A (regulatory)~\cite{R37,R6,R5}; sharing study~\cite{S21} \\
31--31.3 GHz & FS, MS; adjacent EESS (passive), RAS 31.3--31.8 GHz & Fixed access and feeder & FS of other administrations (objection possible for stations pointing > 5$^\circ$); EESS (passive), RAS (adjacent) & Rule: both directions (Res. 167 limits downlink pfd and ground-station unwanted emissions) & Worldwide & Res. 167 (Rev.WRC-23), No. 5.543B (regulatory)~\cite{R42}; F.1569 (technical)~\cite{R47} \\
38--39.5 GHz & FS, MS (IMT 37--43.5 GHz, No. 5.550B), FSS (s-E) & Fixed access and feeder, both directions & FS, MS/IMT of other administrations; GSO/non-GSO FSS earth stations (receiving); SRS 37--38 GHz (adjacent) & Rule: both directions; agreement when nadir within d(10$^\circ$) $\approx$ 108 km of a border; HAPS ground stations claim no protection from FSS & Worldwide; Japan: gateway elevation $\ge$ 10$^\circ$, separation method & Res. 168 (Rev.WRC-23), No. 5.550D (regulatory)~\cite{R43,R6,R10}; MIC ordinance (national)~\cite{R21,R14}; sharing study~\cite{S23} \\
47.2--47.5 / 47.9--48.2 GHz & FS, FSS (E-s), and MS; adjacent RAS 48.94--49.04 GHz & Fixed access and feeder, both directions & FSS satellites (E-s); FS, MS of other administrations; RAS (adjacent, > 50 km from nadir) & Rule: both directions; ground-station e.i.r.p. density by elevation 6.4--28 dB(W/MHz) & Worldwide & Res. 122 (Rev.WRC-19), No. 5.552A (regulatory)~\cite{R38,R6}; F.1500/F.1501 (technical)~\cite{R49,R48}; sharing study~\cite{S22} \\
\bottomrule
\end{tabularx}
\begin{flushleft}\scriptsize
No.: provision of the Radio Regulations; Res.: Resolution; Rev.WRC-$nn$: as revised by WRC-$nn$; R1--R3: ITU Regions 1--3; E-s, s-E: Earth-to-space, space-to-Earth; GE06: Geneva 2006 regional broadcasting agreement; MIC: Ministry of Internal Affairs and Communications (Japan); $d$(10$^\circ$): ground distance from the nadir at which the HAPS is seen at 10$^\circ$ elevation.
\end{flushleft}
\end{table*}

\subsection{Taxonomy of Coexistence Relationships}
\label{sec:taxonomy}

The band determines the potential spectral intersection between systems; the link roles, the transmitting and receiving nodes, and the management relationship then determine where interference arises and who can act on it. The unit of classification is one interference path, interfering transmitter $\to$ victim receiver. A study that analyzes several paths is classified under each of them, and one paper may therefore occupy several positions. Six axes describe a path (Table~\ref{tab:taxonomy}).

\begin{figure*}[!tp]
\centering
\includegraphics[width=\textwidth]{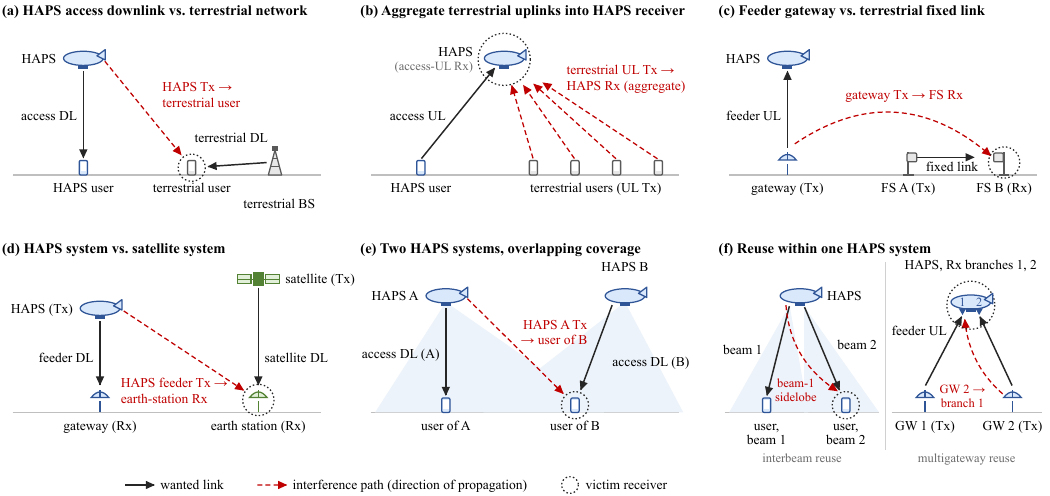}
\caption{Six representative coexistence scenarios. (a) HAPS access downlink next to a terrestrial network: the HAPS transmission reaches a terrestrial user. (b) Aggregate terrestrial uplink: the transmissions of many terrestrial users reach the HAPS access-uplink receiver. (c) Feeder gateway next to a terrestrial fixed link: the gateway transmission reaches the receiver of fixed station~B. (d) HAPS system and satellite system in a satellite-to-Earth band: the HAPS feeder downlink reaches the earth station receiver; other band directions are discussed in Section VI. (e) Two HAPS systems with overlapping coverage: the downlink of HAPS~A reaches a user of HAPS~B. (f) Reuse within one HAPS system: in interbeam reuse, a sidelobe of beam~1 reaches the user of beam~2; in multigateway reuse, gateway~1 is received on branch~1, and the transmission of gateway~2 reaching branch~1 is interference. Solid lines: wanted links; dashed lines: interference paths in the direction of propagation; dotted circles: victim receivers, each shown with its own wanted link. DL: downlink; UL: uplink; Tx: transmitter; Rx: receiver; BS: base station; FS: fixed service; GW: gateway.}
\label{fig:scenario}
\end{figure*}

\begin{table}[!tp]
\caption{Classification axes for the coexistence relationship}
\label{tab:taxonomy}
\centering\footnotesize
\begin{tabularx}{\columnwidth}{@{}XXX@{}}
\toprule
Axis & Categories & Information recorded \\
\midrule
Link role & Access; feeder; interplatform communication link; access--feeder cross-relationship where applicable & Wanted link of the interfering transmitter and victim receiver, separately \\
Coexisting system & Terrestrial mobile; terrestrial fixed; satellite; another HAPS system; another link or beam of the same HAPS system & Intersystem coexistence distinguished from intrasystem reuse \\
Spectral relationship & Cochannel; partial overlap; adjacent channel or band; harmonic or other spurious coupling where included & Occupied spectrum and coupling mechanism, not center frequency alone \\
Interference direction & HAPS system $\to$ external system; external system $\to$ HAPS system; between HAPS systems; within one system & Specific transmitter $\to$ receiver for every path \\
Management relationship & Same management domain; across domains or operators; with a separate domestic/cross-border tag & Operational control boundary and geographical jurisdiction recorded separately \\
Control mode & Static planning; periodic coordination; dynamic control; combinations & Decision update mechanism, distinct from centralized/distributed organization \\
\bottomrule
\end{tabularx}
\end{table}

Link role and coexisting system determine which links meet and provide the basis on which the scenario sections are organized: access and feeder links with terrestrial or satellite systems; access or feeder links of different HAPS systems; and, within one HAPS system, reuse between beams, between feeder links, and between access and feeder. Coexistence between HAPS systems is a coexisting-system category, not a link role; an interplatform link is a link role only where it carries wanted traffic in the study, and its coexistence with other links is then classified separately. A study is not confined to one cell but belongs under every combination of link role and coexisting system whose paths it analyzes.

Spectral relationship and interference direction describe how interference reaches the receiver. Cochannel operation uses the same channel resources, with simultaneous activity stated; partial overlap means that the occupied bandwidths intersect only in part, with the overlap stated; adjacent-channel or adjacent-band coupling depends on transmitter leakage and receiver selectivity, which are treated as separate factors; and harmonic and other spurious couplings, where a study includes them, are marked as such rather than folded into adjacent-channel interference. Direction is given by node rather than by system (e.g., a HAPS feeder gateway $\to$ a terrestrial fixed-link receiver), so that paths between ground nodes of different systems are captured. Whether a listed path exists in a given deployment depends on the spectrum, transmit--receive timing, and spatial coupling. In addition to the path, we note the assessment scope of a study, i.e., whether it evaluates a single interferer or the aggregate of several transmitters at one receiver, the latter being associated with the corresponding set of paths.

Management relationship and control mode determine who can coordinate and how often decisions are updated. Within one management domain, the transmitters and resources that can be configured together are stated; across operators or domains, the information sharing, agreements, and negotiable parameters on which coordination relies are stated. ``Cross-border'' is an independent tag that can accompany either management relationship, since the operational control boundary and the geographical jurisdiction need not coincide; the applicable conditions follow from Section II-C. Control mode is classified by its update mechanism: Static planning fixes frequencies, sites, beams, and resource allocation at deployment or over long periods; periodic coordination exchanges the state and updates the configuration on a schedule; and dynamic control adjusts resources in response to traffic, channel, interference, or events. A scheme may combine periodic coordination with dynamic control, since ``periodic'' describes the update schedule, whereas ``dynamic'' describes adaptation to system state. Centralized or distributed organization describes how a decision is made, and ``static,'' ``periodic,'' or ``dynamic'' describes when it is updated; a scheme is described by both its organization and its update mechanism, and neither stands in for the other.

These axes are the classification rules adopted in this survey. The following scenario sections are organized by coexisting system and link role, and within each scenario, studies are compared by spectral relationship, interference direction, management relationship, and control mode. An axis that a source does not state is left as ``not stated'' rather than inferred.

\subsection{Representative Coexistence Scenarios}
\label{sec:scenarios}

Fig.~\ref{fig:scenario} maps the entities, links, and classification axes of Sections II-A to II-D onto six representative scenarios: (a) a HAPS access downlink next to a terrestrial network, (b) aggregate terrestrial uplink emissions into a HAPS receiver, (c) a feeder gateway next to a terrestrial fixed link, (d) a HAPS system and a satellite system, (e) two HAPS systems with overlapping coverage, and (f) reuse within one HAPS system. The paths shown are representative of the stated band and transmit--receive conditions and do not all exist in every deployment. Section III formalizes them as interference models.

\begin{table}[!tp]
\caption{Acronyms used in this article}
\label{tab:acronyms}
\centering\scriptsize
\setlength{\tabcolsep}{3pt}
\begin{tabularx}{\columnwidth}{@{}l>{\raggedright\arraybackslash}Xl>{\raggedright\arraybackslash}X@{}}
\toprule
3GPP & 3rd Generation Partnership Project & JT & joint transmission \\
ACIR & adjacent channel interference ratio & KPI & key performance indicator \\
ACLR & adjacent channel leakage ratio & LEO & low Earth orbit \\
ACS & adjacent channel selectivity & LoS & line of sight \\
AMS & aeronautical mobile service & LTE & Long Term Evolution \\
ARNS & aeronautical radionavigation service & MCS & modulation and coding scheme \\
BS & base station & MES & mobile earth station \\
BSS & broadcasting-satellite service & MIMO & multiple-input multiple-output \\
CDMA & code-division multiple access & MMSE & minimum mean-square error \\
CINR & carrier-to-interference-plus-noise ratio & MS & mobile service / mobile station \\
CIR & carrier-to-interference ratio & MSS & mobile-satellite service \\
CoMP & coordinated multipoint & NGSO & nongeostationary-satellite orbit \\
CPE & customer premises equipment & NOMA & nonorthogonal multiple access \\
CPM & Conference Preparatory Meeting & pfd & power flux-density \\
C-RAN & cloud radio access network & RAN & radio access network \\
CSI & channel state information & RAS & radio astronomy service \\
DL & downlink & RF & radio frequency \\
EESS & Earth exploration-satellite service & RIS & reconfigurable intelligent surface \\
e.i.r.p. & equivalent isotropically radiated power & RSMA & rate-splitting multiple access \\
epfd & equivalent power flux-density & Rx & receiver \\
FDD & frequency-division duplex & SE & spectral efficiency \\
FS & fixed service & SIC & successive interference cancellation \\
FSS & fixed-satellite service & SINR & signal-to-interference-plus-noise ratio \\
FWA & fixed wireless access & SNR & signal-to-noise ratio \\
GSO & geostationary-satellite orbit & SRS & space research service \\
GW & gateway & TDD & time-division duplex \\
HAPS & high-altitude platform station & TDMA & time-division multiple access \\
HIBS & HAPS as IMT base station & Tx & transmitter \\
IMT & International Mobile Telecommunications & UAV & unmanned aerial vehicle \\
INR & interference-to-noise ratio & UE & user equipment \\
ISD & intersite distance & UL & uplink \\
ISS & intersatellite service & WMMSE & weighted minimum mean-square error \\
ITU & International Telecommunication Union & WRC & World Radiocommunication Conference \\
ITU-R & ITU Radiocommunication Sector &  &  \\
\bottomrule
\end{tabularx}
\end{table}

\section{Fundamentals of Interference Modeling and Protection}\label{sec:fund}

This section establishes a common analytical language for the scenarios of Section II without reducing every system to one channel model. It separates three concepts that the literature often merges: the \emph{definition} of an interference quantity, the \emph{conditional approximations} under which it simplifies, and the \emph{protection rules} against which it is judged. Thresholds adopted in individual studies are reported as such, not as generally applicable requirements. The section proceeds from how interference power is formed (A) through the factors that change it (B--F) to how compliance is judged (G) and evaluated (H). Specific interference management algorithms are left to the scenario sections.

\subsection{Common Interference Representation}
\label{sec:fund-model}

This subsection defines the interference power that one transmitter contributes at a victim receiver and states the conditions under which the contributions of several transmitters add. Let $v$ denote a victim receiver or one explicitly identified receive beam or branch of a victim receiver. Further, let $I_v(t)$ be the equivalent interference power referred to the receiver input after accounting for receiver selectivity, i.e., the interference power that competes with the wanted signal in the receiver passband. The receive filter is described by a normalized power response so that its passband gain is not counted twice. The time index $t$ refers to the scale at which scheduling and channel state change; $I_v(t)$ is power averaged over enough waveform samples at that scale and not the square of an instantaneous radiofrequency (RF) waveform. The basic model considers a single equivalent receive branch, and joint processing across branches is treated as an extension.

For $\mathcal I_v$ as the set of \emph{candidate} interferers of $v$,
\begin{equation}\label{eq:1}
I_v(t)=\sum_{i\in\mathcal I_v} a_i(t)\,P_i(t)\,G^{\mathrm{tx}}_{iv}(t)\,G^{\mathrm{rx}}_{vi}(t)\,L^{-1}_{iv}(t)\,\eta_{iv}(t),
\end{equation}
where $a_i(t)\in\{0,1\}$ indicates whether $i$ is actually transmitting at $t$ (an average activity factor is not a substitute for the instantaneous state); $P_i(t)=\int S_i(f,t)\,\mathrm df$ is the total transmit power over the emission spectrum $S_i$, with its reference point consistent with that used for the antenna gain (if a study defines $P_i$ as only the inchannel power, $\eta_{iv}$ must be redefined accordingly and is then not bounded by unity); $G^{\mathrm{tx}}_{iv}$ is the transmit antenna gain in the direction of $v$ and not the peak gain; $G^{\mathrm{rx}}_{vi}$ is the receive antenna gain in the direction of $i$; $L_{iv}$ is the linear propagation loss, with a statement of whether shadowing and fading are included in it or treated separately; and $\eta_{iv}\in[0,1]$ is the effective spectral coupling coefficient, i.e., the fraction of $P_i$ that passes through the normalized receive response (Section III-D). All products and sums in (\ref{eq:1}) are in linear units; decibels are used only for link budget presentation.

Whether the contributions add in power depends on the received signals, not on the model. If $z_{iv}$ is the complex baseband contribution of $i$ at $v$ and the expectation is taken over the waveforms for a given channel, activity, and geometry state (not over the network state, which is the subject of Section III-F),
\begin{equation}\label{eq:2}
\mathbb E\Big|\sum_i z_{iv}\Big|^2=\sum_i \mathbb E|z_{iv}|^2+2\,\mathrm{Re}\sum_{i<j}\mathbb E\big[z_{iv}z_{jv}^{*}\big],
\end{equation}
and the sum in (\ref{eq:1}) holds when the cross terms vanish or are negligible at the averaging scale adopted. The baseband contributions are assumed to have zero conditional mean, so that uncorrelated signals suffice; it is not necessary that the activity states, positions, and shadowing processes of different interferers be mutually independent, which matters later for aggregation (Section III-F). The scalar product form of (\ref{eq:1}) additionally requires the gains, loss, and spectral coupling to be separable, i.e., flat over the band or replaced by equivalent band-averaged values (Section III-D). The basic model also excludes receiver saturation, blocking, and intermodulation, which are not additive in power and require separate treatment.

Two extensions are used later without introducing new theory. When the spatial gains and propagation vary across the band, the spectral coupling cannot be pulled out as a coefficient and the wideband form applies,
\begin{equation}\label{eq:3}
I_v(t)=\sum_i a_i(t)\int S_i(f,t)\,K_{iv}(f,t)\,|H_v(f,t)|^2\,\mathrm df,
\end{equation}
with $S_i$ the transmit power spectral density, $K_{iv}$ the power transfer gain excluding the receive filter, and $H_v$ the receive filter response. When the receiver combines several antenna elements or branches with weights $\mathbf w_v$, the interference after combining is
\begin{equation}\label{eq:4}
I_v^{\mathrm{out}}(t)=\mathbf w_v^{H}(t)\,\mathbf R_{I,v}(t)\,\mathbf w_v(t),
\end{equation}
where $\mathbf R_{I,v}=\mathbb E[\mathbf z_v\mathbf z_v^{H}\mid\text{current state}]$ is the interference covariance under the zero-conditional-mean assumption and carries any correlation between contributions; nonlinear cancellation or joint decoding requires a separate definition of the residual interference after processing and of the performance measure. With (\ref{eq:1})--(\ref{eq:4}), every study reviewed later can be read by asking which factor it changes: activity, power, spatial gain, propagation, spectral coupling, or receive processing.

\subsection{Geometry and Antenna Coupling}
\label{sec:fund-geom}

Two interferers at the same distance can produce interference levels that differ by tens of decibels because the gains in (\ref{eq:1}) depend on the geometry at both ends. For a platform at height $h$ and a ground node at horizontal distance $r$, with a local flat-Earth approximation and the ground-node height neglected, the slant range $d$ between the platform and the ground node and the elevation angle $\epsilon$ of the platform seen from the ground node are expressed as follows:
\begin{equation}\label{eq:5}
d=\sqrt{h^2+r^2},\qquad \epsilon=\tan^{-1}(h/r).
\end{equation}
Over the service and interference ranges of a HAPS, the Earth's curvature matters. For a spherical Earth of radius $R_{\mathrm E}$ and a ground node on the surface,
\begin{equation}\label{eq:6}
d^2=(R_{\mathrm E}+h)^2+R_{\mathrm E}^2-2R_{\mathrm E}(R_{\mathrm E}+h)\cos\psi,
\end{equation}
with $\psi$ being the geocentric angle and $R_{\mathrm E}\psi$ being the ground arc. The flat-Earth approximation, the geometric horizon, and the refraction assumed by a propagation model are three separate factors. A study that uses (\ref{eq:5}) for the geometry while quoting a horizon from (\ref{eq:6}) or an effective-Earth-radius model should say so.

\begin{figure*}[!tp]
\centering
\includegraphics[width=\textwidth]{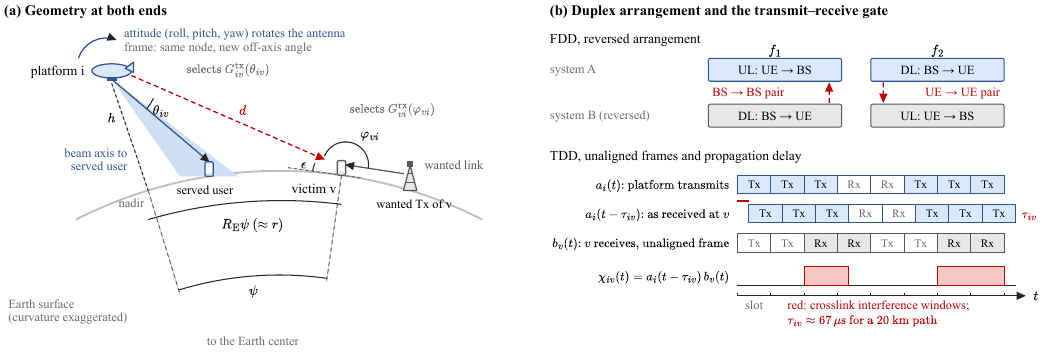}
\caption{Geometry and duplexing behind the common representation. (a) A platform $i$ at height $h$ above a spherical Earth (curvature exaggerated) and a ground victim $v$ at geocentric angle $\psi$ (flat-Earth distance $r$), with slant range $d$ and elevation $\epsilon$; the transmit off-axis angle $\theta_{iv}$ between the platform's beam axis (toward its served user) and the direction to $v$ selects $G^{\mathrm{tx}}_{iv}$, and the receive off-axis angle $\varphi_{vi}$ between the victim's beam axis (toward its wanted transmitter) and the direction of arrival selects $G^{\mathrm{rx}}_{vi}$; an attitude change rotates the antenna frame and alters $\theta_{iv}$ at almost unchanged $d$. (b) FDD: a reversed arrangement creates base-station-to-base-station and user-to-user pairs. TDD: the transmit state $a_i(t)$, its delayed copy at the receiver, the receive state $b_v(t)$ of an unaligned frame, and the gate $\chi_{iv}(t)=a_i(t-\tau_{iv})\,b_v(t)$ of (\ref{eq:11}), whose nonzero intervals (red) are the crosslink interference windows.}
\label{fig:geomdup}
\end{figure*}

From the positions, two off-axis angles follow and must be computed separately (Fig.~\ref{fig:geomdup}(a)): the angle of the victim relative to the interferer's transmit beam axis, which selects $G^{\mathrm{tx}}_{iv}$, and the angle of the interferer's direction of arrival relative to the victim's receive beam axis, which selects $G^{\mathrm{rx}}_{vi}$. Whether a path is main-beam-to-main-beam, main-beam-to-sidelobe, or sidelobe-to-sidelobe depends on the deployment, the pointing, and the scheduling at the instant considered, and taking peak gain at both ends is a worst case rather than a default. For an earth station with 68 dBi on axis and a $32-25\log_{10}\varphi$ dBi sidelobe envelope, one emitter in the main beam outweighs a very large number of equal emitters at $10^\circ$ off axis~\cite{S23}; for an elevated receiver looking down on a populated area, many ground emitters can together form a significant aggregate, and whether a dominant source exists is decided by the distribution of contributions rather than assumed~\cite{A9,A93}. Beam steering changes the gain toward the served node and toward the victim at the same time; base-station downtilt reduces the gain toward an airborne receiver but not to zero; a null is effective only if it points at the actual victim direction, and pointing error, frequency dependence, and array calibration error bound the isolation that a null or a sidelobe specification can deliver~\cite{A17,A21,A32}.

Platform motion affects (\ref{eq:1}) in two distinct ways. A change of position changes $d$ and the directions of arrival; a change of attitude rotates the antenna coordinate frame so that the same ground node sits at a different off-axis angle. For narrow beams the second effect can change the coupling substantially while the distance is nearly unchanged~\cite{R3,B18}.

\subsection{Propagation Models}
\label{sec:fund-prop}

Propagation model choice changes both the protection region and the tail of the interference distribution. The free-space loss
\begin{equation}\label{eq:7}
L_{\mathrm{FS}}=\Big(\frac{4\pi d}{\lambda}\Big)^2
\end{equation}
is the reference baseline. Additional losses are introduced based on the path type. However, loss mechanisms are not added unconditionally because some models already contain several effects and scattered paths may need to be modeled as separate entries rather than as extra losses along the direct path.

%

The wanted link and the interfering link generally traverse different environments, so the same blockage, rain, or clutter condition cannot be assumed for both; and weather that attenuates the interference may also attenuate the wanted signal, depending on the spatial overlap of the two paths and the weather conditions, so a reduction of $I_v$ does not by itself imply an improvement of SINR. Rain scatter is an example of a coupling path that exists only under precipitation and that an attenuation model on the direct path does not capture~\cite{V90,O1}. The tail of the interference distribution is governed by low-loss events (line-of-sight alignments, ducting on ground paths, and the absence of clutter at low elevation), and these events are often shared between paths through common weather, nearby geometry, or common obstacles. Loss percentiles of different links cannot be combined into one scenario with a stated probability of occurrence without a joint dependence model. The elevated receiver is the clearest case. For uniformly distributed active emitters with constant mean transmit power and isotropic effective gains, free-space propagation over a flat ground gives a mean aggregate proportional to $\ln(1+R^2/h^2)$ for emitters out to range $R$; this is a tutorial baseline showing that emitters well beyond the service area still contribute, and the range at which the contribution is cut off follows from the spherical geometry and visibility of Section III-B, while directive patterns, scheduling, and clutter loss at low elevation change the integration weights in practice~\cite{A9,A70}. The studies collected in~\cite{S23} for the 38--39.5 GHz band report different gateway--earth-station separation distances under different propagation, antenna, aggregation, and protection assumptions; these differences cannot be attributed to the propagation model alone, and the individual results are examined in Section VI.

\subsection{Cochannel and Adjacent-Channel Interference}
\label{sec:fund-acir}

The spectral coupling coefficient $\eta_{iv}$ in (\ref{eq:1}) determines how much of the transmitted power enters the victim's effective passband. This coefficient is obtained from the wideband form (\ref{eq:3}) when the spatial gains and propagation can be considered constant over the band:
\begin{equation}\label{eq:8}
\eta_{iv}=\frac{\int S_i(f)\,|H_v(f)|^2\,\mathrm df}{\int S_i(f)\,\mathrm df}.
\end{equation}
Four cases are distinguished: cochannel operation fully within the receive passband ($\eta_{iv}\approx1$); partial spectral overlap; adjacent-channel or adjacent-band leakage; and harmonic or other spurious couplings, which are marked separately. Partial overlap reduces to the ratio of overlapping bandwidth to transmit bandwidth only when the transmit spectrum is flat and the receive filter is ideal.

For adjacent channels, the transmit leakage (ACLR, the ratio of the power transmitted in the assigned channel to the power that falls in the adjacent channel) and the receiver selectivity (ACS, a measure of the receiver's ability to suppress a signal in the adjacent channel while receiving in its assigned channel, defined formally in the specification adopted by each study) are distinct, and under compatible bandwidth and power normalization and the usual two-term equivalent model, their combination is
\begin{equation}\label{eq:9}
\frac{1}{\mathrm{ACIR}}=\frac{1}{\mathrm{ACLR}}+\frac{1}{\mathrm{ACS}},
\end{equation}
in linear units; the relation does not apply to the decibel values. The weaker of the two bounds the isolation, so improving the transmitter provides diminishing improvement as the receiver selectivity becomes the limiting factor, and vice versa. HIBS studies derive ACIR per station pair, e.g., 33 dB for an IMT FDD user (10 MHz) and 27 dB for a HIBS FDD user (20 MHz) in the downlink of one study, values specific to those receivers, bandwidths, and configurations~\cite{A59}. Bandwidth conversion between the transmit reference bandwidth, the receiver noise bandwidth and the reference bandwidth of a regulatory limit,
\begin{equation}\label{eq:10}
P_{B_2,\mathrm{dB}}=P_{B_1,\mathrm{dB}}+10\log_{10}\frac{B_2}{B_1},
\end{equation}
is valid only where the power spectral density is approximately flat over the range concerned; otherwise the actual spectrum is integrated. Finally, isolation must not be counted twice: a coupling computed from the actual transmit spectrum and receive filter already contains what ACIR represents, and receiver blocking and intermodulation are not captured by any scalar $\eta_{iv}$.

\subsection{Duplexing and Crosslink Interference}
\label{sec:fund-dup}\label{sec:fund-duplex}\label{sec:duplex}

The frequency and time arrangement of the two systems determines which transmitter--receiver pairs actually exist. In frequency-division duplex operation, the uplink and downlink frequencies of each system are listed separately. The same label ``uplink'' in two systems does not imply the same frequency, and a reversed arrangement, in which one system transmits downlink where the other transmits uplink, creates BS-to-BS or user-to-user pairs that a same-direction analysis omits~\cite{A36,X14}. In time-division duplex (TDD) operation, aligned slots still retain same-direction cross-system interference. Meanwhile, unaligned configurations add crosslink pairs: BS $\to$ BS and user $\to$ user on the ground. For a HAPS, the question of whether the platform is transmitting or receiving in the slot concerned also arises. The effect is large: for one HAPS next to a 2.6-GHz terrestrial TDD network, unsynchronized operation raised the required separation from 120 to 150 km under the $I/N$ criterion and from 60 to about 185 km under the 5\% spectral efficiency loss criterion~\cite{A62}. Fig.~\ref{fig:geomdup}(b) shows the aligned and unaligned TDD arrangements, together with the transmit--receive gate of (\ref{eq:11}), an indicator that equals one only when the interferer transmits while the victim receives.

To make this explicit, the transmit activity of (\ref{eq:1}) is extended to a transmit--receive gate,
\begin{equation}\label{eq:11}
\chi_{iv}(t)=\mathbf 1\{i\ \text{transmitting at}\ t\}\cdot\mathbf 1\{v\ \text{receiving at}\ t\},
\end{equation}
which replaces $a_i(t)$ for pairs whose timing is governed by a duplex arrangement; spectral coupling remains in $\eta_{iv}$, so time and frequency factors are not merged into one opaque parameter. Equation (\ref{eq:11}) is written in a common time base and neglects propagation delay; where the actual overlap at the receiver matters, the transmit state is shifted by the path delay $\tau_{iv}$, $\chi_{iv}(t)=a_i(t-\tau_{iv})\,b_v(t)$, with $b_v(t)$ the receive state of $v$. ``Aligned'' needs a reference point: a 20 km propagation path introduces approximately 67 $\mu$s of delay and longer slant paths substantially more, so alignment of the transmitter clocks does not guarantee alignment of the arrival times at the receiver, and the frame configuration, the propagation delay, and the guard period must be considered together~\cite{O7}.

\subsection{Aggregate and Time-Varying Interference}
\label{sec:fund-agg}

A single-source analysis can be extended to a network by incorporating the set $\mathcal I_v$, the activity $a_i(t)$, and the statistics of the other factors. The spatial distribution of candidate transmitters (fixed sites, random positions, clustered deployments, or positions with a repulsion distance) and the density of \emph{simultaneously active} transmitters, which does not exceed that of the candidates, both enter the formulation~\cite{A35,O6,B37}. The contribution of $i$ is then expressed as $a_iX_i$, and in general
\begin{equation}\label{eq:12}
\mathbb E[a_iX_i]\neq\mathbb E[a_i]\,\mathbb E[X_i],
\end{equation}
because scheduling favors particular channels, positions, or beams; hence, activity and power contribution are not naturally independent. The mean of the aggregate is additive, but its tail is not:
\begin{equation}\label{eq:13}
\mathrm{Var}(I_v)=\sum_i\mathrm{Var}(I_{iv})+2\sum_{i<j}\mathrm{Cov}(I_{iv},I_{jv}),
\end{equation}
Scheduling, beam activity, and shared propagation conditions can induce dependence between interference contributions, of either sign (mutually exclusive scheduling yields negative covariance). Positive covariance increases the aggregate variance for fixed marginal distributions, but its effect on the exceedance probability depends on the threshold and the joint distribution.

Three quantities are kept apart: the interference power $I_v(t)$ in a given state; the window average $\bar I_{v,T}$ over a stated duration; and the exceedance probability $\Pr\{I_v>I_{\mathrm{th}}\}$ under a stated random model. A percentage obtained from random snapshots of positions is a probability over deployments, and it cannot be read as a percentage of operating time without a statement that the snapshot process represents time. Finally, compliance of each source does not imply compliance of the aggregate: $K$ equal contributions arriving together exceed one of them by exactly $10\log_{10}K$ dB, an exact relation for that case rather than a claim that sources are in general equally strong or simultaneously active. Per-source limits, aggregate budgets, and deployment conditions have to be linked explicitly; the WRC-23 HIBS limits are per platform, an aggregate option having been discussed and not adopted~\cite{R12,R28}, while for an FWA station facing more than a hundred platforms a probabilistic aggregate model shortened the deterministic minimum distance from 330 to 61 km at a $10^{-5}$ probability~\cite{B19}.

\subsection{Protection Criteria}
\label{sec:fund-crit}

The model output has to be judged against a criterion, and the criteria in use fall into three functional classes that are often combined (Table~\ref{tab:crit}).

\begin{table*}[!tp]
\caption{Classes of protection criteria}
\label{tab:crit}
\centering\footnotesize
\begin{tabularx}{\textwidth}{@{}XXX@{}}
\toprule
Class & Typical metrics & What must be stated \\
\midrule
Receiver metrics & $I/N$ (interference-to-noise ratio), $C/I$ (carrier-to-interference ratio), and signal-to-interference-plus-noise ratio (SINR) and its degradation & Receive bandwidth, point of evaluation, and definitions of the wanted signal and noise \\
Emission and spatial constraints & Directional e.i.r.p.\ and pfd & Observation point, direction, reference bandwidth, and single-entry or aggregate scope \\
epfd (satellite-sharing provisions) & Incident pfd aggregated with the directional response of the protected reference antenna & Protected receiver, reference pattern, bandwidth, time percentage, aggregation scope, and applicable provision \\
Service and statistical metrics & Exceedance probability, availability, throughput loss, outage, or blocking & Statistical population, time scale, traffic load, and baseline against which loss is measured \\
\bottomrule
\end{tabularx}
\end{table*}

Receiver metrics connect to performance through
\begin{equation}\label{eq:14}
\mathrm{SINR}=\frac{C}{N+I},\qquad N=kT_{\mathrm{sys}}B,
\end{equation}
and, when the wanted signal and the noise are unchanged and interference is additive,
\begin{equation}\label{eq:15}
\Delta_{\mathrm{SINR,dB}}=10\log_{10}\Big(1+\frac{I}{N}\Big),
\end{equation}
so that $I/N=-6$ dB corresponds to about 1 dB of SINR degradation and $-10$ dB to about 0.4 dB. This degradation does not translate proportionally into throughput loss, which depends on the operating point of the link. In the reviewed studies the threshold follows the victim: the ITU-R HIBS studies behind the WRC-23 limits use $I/N\le-6$ dB for the ground component of IMT~\cite{R12}, and several IMT and HIBS studies since 2022 adopt the same value~\cite{A42,A60,A62}; $-10$ dB is used for terrestrial, fixed-service, and HAPS receivers alike in a number of studies~\cite{A95,B2,B25}; fixed and FSS victims in the feeder bands receive $-13$ to $-17.5$ dB~\cite{B10,B20,B29} or $-15.2$ dB~\cite{S23}, in part because an allowance is apportioned among services or interferers, as in a study that allows each platform-to-gateway transmission $-17$ dB under an aggregate limit of $-10$ dB~\cite{B22}.

Emission constraints differ in kind. A directional e.i.r.p. limit describes the transmitter's radiation in a given direction. A pfd is the incident power flux at a location after propagation; converting it into received interference power requires the receive antenna characteristics, polarization coupling, and bandwidth, and the per-platform pfd masks of Section II-C are single-entry quantities by construction. The three quantities are not interchangeable.

Equivalent power flux density extends the pfd criterion to the receive antenna: the same incident pfd contributes differently to a receiver according to whether it arrives in the main beam or a sidelobe of the receive antenna, which a pfd limit cannot express. The epfd weights the pfd of each interferer by the receive antenna's directional response toward it, relative to the maximum gain, and sums the weighted contributions in power:
\begin{equation}\label{eq:15a}
e_v(t)=\sum_{i\in\mathcal I_v(t)}\phi_{iv}(t)\,\frac{G^{\mathrm{rx}}_v(\theta_{iv}(t))}{G^{\mathrm{rx}}_{v,\max}},
\end{equation}
where $\phi_{iv}(t)$ is the pfd of interferer $i$ at the victim location in a common reference bandwidth, $\theta_{iv}(t)$ the off-axis angle of its arrival direction from the receive beam axis, $G^{\mathrm{rx}}_v/G^{\mathrm{rx}}_{v,\max}$ the linear receive-gain ratio, and $\mathcal I_v(t)$ the interferers simultaneously active within the evaluation scope; the decibel value is $10\log_{10}$ of $e_v(t)$ in the stated unit. Transmit power, transmit pattern and propagation are already inside $\phi_{iv}$ and are not counted again. Equation~(\ref{eq:15a}) is conceptual; a compliance calculation uses the definition, reference pattern, bandwidth and statistical procedure of the applicable provision, and the epfd is neither an SINR nor a throughput loss.

In the principal case the downlinks of several non-GSO satellites reach a GSO earth station receiving the wanted downlink of its own satellite; each non-GSO satellite lies at a different receive off-axis angle, and the weighted contributions form the downlink epfd. The uplink case mirrors it, with non-GSO earth stations as interferers and the GSO satellite receiver as the protected party; other geometries follow their own provisions. Because the epfd varies with satellite positions, pointing, power and activity, a reported value carries the protected receive location and reference antenna, the band, reference bandwidth, and limit, the time percentage and evaluation period, and the aggregation scope (which satellites, beams, earth stations, or systems). The aggregate of one non-GSO system differs from that of several systems, and ``single-entry'' does not mean a single satellite.

HAPS analyses share the same elements, namely receive directivity, multisource aggregation, and time-varying geometry, but this does not make the satellite epfd provisions applicable to HAPS. An antenna-weighted aggregate constructed for a HAPS analysis is labeled as an analysis quantity, distinct from the regulatory epfd, and HAPS compliance is judged against the conditions of Section II-C.

Statistical metrics specify the population and the time scale. Studies of fixed and satellite victims bound the fraction of time during which an alignment or a fade lifts the interference (FSS earth stations at 38--39.5 GHz, for instance, at $I/N$ of $-10.5$, $-6$, and $+8$ dB not to be exceeded for more than 20, 1, and 0.02\% of the time~\cite{S23}), whereas access-link studies bound a percentile over locations, such as $-6$ dB for 95\% of the terrestrial links~\cite{A62}. Criteria for HAPS-side receivers (gateways, terminals, or the platform) are stated in some feeder and satellite studies~\cite{B1,B3,B37,S20,S23,S57}, the APT report sets one by reference to a terrestrial base station~\cite{A106}, and the one value proposed for a HIBS under satellite direct-to-device downlinks is contested within the same document~\cite{S57}. For every criterion the following six items are recorded: value and unit; reference bandwidth; receive or observation point; time or spatial statistic; single-entry or aggregate scope; source and conditions of applicability. A protection limit, a coordination trigger and a performance target adopted by a paper are kept apart; Section II-C states where each applies, and this section only explains what each means.

\subsection{Evaluation Methods and Their Appropriate Uses}
\label{sec:fund-eval}

Given a criterion discussed in Section III-G, an evaluation method produces the quantity to be judged against it, and each method supports some conclusions and not others. The object is one interference path or an identified set of aggregated paths described by the factors in (\ref{eq:1}). The criterion fixes the metric, reference bandwidth, and statistic. The output is an interference level, an exceedance probability, a service loss, or a configuration that meets the protection condition. Regarding the combination of methods, Monte Carlo sampling can be incorporated in a system-level simulation or used to validate a configuration identified through optimization.

In the minimum-coupling-loss or deterministic link-budget method, the allowed interference is converted into a required coupling loss, with a statement of whether antenna gains, feeder losses, and spectral isolation are inside it, and then through a propagation model into a distance, an off-axis angle, or a power limit. The method suits a dominant path, initial screening, and fixed deployments, and it can sum several specified interferers, so a deterministic budget is not necessarily single-entry. Its result holds for the chosen state only: it is a worst-case analysis only when the state set has been declared and covered, and taking every parameter at its extreme may construct a combination that cannot occur, so a conservative budget and the attainable worst state are distinguished.

In a Monte Carlo compatibility assessment, positions, activity, power, beams, and propagation states are sampled, interference is computed per sample, and the distribution and exceedance probability follow. The randomness must be declared as time variation, spatial position, deployment variation, or a combination, since the resulting percentage inherits that meaning; dependence between variables (scheduling and power, user position and serving beam, and common blockage) must be preserved; and the low-probability tail needs enough samples and an uncertainty estimate, because no observed exceedance in a finite sample does not make the probability zero. The supported conclusion is statistical protection under the declared model, not compliance at every location and time.

In system-level simulation, layout, association, scheduling, power control, load, and a link-to-system mapping turn interference into rate distributions, throughput, coverage probability, or file completion rates. A fixed-state snapshot and a time-evolving simulation answer different questions; comparisons keep bandwidth, power, traffic, and user distribution equal; and when offloading reduces load while adding interference, the two effects are separated in explaining the net gain. More detail does not make a conclusion more reliable: scheduling, CSI, control delay, and propagation assumptions still decide it.

In stochastic geometry and other analytical methods, transmitter positions follow a point process or another tractable distribution, and aggregate interference, coverage or exceedance probability are derived, exposing the role of density, activity, power, and directivity. Exact results, approximations, and bounds are labeled with the model under which each holds, and the assumptions of independent activity, uniform distribution, independent marks, and stationarity are checked against the deployment. An average-network result does not describe a particular site, and finite coverage, deployment repulsion, correlated scheduling, and common beam control can change the tail.

In optimization-based feasibility studies, power, frequency, beams, slots, and association are the variables; protection enters as a deterministic, robust, chance, or sample-based constraint, enforced inside the optimization or checked afterward, which is stated. A returned configuration establishes feasibility only after its constraints are verified under the stated model, and configurations from samples or approximate models are validated on independent scenarios; a local algorithm that finds none does not prove infeasibility, and a distance found by search is not a global minimum until shown to be one.

In measurements and field trials, propagation, received-interference, pattern or suppression, and live-service tests are distinct; height, band, bandwidth, antenna state, load, calibration, and noise floor are recorded; measured, model-derived, and extrapolated quantities are reported apart; and paired on/off tests help attribute changes when other relevant conditions are controlled. A surrogate platform differs from the target deployment in geometry, motion, propagation, and visible interferers, which bounds the transfer of each result (Section IV-F).

Table~\ref{tab:methods} summarizes the methods, their outputs, and what must accompany an interpretation.

\begin{table*}[!tp]
\caption{Evaluation methods, their outputs, and what must be stated with the result}
\label{tab:methods}
\centering\footnotesize
\begin{tabularx}{\textwidth}{@{}XXXX@{}}
\toprule
Method & Main output & Question answered & Must be stated with the result \\
\midrule
Minimum coupling loss / deterministic budget & Required isolation, distance, and power limit & Whether a specified state meets the criterion & State combination, loss definition, and whether the state is an attainable worst case \\
Monte Carlo & Distribution, percentiles, and exceedance probability & What fraction fails under random conditions & Sampled population, dependence structure, sample size, and estimation uncertainty \\
System-level simulation & User and network service performance & How interference affects service after scheduling & Load, association, resource budget, and control assumptions \\
Stochastic geometry / analytical & Probability expressions, bounds, and scaling laws & Which parameters dominate & Spatial model, independence, and the approximation and its range \\
Optimization-based feasibility & Feasible configuration and performance boundary & What service remains under the protection constraint & Constraint type, solution guarantee, and independent validation \\
Measurement / field trial & Received quantities, suppression, and service change & Whether model and control capability are validated & Calibration, test conditions, and measured versus extrapolated \\
\bottomrule
\end{tabularx}
\end{table*}

\begin{figure}[!tp]
\centering
\includegraphics[width=\columnwidth]{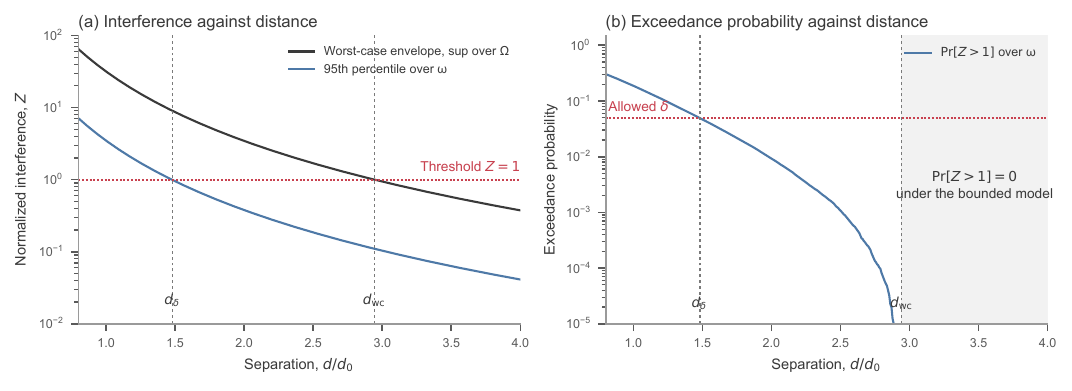}
\caption{Two meanings of a protection distance on one bounded tutorial model. $Z=A\,10^{(G_{\mathrm{dB}}+S_{\mathrm{dB}})/10}(d_0/d)^{3.2}$ with state $\omega=(A,G_{\mathrm{dB}},S_{\mathrm{dB}})$: $A\sim$ Bernoulli(0.6), $G_{\mathrm{dB}}\sim\mathcal U[-6,0]$, $S_{\mathrm{dB}}\sim\mathcal N(0,6^2)$ truncated to $[-15,15]$ and renormalized, mutually independent; $\Omega=\{0,1\}\times[-6,0]\times[-15,15]$ with worst state $(1,0,15)$, so $d_{\mathrm{wc}}/d_0=10^{15/32}\approx2.94$. (a) Worst-case envelope, 95th percentile over $\omega$, and threshold. (b) Exceedance probability from $4\times10^5$ samples (positive estimates only) with $\varepsilon=0.05$; beyond $d_{\mathrm{wc}}$ the probability is exactly zero under the bounded model. Values are illustrative and represent neither a regulatory requirement nor a deployment recommendation.}
\label{fig:protdist}
\end{figure}

One scenario admits two meanings of a protection distance. Fix one set of interference paths, antennas, propagation model, resource budget, and receiver threshold, and change only the treatment of the operating state $\omega$. With $d$ the separation and $I_{\mathrm{lim}}$ the allowed interference, define $Z(d,\omega)=I_v(d,\omega)/I_{\mathrm{lim}}$. If $Z$ decreases monotonically with $d$,
\begin{equation}\label{eq:16}
\begin{gathered}
d_{\mathrm{wc}}=\inf\Big\{d:\sup_{\omega\in\Omega}Z(d,\omega)\le1\Big\},\\
d_{\varepsilon}=\inf\Big\{d:\Pr_{\omega}\big[Z(d,\omega)>1\big]\le\varepsilon\Big\}.
\end{gathered}
\end{equation}
The worst-case distance requires the threshold to hold for every state in the declared set $\Omega$ (Fig.~\ref{fig:protdist}); the statistical distance allows at most a fraction $\varepsilon$ of exceedance under the declared probability model. Their difference arises from the protection requirement and the treatment of the state, not from one method being more accurate, and a shorter statistical distance does not mean that every state is safe; in a bounded state set the exceedance probability is exactly zero beyond $d_{\mathrm{wc}}$. Fig.~\ref{fig:protdist} shows both on a tutorial model whose values represent neither a regulatory requirement nor a deployment recommendation. Where real sidelobes make $Z$ nonmonotonic in $d$, the admissible deployment region is computed, or the whole range beyond a candidate distance is checked, instead of taking the first crossing of the threshold as the protection distance.

When later sections compare protection distances or performance losses, they compare the evaluation method, the state assumptions, the protection metric, and the statistic at the same time.

\section{Access-Link Coexistence with Terrestrial Networks}\label{sec:access}
\subsection{Coexistence Scenarios and Dominant Interference Paths}
\label{sec:access-scenarios}

\begin{figure*}[!tp]
\centering
\includegraphics[width=\textwidth]{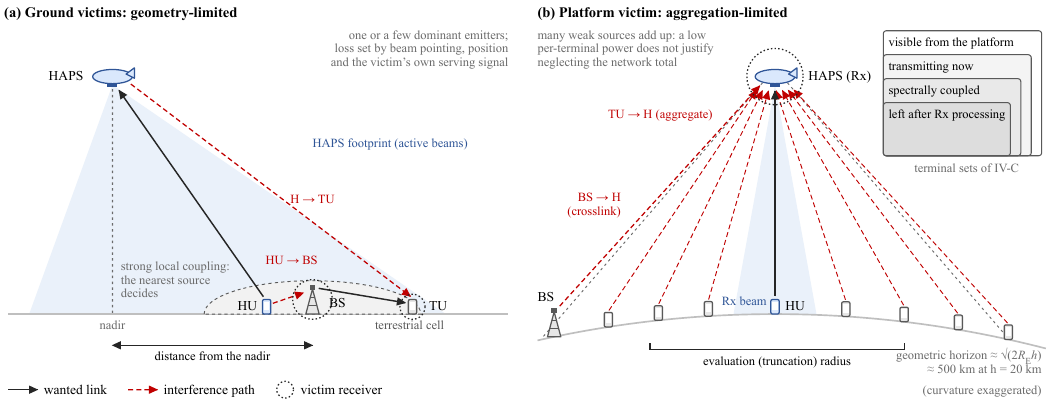}
\caption{Two receiver regimes of HAPS access-link coexistence with a terrestrial network (side view; not to scale).
(a) Ground victims are geometry-limited, i.e., their interference is set mainly by the position and pointing of one or a few nearby emitters: a terrestrial user within the HAPS footprint (H\,$\to$\,TU) and a BS with a HAPS user present nearby (HU\,$\to$\,BS) each face one or a few dominant emitters, and the loss is set by beam
pointing, position, and the victim's serving signal; the nearest BS likewise dominates at a HAPS user
(BS\,$\to$\,HU). (b) The platform receiver is aggregation-limited, i.e., its interference is set by the sum of many weak contributions over a wide area: every active terrestrial terminal within its radio
horizon (about 500~km at 20~km altitude) contributes to TU\,$\to$\,H, and distant BSs reach it as a crosslink
(BS\,$\to$\,H); hence, the evaluation radius, the set of active transmitters, and the receive processing are stated with every result. The
inset specifies the four nested terminal sets of Section~\ref{sec:ul-coex}. Solid: wanted link; red dashed: interference
path; dotted ring: victim receiver. H: HAPS platform; HU: HAPS user; TU: terrestrial user; BS: base station; Rx: receiver; $h$: platform altitude; $R_{\mathrm e}$: Earth radius.}
\label{fig:access-geom}
\end{figure*}

This section covers the coexistence of HAPS access links with terrestrial mobile, fixed access, and
fixed-link systems. Feeder links are discussed in Section~\ref{sec:feeder}. The basic example discussed here pairs
a HAPS access network with a terrestrial mobile network (Fig.~\ref{fig:scenario}(a) and (b)); a fixed terminal served by the HAPS remains an access-link
terminal. Each path is stated along with its victim receiver and that receiver's desired link because
the loss depends on both. ``Victim'' denotes the receiver under analysis; whether it also holds a
regulatory protection status follows from Section~\ref{sec:protection}. A path exists in a given
deployment only where spectral coupling, simultaneous transmit--receive activity, and geometry
allow. A path is written as transmitter\,$\to$\,victim receiver, with H the HAPS platform, HU a user served by the HAPS, BS a terrestrial base station, and TU a terrestrial user. Fig.~\ref{fig:access-geom} illustrates the two receiver regimes that organize the transmitter--receiver
pairings considered here; the text below concentrates on how the paths differ in victim, desired link, and aggregation scope.

On HAPS\,$\to$\,terrestrial user the victim is a terrestrial user served by its base
station. Its loss is set by HAPS beam pointing, the user's position, the serving-signal strength there, and
the number of active HAPS beams, so the HAPS interference power alone does not identify the
affected users~\cite{A3,A62,A106,A8,A17}. On
base station\,$\to$\,HAPS user the victim is a HAPS user served by the platform. A
nearby base station may dominate~\cite{A100}, whereas several active stations can contribute
aggregate interference~\cite{A17,A61}; both depend on propagation and antenna coupling, and
aggregation additionally on the spatial distribution and activity of the terrestrial network,
with the evaluation radius stated as a truncation assumption. The two paths connect similar
systems but differ in transmit power, pointing, propagation, and desired signal, so satisfying the
criterion in one direction does not establish coexistence in the reverse direction.

On terrestrial terminal\,$\to$\,HAPS receiver the victim is the platform receiving its own
users. The platform may receive the aggregate of many simultaneously active terrestrial terminals, so
single-source and aggregate assessments are kept apart and a low per-terminal power does not
justify neglecting the network total~\cite{A9,A93,A99,A70}. On HAPS user\,$\to$\,base station the victim is a base
station receiving its own users. A HAPS user close to a base station may create a strong local coupling, so the nearest sources
are checked and not only the platform-to-ground distance~\cite{A103,A95,A59}. Multiantenna processing at the platform or at the base
station can alter the post-processing interference, and each study is read with its metric placed
before or after that processing.

Section~\ref{sec:duplex} gives the FDD/TDD mechanism; here only the four crosslinks it adds are
named (Fig.~\ref{fig:geomdup}(b)). Two paths run between the platform and
terrestrial base stations, two between the users of the two systems. They arise under unsynchronized TDD, differing uplink--downlink configurations, or particular
frequency arrangements~\cite{A62,A56,A95,A101}, and the active paths depend on the instantaneous
duplex state. Unsynchronized operation does not by itself imply strong interference; the level is
still set by the spatial and spectral coupling. For TDD timing conflicts, synchronization and
frame coordination can reduce crosslink overlap; frequency arrangements require corresponding
spectral coordination.

For fixed links the transmit and receive stations are named individually. For example, \cite{A11} evaluates adjacent-channel interference from a HIBS downlink into a
fixed-link receiver; the reverse direction is discussed qualitatively but not simulated. For fixed wireless access the access station and the
user terminal take the respective roles. Fixed terrestrial endpoints and directional antennas constrain the coupling geometry, while HAPS
motion, attitude changes, and beam steering can still alter the interference. The gateway-to-fixed-link path of~\cite{A78} belongs to Section~\ref{sec:feeder}.

Three distinctions summarize the above. The strongest single source and the dominant aggregate
class need not coincide. A strong nearby source and many weak distant ones decide different
scenarios. The largest interference power and the largest performance loss need not coincide
either, since the victim's desired signal, noise, and receive processing enter the loss. One-way
protection and two-way coexistence differ. A terrestrial network that meets its criterion does not
show that the HAPS access link meets its own criterion. The following subsections discuss, for each scenario, the interfering transmitter, victim receiver,
desired link, duplex and spectral conditions, aggregation scope, metric, and available controls.

\subsection{Downlink Coexistence}
\label{sec:dl-coex}

Two paths of Section~\ref{sec:access-scenarios} are compared here: \pth{H}{TU} and \pth{BS}{HU};
thus, both downlink receivers are covered. Crosslinks into an uplink receiver at a BS or
at the platform are deferred to Section~\ref{sec:access-duplex}. The question is how downlink
performance on both sides is preserved when HAPS coverage is extended.

The same HAPS parameters give different conclusions in different terrestrial deployments, first
because of the overlap pattern. Over a dense urban LTE network the measured desired signal and
neighboring-cell interference exceed the computed HAPS term by tens of dB and the terrestrial
SINR is unchanged at every elevation, whereas over a rural network with 4~km intersite distance
the same HAPS lowers the SINR by 5~dB at the median and 13~dB at the fifth percentile, read by
the authors as infeasible cochannel sharing at rural cell edges~\cite[Figs.~8--9]{A8}. A fully
loaded Loon platform likewise leaves a 37-sector rural network unchanged but degrades a
three-tower deployment unless terminals reselect to the strongest cell, and switching a cell on
and off over a live network produced no observable degradation~\cite[Secs.~3.1.3, 4.2]{A70}.
User placement enters the result: point-process models that put the terrestrial user 50~m from
its base station find its coverage at 0.88--0.89 for every platform
height~\cite[Fig.~6]{A20}, \cite{A7}. Nor is density a proxy for interference: under null-forming
the terrestrial SINR stays above 8.64~dB from 10 to 50 base stations under a 100~km footprint
while the HAPS-user SINR falls, in some cases below 0~dB~\cite[Figs.~17--18]{A17}, and 19 WiMAX
stations at the HAP cell centers lower a 21~dB HAP CIR only slightly, because cochannel HAP
beams dominate~\cite[Fig.~13]{A88}. Overlap at equal power is the harsh case: a HAP station at
the power of a terrestrial station 10~km from its coverage center leaves about 60\% of the
terrestrial 64QAM coverage unserved, against less than 2\% (BPSK) and 10\% (64QAM) of the HAP
users, mostly inside the terrestrial cell~\cite[Figs.~2--3]{A100}. Coverage, load, and user
placement are therefore aligned before distances or losses are compared, with the geometry of
Section~\ref{sec:fund-model}.

Total platform coverage, the footprint of one beam, and the set of beams active at once are kept
apart. Adding beams does not by itself raise the terrestrial interference: on a $40\times40$
array over one macro site the terrestrial INR stays below $-10$~dB from 0 to 42 beams, while the
median HAPS CINR peaks at 12 beams and falls as the beams crowd~\cite[Figs.~3, 8]{A72}. Which
beams are on matters more: a HIBS needs 199~km from the nadir to a protected territory with all
seven beams on and none with four suppressed~\cite[Table~20]{A106}, and interference drops
markedly once the HAPS load falls below 60\%~\cite[Fig.~8(a)]{A62}. Sidelobes act beyond the
footprint, costing a UE 5.22\% of throughput at 80~km between coverage centers and 0.29\% at
140~km~\cite[Table~3]{A42}. Directivity at either end changes the picture: a 72$^\circ$ HAP beam
gives half the area a CINR of 25~dB where a 43$^\circ$ beam gives under 10\% of it 10~dB at the
edge~\cite[Fig.~9]{A5}, HAP-user antennas 20~dB down toward the terrestrial stations raise a
UMTS HAP cell from 78 to 315 channels~\cite[Tables~6, 9]{A1}, and directional platform antennas
keep the terrestrial coverage at 0.878 instead of 0.809 at the highest HAP
density~\cite[Fig.~7]{A20}. What is held fixed decides the comparison: when HAPS beam power
scales with the terrestrial power the terrestrial outage saturates at a floor, whereas a fixed
HAPS power causes deep outage only up to a terrestrial power of about 20~dB~\cite[Fig.~2]{A48},
and on a fixed array the nulled stations plus served users must stay well below the element
count~\cite[Sec.~V.D]{A17}.

HAPS-side and terrestrial-side metrics are extracted separately, and a study that evaluates one
side is marked as not evaluating the other (Table~\ref{tab:dl-studies}). HAPS-side gains are
large where terrestrial service is absent or disabled: coverage at the center of a hard-to-reach
area rises from 0.33 with one platform to 0.88 with 16~\cite[Fig.~2]{A35}, a HAP restores a
disabled LTE area to 70.5--92.6\% of its normal throughput when balanced against the surviving
sites but to 41\% without~\cite[Fig.~7]{A73}, and four macro stations plus one HAPS match the
spectral efficiency of twelve alone~\cite[Fig.~7]{A38}. Terrestrial-side losses are as large
where the HAPS is uncoordinated or close: a conventional MMSE precoder lowers the median SINR from
10.2 to 0.1~dB~\cite[Fig.~10(a)]{A17}, a neighboring HIBS costs an LTE-800 downlink 43.58\% of
its capacity at 20~km and 0.92\% at 100~km~\cite[Table~5]{A56}, and a synchronized urban macro
network needs 60~km by a 5\% spectral efficiency loss but 120~km by I/N~\cite[Table~VII]{A62}.
Both sides appear together only in some integrated designs: joint power and subcarrier allocation
gives the highest minimum and fifth-percentile spectral efficiency, whereas without power control
the integrated network falls below the terrestrial-only cases through HAPS interference at macro
users~\cite[Figs.~3a--b]{A61}. No terrestrial throughput gain is inferred from a null depth, and
no newly served user count from an enlarged footprint. Where offloading is modeled, the
interference effect at fixed load and the net effect after association and load change are
separated only where the source ran that contrast: joint transmission across a HAP--terrestrial
C-RAN lets 71\% of the fifth-percentile terrestrial users gain capacity while 29\%
lose~\cite[Fig.~6-8]{A71}. ``Capacity loss'' keeps the source's definition, a throughput loss
in~\cite{A56}, a spectral efficiency loss in~\cite{A62}, Gbit/s in~\cite{A17}, and a channel count
in~\cite{A1}, and geometric coverage is not the area meeting a service
requirement~\cite[Fig.~10]{A57}.

Methods are grouped by what they change. Power balancing is the oldest lever: an airplane-based
UMTS system next to ground cells takes 77.2\% of the traffic until its downlink power is lowered
by 26--30~dB~\cite[Figs.~7.6--7.10]{A105}, and the integrated network of~\cite{A61} falls below
the terrestrial baseline without power control. Frequency planning changes the cochannel set: in
adjacent channels a HIBS keeps the terrestrial I/N below $-6$~dB at every simulated distance with
ACLR/ACS of 45/37.6~dB for stations and 30/27~dB for terminals~\cite[Figs.~6--7]{A62}, and within
one band, giving the HAPS beams over gNB areas the 10~MHz the gNBs leave free yields the highest
total downlink throughput of four patterns on actual sites~\cite[Fig.~4]{A53}, at the cost of the
band forgone. Association across the tiers changes the serving node and the load: joint
association with WMMSE beamforming raises the sum rate by 22.7--25.5\%, comparator not named,
while association-only baselines lose sum rate as HAPS power grows because HAPS--BS interference
rises~\cite[Figs.~6--7, 12]{A23}; a change of association reduces no interference by itself, only
through the power, load, and resources that change afterwards. Beam activation over resources is
the newest lever: with a null-off ratio of 25\%, the HAPS-user SINR around the terrestrial
stations improves by more than 10~dB, area coverage rises by 5--15 points, and total capacity
falls by at most 3.5\%, with the terrestrial fifth-percentile SINR unaffected~\cite[Figs.~3--4]{A29}.
Where power, association, and beams are optimized jointly, their contributions are separated only
where the source gives an ablation or a same-budget comparison; a 42\% spectral efficiency gain
of a learned power-and-beam scheme is reported without a protection metric for either
tier~\cite[Fig.~4]{A43}. Further resource and association studies are known at abstract level
only~\cite{A22,A33,A89}.

Spatial suppression methods differ in the information and coordination they need.
Direction- or position-based null steering uses the terrestrial sites: with positions from a
database, null-forming keeps the median terrestrial SINR at 8.9~dB instead of 0.1~dB and 91\% of
the terrestrial capacity~\cite[Figs.~10(a), 16(a)]{A17}, and a tethered balloon at 250~m, updating
beam and null from its position and heading every slot, lowered its signal toward the terrestrial
station by 17.7--19.1~dB at a gain loss of 2.4--2.5~dB, raising the terrestrial user's SINR by
9--14~dB to the platform-off level while the aerial user fell from 70 to
67~Mbit/s~\cite[Tables~II--III, Figs.~8--9]{A31}. Channel-aware, interference-constrained designs
allocate the degrees of freedom: a genetic cell design under a 1~dB fifth-percentile degradation
constraint meets it in every case where a clustering baseline violates it in 30--58\% of
them~\cite[Sec.~IV-B]{A57}, and null placement by clustering the terrestrial users raises their
first-decile SINR by 2.6--3.3~dB over sweeping without degrading HAPS users~\cite[Fig.~4]{A28}.
On the other path, a victim-side design estimates the aggressor channel blindly and needs no
coordination~\cite{A49}. Coordinated beamforming couples the beam decisions of several
transmitters through information exchange, centralized or distributed: sweeping two nulls per
cell while the stations schedule accordingly raises the terrestrial SINR by 1.8~dB at the median
and 5.1~dB at the fifth percentile at unchanged HAPS capacity~\cite[Figs.~6--7]{A18}, the shared
control parameters fall from 4704 to 12 per resource at the same SINR~\cite[Table~II]{A21}, and a
distributed design with local CSI reaches 18.1 against 20.9~bit/(s$\cdot$Hz) per user for the centralized
benchmark~\cite[Fig.~4]{A38}. Joint transmission is kept apart from coordination: across a
HAP--terrestrial C-RAN it cuts the share of users below 10~dB CINR from 29\% to
15--25\%~\cite[Fig.~6-6]{A71}. The record for each method is what it needs, positions~\cite{A17},
azimuths~\cite{A27}, heading~\cite{A31}, local CSI~\cite{A38}, or nothing~\cite{A49}; whether
coordination reaches the terrestrial scheduler~\cite{A18,A21}; the cost in degrees of freedom,
narrower nulls on 256 elements still leaving 89\% of the terrestrial capacity in the worst
case~\cite[Figs.~19--20]{A17}; and the validation, simulation except for a 1/1000-scale
turntable~\cite{A27} and the balloon trial~\cite{A31}.

The literature supports a conditional relation between coverage extension and spatial
isolation. In dense and loaded terrestrial networks, the interference received from the HAPS lies below the
interference from the terrestrial network itself, and no additional interference control is needed~\cite{A8,A70,A20}. In sparse terrestrial networks or when the
user is at the network edge, power balancing and adjacent-channel operation suffice to meet the protection criterion at separation distances of tens of
kilometers~\cite{A62,A105}; however, cochannel overlap requires nulls or association
changes~\cite{A8,A17,A70}. Separation studies (Fig.~\ref{fig:sep-dist}) have evaluated only the
terrestrial side, and most null-forming studies have evaluated both downlink receivers but not the
uplink receivers~\cite{A17,A18,A29}. Table~\ref{tab:dl-studies} summarizes which side each study reports.

\begin{table*}[!tp]
\centering
\caption{Downlink coexistence studies compared on common terms, one row per comparable study
scenario or scheme; ``Not evaluated'' where the source reports no result for that side. Dir.:
H$\to$U, HAPS into terrestrial user; B$\to$HU, base station into HAPS user. BS: base station;
CSI: channel state information; SIM: simulation; MEAS: measurement.}
\label{tab:dl-studies}
\footnotesize
\setlength{\tabcolsep}{3.5pt}
\renewcommand{\arraystretch}{1.08}
\begin{tabularx}{\textwidth}{@{}>{\raggedright\arraybackslash}p{0.045\textwidth}>{\raggedright\arraybackslash}p{0.055\textwidth}>{\raggedright\arraybackslash}p{0.17\textwidth}>{\raggedright\arraybackslash}p{0.13\textwidth}>{\raggedright\arraybackslash}p{0.11\textwidth}X>{\raggedright\arraybackslash}p{0.07\textwidth}@{}}
\toprule
Ref. & Dir. & Deployment conditions & Control variables & Information needed & Reported HAPS / terrestrial performance & Validation \\
\midrule
\cite{A8} & H$\to$U & One HAPS, 100~km radius, over urban (ISD 500~m) and rural (ISD 4~km) LTE; measured terrestrial signals & None (assessment) & --- & Not evaluated / urban SINR unchanged; rural $-5$~dB median, $-13$~dB 5th pct. & MEAS + computed HAPS term \\
\cite{A70} & both & Loon over rural and suburban LTE, 2, 3 and 37 sectors; live network in Peru & Association (reselection) & Strongest cell & Coverage grows / SINR $\ge -4$~dB; 3-tower case degrades without reselection; no observable KPI change & SIM + MEAS \\
\cite{A20} & both & PPP of HAPS (20--50~km) over PPP of BSs, BS user 50~m from BS & Antenna directivity & --- & HAPS-user coverage 0.58--0.77 at 20~km / BS-user coverage 0.88--0.89 & Analysis + SIM \\
\cite{A100} & both & One HAP and one terrestrial WiMAX BS 10~km from HAP center, equal power & User-antenna beamwidth & --- & $<$2\% (BPSK), 10\% (64QAM) of HAP users unserved / about 60\% of 64QAM coverage unserved & SIM \\
\cite{A5} & both & One HAP, one terrestrial BS, separation swept into overlap & HAP beamwidth, platform offset, user antenna & --- & Edge CINR $<0$~dB at first overlap; 72$^\circ$ beam: half the area at 25~dB / cell shrinks on HAP side & SIM \\
\cite{A72} & H$\to$U & 40$\times$40 array, 2--42 beams, one macro site at subplatform point & Beam number and pointing & User positions & Median CINR peaks at 12 beams / INR $< -10$~dB for all beam counts & SIM \\
\cite{A62} & H$\to$U & One HAPS, 7 beams, next to 7-site TDD network, 0--200~km & Separation, duplex, channel & --- & Not evaluated / UMa 60~km (5\% SE loss) or 120~km (I/N), sync.\ TDD; adjacent channel I/N $< -6$~dB everywhere & SIM \\
\cite{A56} & H$\to$U & HIBS vs.\ legacy LTE/UMTS/GSM of a neighbor, 20--1000~km & Separation, FDD & --- & Not evaluated / LTE-800 DL loss 43.58\% at 20~km, 0.92\% at 100~km & SIM \\
\cite{A42} & H$\to$U & HIBS vs.\ suburban IMT at 80--170~km, 694--960~MHz & Separation & --- & Not evaluated / UE throughput loss 5.22\% at 80~km, 0.29\% at 140~km & SIM \\
\cite{A105} & both & Airplane UMTS next to or over ground cells & Downlink power, tilt & --- & 77.2\% of traffic unbalanced; 26--30~dB back-off optimal / ground cells $>$650~kbit/s at 2\% outage & SIM \\
\cite{A61} & both & One HAPS, 4 macro BSs, 16 UEs, 2~km urban area & Power, subcarriers & Full CSI & Highest min.\ and 5th-pct.\ SE jointly / below terrestrial-only without power control & SIM \\
\cite{A23} & both & HAPS and multiantenna BSs, 5 and 30~km networks & Association, WMMSE beamforming & CSI & Sum rate $+22.7$--25.5\% (comparator not named) / included in sum rate & SIM \\
\cite{A17} & both & One HAPS, 196--256 elements, 10--50 BSs under 100~km footprint & Nullforming precoder & BS positions (database) & HAPS capacity 85--91\% of MMSE / median SINR 8.9 vs.\ 0.1~dB, 91\% capacity kept & SIM \\
\cite{A18} & both & One HAPS, six BSs at 20 or 60~km & Null sweeping, BS scheduling & BS positions, schedule exchange & HAPS capacity unchanged / median $+1.8$~dB, 5th pct.\ $+5.1$~dB, sum capacity $+11$--15\% & SIM \\
\cite{A29} & both & One HAPS, five 3-sector BSs at 60--80~km & Null-on/off resource ratio & BS positions & HAPS-user SINR near BSs $+10$~dB, coverage $+5$--15 pts, capacity $-3.5$\% / 5th pct.\ unaffected to 25\% & SIM \\
\cite{A38} & both & 4 macro BSs + 1 HAPS, cell-free & Distributed beamforming & Local CSI & 18.1 vs.\ 20.9~bit/(s$\cdot$Hz) centralized; matches 12 standalone BSs / included in per-user SE & SIM \\
\cite{A27} & H$\to$U & 36-element array at 20~m, 1/1000 scale & CSI-free precoder & Azimuths & Not evaluated / $-21.0$ to $-27.7$~dB toward BS directions & MEAS (turntable) \\
\cite{A31} & H$\to$U & Tethered balloon at 250~m, one 5G BS at 860~m & Nullforming, slot update & Position, heading & Aerial user 70 to 67~Mbit/s / SINR $+9$--14~dB, throughput $\times$1.6--2.6 & MEAS (field) \\
\bottomrule
\end{tabularx}
\end{table*}

\subsection{Uplink Coexistence}
\label{sec:ul-coex}

Two uplink receiver scenarios are considered. In the first scenario, the HAPS receives signals from its own users, and terrestrial terminals
act as interferers (\pth{TU}{H}). In the second scenario, the terrestrial BS receives signals from its own users, and HAPS
users act as interferers (\pth{HU}{BS}). The first scenario raises concerns about interference aggregation over a wide area, whereas the second requires attention
to strong local coupling and interference from multiple active HAPS users.

Four sets of terminals are kept apart (Fig.~\ref{fig:access-geom}(b)): those geometrically visible from the platform, those
transmitting at the instant considered, those spectrally coupled to the victim resource, and
those leaving a significant residual after receive processing. The 2~GHz campaign provides measurement-based evidence of aggregate received interference:
helicopter measurements at 1--3~km, extrapolated to 20~km, give an estimated urban median
aggregate of $-99.5$~dBm per resource block, about 18.5~dB above noise~\cite{A9}, and the Loon
eNBs over Lima saw an uplink noise indicator vary by 20.1~dB, highest near the dense terrestrial
network, as a relative measure only~\cite[Sec.~4.2, Fig.~17]{A70}. A truncated computation area
is a modeling choice, and the contribution from outside it is checked
(Section~\ref{sec:fund-agg}).

Terminal count and average transmit power alone do not determine aggregate received
interference: scheduling decides which terminals share a resource, power control ties each
terminal's power to its serving-link loss, and position, serving cell, activity, and power are
mutually dependent. The CDMA-era analyses make this explicit. Under uniform user densities, equal
target received powers, and the assumed propagation model, the terrestrial-to-HAPS interference
factor scales linearly with the number of terrestrial cells~\cite[Eq.~10]{A99}; in the
doughnut-cell model, the reported capacity falls from 209 users at one terrestrial tier to fewer
than 11 at four tiers under the study's CDMA and perfect-power-control
assumptions~\cite[Fig.~3]{A93}. Uniform, clustered, and real deployments are compared separately.

The protection of the base station depends on HAPS-user power and on the deployment distance.
In the IMT-2000 reverse-link analysis, with a 55~km HAPS service radius, the cellular base station must lie 55, 57, and 60~km from the HAPS nadir for HAPS mobile powers of 1, 100, and 1\,000~mW, and 58--100~km when the cellular mobiles alone already reach
$I/N=-10$~dB~\cite[Fig.~5]{A103}; these are distances from the nadir, not user-to-base-station
separations. Directional user antennas relax the base-station constraint, but the HAPS constraint
set by terrestrial users still bounds capacity~\cite[Fig.~5]{A96}, \cite{A87}; raising the HAPS
uplink target improves the platform's reception at the expense of the base station's margin, so
the two constraints are checked together~\cite[Figs.~6--7]{A96}. The frequency-offset results for
HAPS ground terminals are treated in Section~\ref{sec:access-adjacent}.

Beam selection, spatial filtering, cancellation, and joint multiuser processing are each read with
the elements, RF chains, CSI, synchronization, and computation they need, with whether wanted user
and interferers are angularly separable, and with the interference before and after processing
and the wanted-signal gain given up. A separate crosslink example involves terrestrial
base-station transmissions entering the HAPS access-uplink receiver: in the 2005 flight, GSM
carriers from base stations about 200~km away reached the onboard receiver at the level of the
wanted signal, and a nine-element low-sidelobe receive array cut the sidelobe toward them by
about 10~dB without losing gain toward the terminal~\cite[Secs.~IV-A, IV-C, Fig.~19]{A101}.
Cooperative reception is a different object: an integrated architecture receives each user's
uplink at the terrestrial base station and at one of three HAPS beams, then combines the
observations at the base station under an ideal relay assumption, which lowers the study's CDMA
interference factor (not a general INR) to 1.24 against 1.37 for HAPS-only and 1.49 for
ground-only reception at ten tiers~\cite[Fig.~5]{A91}; in a related design with three terrestrial
tiers, placing the HAPS beams on cell corners rather than on base stations raises uplink capacity
by 15.8\%, with beam layout, service areas, and association changing
together~\cite[Fig.~3]{A84}. Multiple antennas do not by themselves cancel an aggregate arriving
from all azimuths, and a gain obtained with cooperative reception is not transferable to two
independently operated networks.

The downlink is transmitted by the platform and the base stations, while the uplink is bounded by
terminal power; the receive arrays, interferer sets, and loads differ at the two ends, and a
downlink coverage advantage does not translate into uplink margin. In the Okinawa simulation the
best-performing uplink pattern among those evaluated lets the nonoverlapping beams use the whole
20~MHz, whereas a different pattern performs best in the downlink~\cite[Fig.~4]{A53}. These are
motives for choosing uplink and downlink resources, reuse, or serving nodes separately; that the
optimal patterns differ is not evidence that decoupled association has delivered a gain, which
depends on control, data forwarding, and implementation (Section~\ref{sec:access-coord}).

The transmit power, set of active transmitters, power control, receive processing, and desired signal differ
between the two directions. Consequently, channel reciprocity does not carry over to network-level interference or
service performance. Each direction must therefore be evaluated separately using its own victim receiver, aggregation scope, and
performance metric, and Table~\ref{tab:dl-studies} should be interpreted with this directional distinction in mind.

\subsection{Adjacent-Band and Cross-Border Spectrum Coexistence}
\label{sec:access-adjacent}

Adjacent-band operation describes the spectral relationship between systems, and cross-border operation pertains to
the geographical scope of a protection condition and the parties responsible for coordination. These conditions can apply simultaneously, and both
impose constraints on deployment that are not captured by the cochannel analyses of Sections~\ref{sec:dl-coex}
and~\ref{sec:ul-coex}. Taking the regulatory conditions of
Section~\ref{sec:reg-bands} and the spectral coupling model of Section~\ref{sec:fund-acir} as
given, this subsection examines how they bound the placement, transmit power, and beam configuration of an access-link deployment.

When the carriers do not overlap, the pairs that still need protection are those whose
transmit leakage and receiver selectivity, together with occupied bandwidth and power, leave a
nonnegligible coupling. A study evaluating all four adjacent-channel paths between a
seven-cell HIBS and a 19-site IMT FDD network below 3~GHz derives the ACIR per pair, 33~dB for
the IMT user (10~MHz) and 27~dB for the HIBS user (20~MHz) in the downlink, and finds the
dominant paths to change with band: at 900~MHz the HIBS-to-IMT-user path is largest in the rural
layout and both reverse paths are also significant, whereas at 1\,800 and 2\,100~MHz the HIBS
downlink into IMT users and the IMT uplink into the HIBS base station
dominate~\cite[Secs.~3--4, Figs.~7--9]{A59}. Frequency separation is a second lever, but its
value depends on where the victim sits. In an IMT-2000 study with a 367-beam HAPS, a terrestrial
base station at the nadir needs a 7~MHz offset and a mobile 4~MHz to meet $I/N=-10$~dB, the worst
position is 14~km off the nadir (10 and 9.3~MHz), and from about 43~km, near the coverage edge, no
offset is needed~\cite[Figs.~5, 7--8]{A95}; for interference from a HAPS ground terminal, the
same study reports a required offset of 1.2~MHz to protect a terrestrial base station at 1~km,
whereas the terrestrial mobile receiver meets the criterion cochannel at that
separation~\cite[Fig.~9]{A95}. These values are retained as the frequency offsets reported by the source and are not interpreted here as guard-band widths; the spectrum given up is reported alongside the interference reduction. The platform transmitter can
also reach terrestrial fixed links in adjacent spectrum; for a HIBS at 2017.5~MHz and a
point-to-point fixed station at 2\,032~MHz the INR stays below $-6$~dB at the evaluated locations from nadir to 500~km with at least 14~dB margin at the 95th percentile, the reverse path being
argued rather than simulated~\cite[Fig.~4, p.~34]{A11}. Results from different decades, bandwidths,
and protection metrics are read as separate cases, not as one trend.

\begin{figure*}[!tp]
\centering
\includegraphics[width=\textwidth]{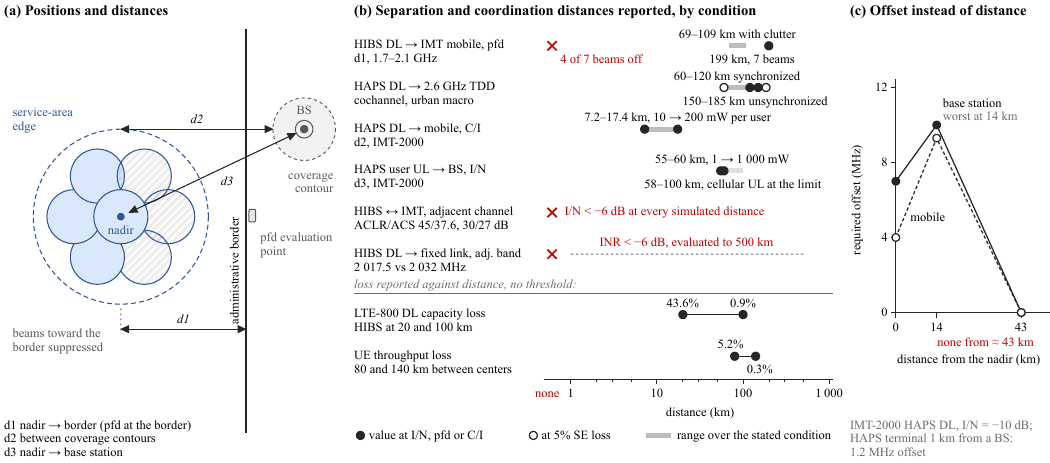}
\caption{Separation and coordination distances of HAPS access-link coexistence. (a) Three positions and three
distance definitions used in the literature: nadir to border ($d_1$), between coverage contours ($d_2$), and nadir to
base station ($d_3$); the beams toward the border may be suppressed. (b) Distances reported by the reviewed studies,
each with the condition that sets it; ``none'' means that the criterion is met at every evaluated distance. Rows from
the top: HIBS pfd example of the Asia-Pacific Telecommunity~\cite{A106}; 2.6-GHz TDD urban macro network~\cite{A62}; IMT-2000 coverage
contours~\cite{A3}; IMT-2000 reverse link~\cite{A103}; adjacent channel~\cite{A62}; adjacent band to a fixed
link~\cite{A11}; and losses reported against distance without a threshold~\cite{A56,A42}. (c) Frequency offset required
instead of distance, against the position of the protected receiver relative to the nadir~\cite{A95}. The values are
worked examples under the propagation, antenna, and criterion assumptions of each source, not statutory distances. HIBS: HAPS as IMT base station; IMT: International Mobile Telecommunications; DL: downlink; UL: uplink; TDD: time-division duplex; UE: user equipment; LTE: Long Term Evolution; ACLR: adjacent channel leakage ratio; ACS: adjacent channel selectivity; INR, $I/N$: interference-to-noise ratio; $C/I$: carrier-to-interference ratio; SE: spectral efficiency; pfd: power flux-density; APT: Asia-Pacific Telecommunity.}
\label{fig:sep-dist}
\end{figure*}

Three positions must be kept apart (Fig.~\ref{fig:sep-dist}(a)): the administrative border, the edge of the service area, and
the location of the protected receiver. Each applicable provision of Section~\ref{sec:reg-bands} specifies its own evaluation point,
reference bandwidth, and statistical basis, and whether the limit applies per platform; a limit, a
coordination trigger, and a separation distance computed in a study are three different objects.
The APT report shows how a limit turns into a deployment calculation: to meet the
$-111$~dB(W/(m$^2\cdot$MHz)) pfd limit for IMT mobile stations in 1.7--2.1~GHz with Rec.\
ITU-R P.619 at 20\% of time, a HIBS with all seven beams active needs 199~km of horizontal
separation between its nadir and the border, and none when four of the seven beams are
suppressed; clutter and vegetation loss reduce the separation by 90--130~km~\cite[Sec.~6.1.1.3,
Tables~20--21, Figs.~9, 11]{A106}. These are worked examples from a regional technical report
under stated propagation and antenna assumptions, not a statutory set-back distance. Where a
Resolution allows an affected administration to agree to a higher level, only that provision is
negotiable; the condition is not generalized to every limit in the band.

Four ways of lowering the radiation toward a protected direction recur: reducing the power of the
beams concerned, changing their pointing or the coverage contour, switching beams off or
restricting their resources, and, where the array supports it, placing a protected direction in
the pattern. Each carries a service cost that is reported with the interference result: the
beam-suppression case of~\cite{A106} removes the separation requirement, but the four suppressed
beams no longer serve their cells, and the report does not evaluate the lost coverage. Because the
service-area edge and the border need not coincide, the beams to be controlled are selected by the
protected position and the radiation coupling toward it, not by their position in the cell
layout. A shorter separation distance is a protection result, not evidence that the HAPS service
is unchanged.

Under one protection standard, distance, frequency offset, power, and beam configuration are
substitutable only within a given model (Fig.~\ref{fig:sep-dist}(b) and (c)). The cochannel separation of a HAPS from a 2.6-GHz TDD
network depends on the duplex state as much as on the geometry: 120~km synchronized against
150~km unsynchronized at $I/N$, and 60~km against about 185~km at a 5\% spectral efficiency
loss, in the urban layout~\cite[Tables~VI--VII]{A62}. Frequency offset and position interact in
the same way in the IMT-2000 study, where the required offset is largest 14~km off the nadir rather
than at the nadir~\cite[Figs.~7--8]{A95}. The IMT-2000-era method for cochannel separation set the distance between coverage contours
from the forward-link C/I of a cellular mobile at the border; at its $C/I=-17.4$~dB criterion, the
distance grows from 7.2 to 17.4~km as the HAPS power per user increases from 10 to
200~mW~\cite[Table~3]{A3}. As the
substitution rate depends on the emission mask, the receiver, the antenna patterns, and the
propagation conditions, it does not reduce to a fixed exchange rate between megahertz and
kilometers, and the sidelobe structure can make the interference nonmonotonic in distance.

\subsection{Joint Radio Resource Coordination}
\label{sec:access-coord}

The studies in this subsection are compared in terms of which controllable variables they
use, under which protection constraint, and to improve which service measure. Three kinds of work are
distinguished: comparisons of fixed configurations, coordination rules applied at
run time, and the joint optimization of several variables. Each study is classified by its decision
variables, objective, protection constraint, information requirement, and controlling entity
(Table~\ref{tab:access-objectives}); a parameter sweep is reported as such, and a higher system
sum rate is not by itself an improvement of coexistence for both sides.

The variables are platform, per-beam, and terminal power, the band split, subcarrier allocation
and reuse pattern, and the share of resources each system may use; the constraints are the power
budget, the total bandwidth, and the protection of terrestrial receivers; and the comparison asks
what isolation costs in usable bandwidth and whether uplink and downlink are configured apart.
In the reuse-pattern comparison for three 16-beam HAPSs over 27 gNBs at actual Okinawa sites, the
best-performing pattern among those evaluated differs by direction, and the same choice sets the
interbeam and the intersystem interference~\cite[Figs.~4--5]{A53}. Power-optimization studies
are grouped by objective and constraint in Table~\ref{tab:access-objectives}.

Association changes the serving link, the load, the scheduling, and the active resources, so it is
judged after these are recomputed, by rate, completion, deadline, or drop objectives, and with
the forwarding, handover, and control costs of any uplink--downlink split. The traffic-driven
design of~\cite{A39} associates and schedules FTP users to minimize the file drop rate and moves
load off the HAPS; its intertier interference is not quantified, so no interference reduction is
attributed to it. Abstract-level studies on throughput-satisfaction association and on joint
association and beamforming indicate the direction only~\cite{A34,A25}.

Spatial studies are ordered by how they spend array degrees of freedom: beam pointing and
activation, fixed or user-distribution-driven nulls, the number and placement of nulls, and
subarray partitioning with multiuser precoding. Fixed nulls toward base stations protect base-station azimuths; they consume spatial degrees of freedom and may lower HAPS performance, as reported for the ten-base-station setting of~\cite{A17}; null sweeping adds a switching schedule and a scheduling interface at the
base stations, with gains relative to one fixed null~\cite{A18}; distribution-driven placement
adds user positions as an input, with gains relative to the null-sweeping baseline of the same
paper~\cite{A28}; and~\cite{A32} evaluates subarray-based precoding in a multi-HAPS deployment, without the record settling whether the platforms exchange information. Fixed nulls need only the protected directions, distribution-driven nulls further depend on position updates, and coordinated scheduling requires the terrestrial base stations to take part in execution; what each protects (an azimuth, a user, or an area) and whether it opens holes in the HAPS's own coverage differ accordingly. The numerical gains are given in Section~\ref{sec:dl-coex} and are not
chained across different baselines.

\label{sec:access-duplex}Time acts in two ways. Within a fixed duplex configuration, beam switching, null switching,
user scheduling, and resource muting are coordinated: the null-ON/OFF scheme forms nulls toward
the base stations only on null-on resources and serves the users near them on null-off
resources, substantially reducing the coverage holes at a small capacity cost~\cite{A29}. Changing the
transmit--receive direction, through TDD slot alignment, uplink--downlink ratio, or a reversed
arrangement, changes which paths are active (Section~\ref{sec:fund-duplex}); unsynchronized TDD
raises the required separation in the 2.6~GHz study~\cite{A62}, and in the reverse-TDD
framework of~\cite{A36} the HAPS and the terrestrial base station transmit in opposite directions,
so that base-station-to-platform and terminal-to-terminal paths replace the base-station-to-terminal
paths; its near interference-free uplink and downlink SINRs are obtained under 3GPP channel models
and a large-system approximation and are specific to those paths and that model. Fixed-cycle patterns and state-adaptive updates are compared by throughput, coverage,
delay, and fairness, by the synchronization and exchange they need, and by the users deferred or
left unserved; a repeating fixed pattern is not dynamic control.

Sum rate, minimum-user or fairness objectives, and coverage objectives are not interchangeable, and each hides a different cost (Table~\ref{tab:access-objectives}): a sum-rate gain may concentrate loss on one system or on
weak users; a minimum-rate, low-percentile, or proportional-fair objective each protects a
different population; a coverage objective depends on its threshold, load, and resource budget;
a service-quality objective (completion, drop, or delay) depends on the arrival process, file size,
and deadline; and terrestrial protection enters as a hard constraint, a penalty, or a post-hoc
check, which the table states per study. Energy objectives are not represented among the studies
compared here and are left as an uncovered dimension rather than filled by analogy.

Implementations differ in (i) who decides and executes, (ii) whether positions, statistical channel state information (CSI), instantaneous CSI, or interference estimation parameters are used, and (iii) the content, rate, quantization, and delay of the exchange; a centralized and a distributed solution are comparable only on the same information and resource budget. The
coordinated null-forming variant that sends each BS two interference-estimation-model
parameters per resource instead of the precoding matrix reduces the number of exchanged control parameters
from 4\,704 to 12 per resource, at a terrestrial SINR of 10.43 against 10.45~dB at the median and
3.13 against 3.25~dB at the 5th percentile for the full-exchange scheme~\cite[Table~II, Fig.~5]{A21}. A
reduction in parameter count does not translate one-to-one into a reduction in bit rate or
latency, which depend on quantization and signaling design. A distributed proportional-fair
beamforming design on local CSI for four macro BSs and one HAPS reaches 18.1~bit/(s$\cdot$Hz)
per user against 20.9 for the centralized benchmark, with about 48 real scalars exchanged per
BS against about 512 (macro) and 2\,048 (HAPS) for the centralized
solution~\cite[Fig.~4, Table~III]{A38}; the record does not state whether the two controllers hold the same information and whether the scalar counts refer to the same exchange period.

\begin{table*}[!tp]
\caption{Access-link coordination studies: decision variables, optimization objective or evaluation metric, protection mechanism or explicit constraint, information and coordination scope, and results and limits}
\label{tab:access-objectives}
\centering\footnotesize
\begin{tabularx}{\textwidth}{@{}lXXXXX@{}}
\toprule
Study & Decision variables & Optimization objective / evaluation metric & Protection mechanism / explicit constraint & Information and coordination scope & Results and implementation limits \\
\midrule
\cite{A53} & frequency-reuse pattern per beam & evaluated: total DL and UL throughput & none; interbeam and intersystem $I/N$ reported & gNB locations and HAPS footprints used in reuse-pattern design & best-performing pattern differs by direction; graphical results only \\
\cite{A17} & precoder (null directions) & optimized: MMSE precoding under null constraints; evaluated: terrestrial and HAPS user SINR, capacity & nulls toward BS directions; terrestrial-user performance evaluated & BS positions, HAPS-user CSI; HAPS-side & terrestrial SINR kept; HAPS capacity reduced in the reported setting \\
\cite{A18} & null positions over time--frequency; BS scheduling & evaluated: median and 5th-percentile terrestrial-user SINR, capacity & resource-dependent nulls with BS scheduling; terrestrial performance evaluated & BS positions; HAPS precoding information sent to BSs & gains relative to one fixed null; requires BS-side scheduling interface \\
\cite{A28} & null positions from user clusters & evaluated: first-decile terrestrial-user SINR & null placement using user clusters; terrestrial performance evaluated & terrestrial user positions at the HAPS & gains relative to null sweeping; position information ages with mobility \\
\cite{A29} & null-on/off resource split; BS user placement & evaluated: HAPS area coverage, total capacity, terrestrial 5th-percentile SINR & nulling on selected resources; terrestrial performance checked across the resource split & BS positions; coordinated scheduling & coverage holes substantially reduced at $\le3.5\%$ capacity cost; 25\% null-off resources \\
\cite{A57} & per-cell beamwidth and direction & optimized: weighted user and area coverage (GA) & explicit constraint on the 5th-percentile SINR degradation of terrestrial users per BS area & BS and user positions (population data); HAPS-side & constraint-violation rate 0\% vs 15--27\% (direction-only GA) and 30--58\% (K-means); offline GA \\
\cite{A39} & user association; scheduling & optimized: file drop rate & none; intertier interference not quantified & load and traffic state at BSs and users; decentralized & drop rate lowered, load moved off the HAPS \\
\cite{A21} & null positions; two model parameters per resource & evaluated: terrestrial-user SINR at reduced signaling & coordinated null-forming with reduced information exchange & per-resource parameters to BSs & 4\,704 to 12 parameters per resource at 0.02/0.12~dB SINR cost \\
\cite{A38} & beamforming at BSs and HAPS & optimized: proportional-fair utility & none explicit; implicit in the utility & local CSI per BS; limited exchange & 18.1 vs 20.9~bit/(s$\cdot$Hz) per user; 48 vs 512/2\,048 scalars per BS \\
\bottomrule
\end{tabularx}
\end{table*}

\subsection{Experimental Demonstrations and Practical Lessons}
\label{sec:access-experiments}

The experimental record is organized by what each test validates: propagation and
received interference measurements, antenna pattern and spatial suppression tests, service tests
on the real links of both systems, and field observations of a live network. Each is read as setup,
measured quantity, technique, result, and extrapolation limit (Table~\ref{tab:access-trials});
the flight test planned in~\cite{A52} is a program item, not a completed validation.

\begin{table*}[!tp]
\caption{Access-link trials: platform, measured quantities, control and synchronization interface, validated results, and limits}
\label{tab:access-trials}
\centering\footnotesize
\begin{tabularx}{\textwidth}{@{}lXXXXX@{}}
\toprule
Study & Platform / height / band & Measured quantity & Control and synchronization interface & Validated result & Extrapolation or implementation limit \\
\midrule
\cite{A27} & 36-element array on a turntable, 20~m, 1.8~GHz FDD; 1/1000-scale geometry & normalized received power toward BS and user azimuths & azimuth-based CSI-free precoder; optical fiber in place of the feeder link; footprint fixation off & $-21.0$ to $-27.7$~dB toward BS azimuths vs $-13.1$ to $-24.3$~dB for ZF; $\approx19$~dB interbeam suppression & no terrestrial service as victim; angles reproduced, not propagation or load \\
\cite{A31} & 36-element array on a tethered balloon, 250~m, 1.8~GHz FDD; one 5G BS at 860~m & reported suppression and gain cost; measured terrestrial-user SINR and throughput & beam and null azimuths updated per slot from GNSS position and heading & suppression toward the BS 17.7--19.1~dB, gain cost 2.4--2.5~dB; terrestrial-user SINR $+9$--14~dB, throughput $\times$1.6--2.6; aerial-user throughput 70 to 67~Mbit/s & low-altitude surrogate; one user each side; balloon motion only \\
\cite{A8} & ground measurements, 1.5~GHz GPS excess loss, urban and rural & excess loss vs elevation; terrestrial signal and interference levels & none (analysis) & terrestrial SINR unchanged in urban, degraded in rural layout at 2~GHz & HAPS term modeled, not measured \\
\cite{A9} & helicopter, 1--3~km, 2~GHz & aggregate terrestrial uplink interference & none (measurement); guard-RB scheme evaluated with measured UE emissions & estimated urban median $-99.5$~dBm/PRB at 20~km, 18.5~dB above noise & extrapolated to 20~km, not measured there \\
\cite{A101} & solar aircraft, 20~km, 2~GHz W-CDMA; transparent transponders & onboard $C/(N+I)$ under cochannel GSM from $\approx200$~km & no cross-system coordination reported; receive array changed between flights & links failed at $C/(N+I)\approx-0.5$~dB; low-sidelobe array cut sidelobe $\approx10$~dB, links set up & one band and interferer type; transparent payload \\
\cite{A70} & Loon balloons, $\approx20$~km, LTE band 28 over live networks & eNB on/off tests; partner KPIs; uplink noise indicator & terminal reselection; operator KPI reporting & no observable degradation under tested conditions & simulations reported separately; uplink indicator uncalibrated, relative only \\
\bottomrule
\end{tabularx}
\end{table*}

The experiments verify different layers. The turntable trial validates the array function
through normalized received-power measurements of a CSI-free precoder toward five base-station
azimuths, $-21.0$ to $-27.7$~dB against $-13.1$ to $-24.3$~dB for conventional zero-forcing, with about 19~dB of
interbeam suppression for five users~\cite[Table~III, Figs.~9--10]{A27}; no terrestrial network
receives service during the test. The balloon trial additionally evaluates SINR and throughput on
operating links: over five runs with the balloon moving, the measured suppression toward the terrestrial base station was 17.7--19.1~dB at a gain cost of 2.4--2.5~dB toward the aerial user~\cite[Tables~II--III]{A31}, the terrestrial user's SINR recovered by
about 9--14~dB to its aerial-BS-off level and its throughput rose 1.6--2.6 times, while the aerial user's throughput fell from 70 to 67~Mbit/s~\cite[Figs.~8--9]{A31}. The 2~GHz measurement campaign supplies the uplink
side: measurements at helicopter altitudes of 1--3~km were extrapolated to 20~km, yielding an
estimated urban median aggregate terminal interference of $-99.5$~dBm/PRB, about 18.5~dB above noise~\cite{A9}; on
the downlink side, GPS excess-loss measurements at 1.5~GHz feed a 2~GHz link budget in which the
terrestrial SINR is unchanged in the urban and degraded in the rural layout~\cite[Figs.~7--9]{A8}.
The 2005 flight is a documented demonstration of an airborne receiver at 20~km under cochannel
interference: GSM carriers from base stations about 200~km away arrived at the level of the wanted terminal signal, giving $C/(N+I)\approx-0.5$~dB against the 4.2~dB needed, and a nine-element low-sidelobe receive array cut the sidelobe toward the
interference by about 10~dB without losing gain toward the terminal, after which voice and
64~kb/s video links were set up~\cite[Secs.~IV-A--C, Figs.~17, 19, 21]{A101}. The Loon study
combines model-based analysis with field observations: its simulations show different outcomes
for a 37-sector and a three-tower rural layout, the latter degraded unless terminals reselect;
separately, eNB on/off tests and partner-network KPIs in Peru showed no observable degradation
under the tested conditions, and the uplink noise indicator is uncalibrated and usable only for
relative comparison~\cite[Secs.~3.1.3, 4.2]{A70}.

Five quantities are kept in order: the simulated pattern, the measured normalized directional
power, the interference-power reduction relative to a baseline, the SINR improvement at the
victim, and the throughput recovered, each with the gain lost toward the served user. The balloon trial reports the measured SINR and throughput change on both sides, the turntable trial the normalized directional power only. An implementation gap is
discussed only where a simulation and a measurement share conditions; otherwise the two are
reported as different validation scopes. Calibration, mutual coupling, finite precision, attitude error, and multipath bound the realized null; the trials above tested array rotation and balloon motion, not the remaining factors.
The two trials form a sequence from array function to real-link performance, not a repetition
under the same conditions, since the arrays, geometries, and normalization differ. The
low-sidelobe receive array of~\cite{A101} is a receive-side measure and is reported separately
from transmit nulling.

The interfaces realized in the trials are recorded apart from those proposed in system designs.
The balloon trial updates beam and null azimuths every slot from the platform's GNSS position and
heading, so the protected direction is derived from known base-station coordinates rather than
from channel feedback~\cite[Sec.~VI]{A31}; the turntable trial uses azimuths for the same purpose
and an optical fiber in place of the feeder link, so it does not validate coordination under real
feeder delay, and footprint fixation was not enabled, so it does not validate coverage holding
under motion~\cite{A27}. What a HAPS-side or ground-side processor would carry in a deployment,
how array weights are calibrated and updated, and how scheduling patterns are shared and aligned
remain design statements in the system papers~\cite{A18,A21,A29}.

User movement, platform translation, attitude change, and array rotation are separate effects,
each with its trajectory, duration, update rate, and service interruptions to record. The balloon
trial observes nulling under balloon motion with per-slot updates~\cite{A31}; it does not show
that fast-moving users or long trajectories are covered, and the turntable trial rotates the
array without platform motion~\cite{A27}.

Between a 20~m turntable, a 250~m balloon, a 3~km helicopter, and a stratospheric platform, the
height, distance, elevation, propagation, visible interferer population, array size, and control
delay all change. A scaled layout validates particular angular relations but does not reproduce
propagation loss, spatial aggregation, or network load, and a stratospheric test remains bounded
by its band, equipment, and test range. Future empirical work must validate, in one setting,
the interference reduction, the recovery of the protected service, the cost to the HAPS's own
service, and the control conditions under which the mechanism ran.

\subsection{Summary and Design Implications}
\label{sec:access-summary}

The choice of mechanism on the access link is set jointly by the dominant interference path, the
protected party, and the control capability available. The pairings met in this section are conditional choices rather than rankings. Few victims
with known directions call for directional suppression, power control, or local reuse, resting on
accurate direction information. Clustered users with obtainable positions call for
distribution-driven nulls and coordinated scheduling, limited by mobility, information aging, and
the control exchange. The wide-area terminal aggregate at the HAPS uplink calls for receive beams,
power control, and resource separation, resting on the activity model, spatial separability, and
authority over the terminals. HAPS users close to terrestrial BSs call for a terminal
power constraint or an association or resource adjustment that meets the HAPS uplink margin and
the terrestrial protection together. Adjacent-band deployment calls for better leakage and
selectivity or a frequency offset, at an equipment and spectrum cost. Deployment near a border
calls for directional power limits, beam control, and coordination under the applicable provision
and evaluation point, with the service loss counted. An uneven load with a coordination
interface calls for association, scheduling, and joint allocation, limited by the traffic model,
the information scope, and the execution delay.


Six classes of assumptions move the conclusions most: (1)~user distribution, activity, and power
control; (2)~antenna patterns and position or CSI error; (3)~propagation, blockage, and spatial
correlation; (4)~control authority, information exchange, and delay; (5)~reference bandwidth, time
statistic, and aggregation scope; and (6)~the service metrics and baselines on both sides. Regarding
the scope of the evidence, meeting a protection metric in one direction, obtaining a null in one direction, or
raising the system sum rate each describes one side; the coexistence outcome is judged only
together with the service performance on the other side. In the terms of Section~\ref{sec:design},
the access link is where principles~\ref{P:agg}, \ref{P:info}, and \ref{P:two} are most often
tested and most often left unverified: the victims are many and move, the information that nulling
and scheduling assume ages fastest, and most reported gains are one-sided. Section~\ref{sec:feeder} turns to feeder links, whose fixed sites, directional antennas, and
different protected parties change both the dominant paths and the available controls.

\section{Feeder-Link Coexistence with Terrestrial Systems}
\label{sec:feeder}

The feeder link connects the HAPS to its ground gateways and carries the backhaul or fronthaul
of access traffic. This section treats coexistence with terrestrial fixed links, fixed
wireless access (FWA), and related terrestrial systems; sharing with satellite services is treated
in Section~\ref{sec:sat}. A fixed access terminal is distinguished from a feeder gateway by
communication function, not by being fixed or directional; thus, the fixed terminal links of the
FS HAPS bands remain access links. Throughout, ``feeder uplink'' means
gateway\,$\to$\,HAPS and ``feeder downlink'' HAPS\,$\to$\,gateway.

\subsection{Feeder-Link Characteristics and Interference Geometry}
\label{sec:feeder-geom}

Four properties separate the feeder link from the access link of Section~\ref{sec:access}.
Gateways are few, and their sites are chosen from a candidate set; hence, siting, azimuth, and terrain
can shape the coupling within the limits of backhaul, power, land, and licensing. As a gateway carries
the aggregated traffic of many access users, a loss of feeder capacity or availability reaches
several users at once, and the receiver metric is read together with the traffic it carries; this
does not make the gateway an aggregate of interferers. The antennas, bandwidths, and transmit
configurations differ from those of access users, and their power, pattern, and activity are therefore not
reused: The 6~GHz reference system uses phased-array gains of 30~dBi at the platform and 47~dBi at
the gateway, with up to 8~dB of power control, up to five same-frequency gateways per platform, and
gateway elevations of 30$^\circ$ or more~\cite{R46}. The Japanese 38~GHz conditions fix a
10$^\circ$ minimum gateway elevation~\cite{R21}. Finally, the availability target shapes link
design through fade margin, power control, and site diversity, each of which changes the
interference state. Few gateways do not imply little interference: In the 6~GHz worst-case
geometry, the gateway, not the platform, is the stronger interferer into a terrestrial
receiver~\cite[Secs.~V--VI]{B2}, \cite[Sec.~5]{B12}.

\begin{figure*}[!tp]
\centering
\includegraphics[width=\textwidth]{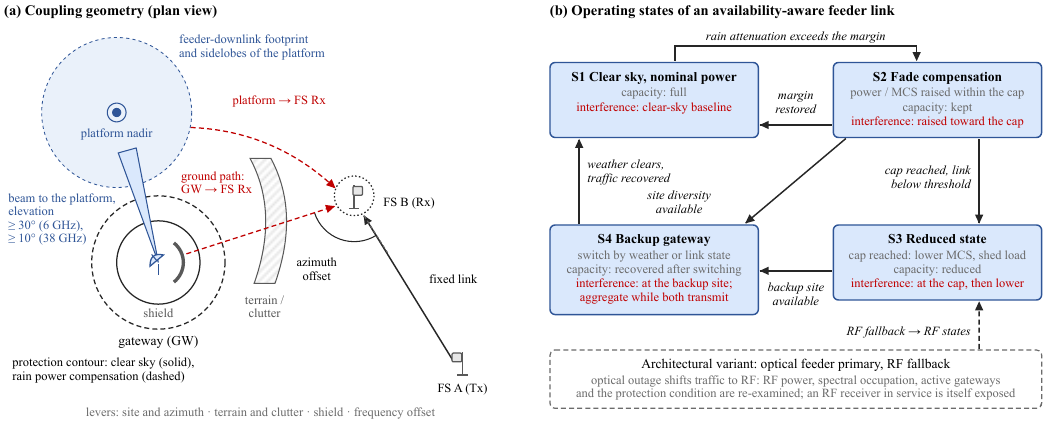}
\caption{Feeder-link coexistence. (a) Plan view of a feeder gateway next to a terrestrial fixed link: The ground
path gateway\,$\to$\,FS receiver depends on the terrestrial antenna's azimuth, terrain, clutter, gateway shield,
and frequency offset, while the platform's feeder downlink reaches terrestrial receivers through its footprint
and sidelobes; the protection contour of the gateway grows when rain power compensation is active
(Sections~\ref{sec:feeder-fs} and~\ref{sec:feeder-mitig}). (b) Operating states of an availability-aware feeder link
with the conditions that move the link between them (Section~\ref{sec:feeder-avail}); each state carries its own
capacity and its own external interference condition, which is rechecked rather than assumed from a clear sky.
Solid lines are wanted links, dashed red lines are interference paths, and the dotted ring is the victim receiver. GW: gateway; FS: fixed service; Rx: receiver; MCS: modulation and coding scheme; RF: radio frequency.}
\label{fig:feeder}
\end{figure*}

Four interference paths involve three receiver classes: the platform, the gateway, and the
terrestrial receiver (Fig.~\ref{fig:scenario}(c) draws the third path and Fig.~\ref{fig:feeder}(a) the
ground path). The platform, while receiving the feeder uplink, may be reached by terrestrial fixed or
FWA transmitters; the gateway, while receiving the feeder downlink, may be reached by terrestrial
transmitters over ground paths~\cite{B3}; the terrestrial receiver may be reached by the gateway's
uplink transmission~\cite{B20,B21} and by the platform's feeder-downlink
transmission~\cite{B22,B28}. An analysis of the gateway alone does not cover the platform's
emissions. Every path requires spectral coupling, simultaneous transmission and reception, and
spatial coupling, and none exists in every band or duplex arrangement (Fig.~\ref{fig:feeder}(a) draws the
gateway and platform paths into a terrestrial receiver and the deployment levers that act on them).

Strong directivity changes the coupling at both ends rather than removing it. A gateway points
at the platform and a terrestrial fixed station at its partner on the ground, which can provide
isolation, but the actual isolation is the product of both patterns at the actual off-axis
angles (Section~\ref{sec:fund-geom}), so ``air-pointing versus horizontal'' is not a verdict;
main-beam-to-main-beam, main-beam-to-sidelobe, and sidelobe-to-sidelobe couplings are identified
separately. Platform drift, attitude change, and gateway tracking error move both the wanted and
the interfering gains; in the V-band user-link studies the interference level is ordered by the
platform instability model, highest for a circling aircraft and lowest for an
airship~\cite[Figs.~3--5]{B18}, an observation that carries over to feeder beams. Fixed ground
endpoints do not make the coupling static.

The availability requirement enters the interference model through a chain: target
availability sets the fade margin and power strategy, which set the active sites and radiated
state, which set the coexistence condition. Clear-sky nominal power, hardware maximum, and the
power-control rule are distinguished; at 21.4--22~GHz the Resolution permits the e.i.r.p. to
exceed the clear-sky value by up to 20~dB to compensate rain fade, under its stated
conditions~\cite{R40}, \cite{B3}, and at 6~GHz the gateway separation from fixed links grows from
730~m in clear sky to 1\,850~m in rain because of that compensation~\cite[Table~12]{B29}. The
same weather attenuates some interference paths, so neither ``rain reduces interference'' nor
``maximum power is always radiated'' is assumed. Primary--backup switching and simultaneous
multigateway operation define different active sets. The external-interference protection
criteria are recorded separately from the feeder service-availability target: the 6~GHz gateway
links are specified with $C/I_{\mathrm{EX}}\ge27$~dB for at least 80\% and $\ge12$~dB for all but
0.001\% of the time~\cite{R46}, while the fixed-service victim is protected at a long-term $I/N$
of $-17.5$~dB~\cite{B29}; meeting a $C/I$ criterion alone does not establish end-to-end
availability.

The comparison unit used in the rest of this section is the feeder direction, interfering
transmitter, victim receiver and its wanted link, gateway site, both antenna
pointings, propagation condition, transmit activity and power state, protection
criterion, and feeder availability requirement. Section~\ref{sec:feeder-fs} initially addresses the
fixed-link and FWA cases, where the site and antenna geometry are most explicit.

\subsection{Sharing with Terrestrial Fixed Links and FWA}
\label{sec:feeder-fs}

The question is which conditions produce strong coupling, how studies evaluate it, and what
deployment a resulting protection distance can support. Table~\ref{tab:feeder-fs} lists
studies in which the HAPS ground station is identified as a gateway; studies that analyze a HAPS
ground station or platform beam of an unstated role~\cite{B4,B19,B25,B33,B37} are drawn on for their
methods only, and their distances are not read as feeder-link results.

A point-to-point fixed link has two named stations, a transmit direction, a receive pointing and
a duplex arrangement; an FWA system has an access station and fixed user terminals whose sector
layout, number, activity, and directivity differ. The studies also differ in whom they protect:
most protect the terrestrial receiver only~\cite{B2,B10,B20,B21,B22,B28,B29}, and the ITU-R study
at 21.4--22~GHz evaluates both the fixed-service receiver and the HAPS ground station as
victims~\cite{B3}. A separation obtained for one receiver is not transferred to another: in the
38~GHz domestic study a gateway at 10$^\circ$ elevation needs 36~km from FWA and 22~km from a 5G
base station under the same method~\cite[Tables~2.3-2, 2.6-2]{B27}, and the 28/31~GHz
single-entry method, in which the ground-station role is not stated, gives distances that differ
by more than an order of magnitude between an FWA base station and a subscriber station pointing
along the ground~\cite[Figs.~6, 7, 9]{B33}.

Three distances are kept apart: gateway to terrestrial station, platform to terrestrial station
(slant range), and terrestrial station to the platform nadir. In the 6~GHz worst-case geometry,
with the gateway at the 36~km coverage edge, a terrestrial receiver on the nadir--gateway line is
protected from the platform and from the gateway only inside a 3~km zone between 15 and 18~km
from the nadir~\cite[Figs.~5--7]{B2}; the record notes internal inconsistencies in that study's
frequency, threshold, and isolation values, so the result is reported, not relied on. The azimuth
of the terrestrial antenna dominates every siting result: the gateway--FWA separation at
$I/N=-10$~dB falls by more than an order of magnitude between 30$^\circ$ and 150$^\circ$ azimuth
(182 to 5~km~\cite[Fig.~9]{B21}; 188 to 53~km between 30$^\circ$ and 90$^\circ$ in a 28/31~GHz
siting study~\cite[Fig.~8]{B8}), and a fixed-link antenna turned 30$^\circ$ off the gateway
direction needs 0.4~km instead of 10~km~\cite[Table~2, Sec.~3.3]{B20}. Whether main-beam
alignment is an attainable configuration, a conservative envelope, or only a minimum-coupling-loss
assumption is stated for each result. A protection region is accordingly directional: the mapped
$I/N=-17$~dB region of the 6~GHz platform downlink spans 28--50~km from the nadir for any azimuth
with the gateway at 36~km, but with the outer gateway it reaches about 160~km on some azimuths and
a sidelobe-coupling region appears at 420--600~km~\cite[Figs.~2, 4--5]{B22}; a single circular
radius would hide the dangerous azimuths. Moving a gateway or repointing its antenna is checked
against the wanted feeder link's capacity and availability, which the siting studies do not
always do.

The air-to-ground and the ground-to-ground paths are modeled apart (Section~\ref{sec:fund-prop}).
On ground paths the propagation model, the terrain, and the antenna height move the result by an
order of magnitude: the 38~GHz gateway--base-station separation falls from 22~km with the generic
method to 6~km with an assumed 20~dB gateway shield, and the gateway--FWA separation from 36~km to
about 6~km in a site-specific terrain-and-building simulation of one district~\cite[Tables~2.3-2,
2.6-2, 2.11-8/9, Secs.~2.11.3--2.11.4]{B27}; at 6~GHz the gateway--fixed-link separation falls
from 22 to 1.4~km as the fixed antenna's height above clutter falls from 20 to
5~m~\cite[Table~2]{B20}. A known terrain profile gives a site-specific result; a generic
deployment assumption gives an envelope; and terrain that blocks a ground path may also constrain
gateway placement and feeder visibility. The time percentage of the propagation model matches the
criterion's statistic: the 21.4--22~GHz FS criterion is $I/N=-10$~dB for no more than 20\% of the
time with a $+10$~dB short-term value~\cite{B3}, and a median-loss result is not a low-probability
exceedance guarantee. Above 20~GHz, gaseous and rain attenuation change the tail; in the rain case
of~\cite{B21} the gateway--FWA $I/N$ falls below the clear-sky value and is negligible beyond
150$^\circ$ azimuth~\cite[Fig.~10]{B21}.

Compliance of one gateway or one fixed station does not establish compliance of a deployment.
In the evaluated five-gateway downlink configuration at 6~GHz, in which the platform transmits
toward five gateways at 36~km, the mapped coordination and exclusion areas were approximately
five times those of the single-gateway case, with no additional regions attributed to
aggregation, a conclusion limited to that beam layout and the Res.~221 pattern~\cite[Table~4]{B28};
the Japanese study evaluates nine and 107 platforms as separate configurations and judges the
latter difficult cochannel~\cite[Secs.~2.11.1, 2.11.3]{B27}. For the platform receiver the sum
runs over the terrestrial transmitters inside the receive beam and along its sidelobes; the
probabilistic FWA-into-platform study, whose beam role is not stated, shows the method, with
required distances of 395--474~km at $i/N=-15$~dB depending on whether station positions are
deterministic or random~\cite[Fig.~3]{B37}, and the companion study into an FWA receiver shows a
deterministic 330~km falling to 61--70~km at exceedance probabilities of $10^{-5}$ to
$10^{-8}$~\cite[Fig.~6]{B19}. The aggregate of one system is distinguished from that of several,
which fixes what can be coordinated, and several gateways do not imply joint reception unless the
signals, synchronization, and processing are provided.

Three outputs appear in the literature and are not interchangeable. A deterministic separation
distance holds for a stated geometry, propagation, and transmit state, and is read with whether it
assumed worst-case alignment, maximum power, and a single interferer. A statistical protection
distance holds for a stated deployment distribution and allowed exceedance probability, and is
read with the random variables, the probability basis, and the tail treatment~\cite{B19,B37}. A
site-specific protection region identifies the unusable or coordination zones for named sites and
antennas, as in the 6~GHz coordination-area maps~\cite{B22,B28} and the district simulation
of~\cite{B27}, and changes with terrain, directivity, existing stations, and configuration. Each
value is recorded with the protected party, direction, frequency, reference bandwidth, and
criterion; a coordination-trigger distance and a distance that guarantees the criterion are
recorded apart; distances from different studies are not ranked as method quality; where
interference is nonmonotonic in distance, as in the sidelobe region of~\cite{B22}, the feasible
region or azimuth-dependent boundary is reported; and a protection region that removes candidate
gateway sites is followed by a check that the remaining sites still meet the feeder service
requirement.

Where one strong coupling path dominates, site, azimuth, shielding, and frequency offset are
checked first (Fig.~\ref{fig:feeder}(a)): For an 11~MHz gateway carrier into a 7~MHz fixed-link receiver at 6~GHz, cochannel
operation needs 7~km, adjacent-channel operation at 6~km needs at least 10~MHz of carrier
offset, and this offset lowers the INR by 27.5~dB~\cite[Fig.~4]{B10}; a measured gateway shield
provides an average of 31.13~dB over 38.0--39.5~GHz with the main beam at 20$^\circ$
elevation~\cite[Ref.~1]{B27}. Where multistation aggregation dominates, the per-station separation
is supplemented by limits on the simultaneously active set, power, or reuse, as the
platform power reduction and pfd values proposed for the 6~GHz downlink illustrate within that
study's model~\cite[Sec.~VI]{B22}. In high-availability feeder designs, adding fade margin raises
the radiated power, while site diversity changes which gateways are active and may increase
their number when simultaneous transmission is used. A feasible deployment meets the terrestrial
protection criterion and feeder service requirement at the same time.

\begin{table*}[!tp]
\caption{Feeder-link sharing studies with terrestrial fixed links and FWA (gateway role identified in the source)}
\label{tab:feeder-fs}
\centering\scriptsize
\begin{tabularx}{\textwidth}{@{}lXXXXlXX@{}}
\toprule
Study & HAPS link role and interference path & Fixed-link / FWA configuration & Site and antenna conditions & Propagation and time basis & Scope & Criterion & Distance or region result and limits \\
\midrule
\cite{B2} & feeder DL transmitter P$\to$FS; feeder UL transmitter GW$\to$FS, 6~GHz & one WiMAX/FS receiver on the nadir--gateway line & gateway at 36~km edge; worst-case alignment & free space, clear sky & single & $I/N=-10$~dB & reported: 15~km from nadir (platform), 18~km from gateway, 3~km zone; record notes value inconsistencies \\
\cite{B10} & feeder UL transmitter GW$\to$FS, 6~GHz & FS receiver 1.75--14~MHz & cochannel and offset carriers & not stated & single & INR $-17.5$~dB & 9~km cochannel (3.5~MHz FS); 7~km cochannel and 6~km with $\ge10$~MHz offset (7~MHz FS); offset gives 27.5~dB \\
\cite{B12} & feeder DL transmitter P$\to$FS; feeder UL transmitter GW$\to$FS, adjacent channel, 6~GHz & one terrestrial receiver on the nadir--gateway line & ACS 56~dB, ACLR 50~dB & not stated & single & $\le-147$~dBW per 10~MHz; INR $-10$~dB & coexistence region 10--22~km from nadir; gateway more severe; reference point ambiguous in source \\
\cite{B20} & feeder UL transmitter GW$\to$FS, 6~GHz & one FS station pointing at the gateway & FS antenna height 5--20~m, off-axis 0--30$^\circ$ & clutter height; Monte Carlo & single & INR $-17.5$~dB; MCL 180.5~dB & 22 to 1.4~km (height), 10 to 0.4~km (azimuth); 11--31\% interference probability \\
\cite{B21} & feeder UL transmitter GW$\to$FWA & one FWA terminal & azimuth 30--150$^\circ$ & clear sky and rain & single & $I/N=-10$~dB & 182 / 50 / 5~km at 30$^\circ$ / 90$^\circ$ / $\ge150^\circ$; rain lowers $I/N$ \\
\cite{B8} & feeder UL transmitter GW$\to$FWA, 28/31~GHz & one FWA station & FWA azimuth 30--90$^\circ$; gateways at 30$^\circ$/60$^\circ$ elevation & clear sky & single & $I/N=-10$~dB & 188 / 119 / 53~km; FSS named, not modeled \\
\cite{B22} & feeder DL transmitter P$\to$FS, 6.5~GHz & point-to-point FS receivers, mapped & gateway at 36~km (60$^\circ$) or 75$^\circ$ off-nadir & not stated & single & $I/N=-17$~dB (apportioned) & 28--50~km all azimuths; up to 160~km and 420--600~km sidelobe region for the outer gateway; aggregate case not supported in text \\
\cite{B28} & feeder DL transmitter P$\to$FS, 6.5~GHz & point-to-point FS (45~dBi), mapped & one or five gateways at 36~km; one at 76~km & not stated & single; five-gateway DL & $I/N$ $-20$ to $-14$~dB & 50.4~km$^2$ coordination / 6.6~km$^2$ exclusion per gateway at $-20$~dB; $\approx\times5$ for five gateways; 76~km case inputs inconsistent \\
\cite{B29} & feeder DL transmitter P$\to$FS; feeder UL transmitter GW$\to$FS, 6~GHz & conventional P-P FWS & five gateways, elevation $\ge30^\circ$ & clear sky and rain & single & $I/N=-17.5$~dB & platform e.i.r.p. $-0.5$~dBW/10~MHz; gateway 730~m (clear) to 1\,850~m (rain) \\
\cite{B3} & feeder DL transmitter P$\to$FS; feeder DL victim FS$\to$GW, 21.4--22~GHz & FS receivers; HAPS GW (and CPE) & one HAPS and 100~km grid & clear sky; e.i.r.p. $+20$~dB in rain & single and aggregate & $I/N=-10$~dB (20\%), $+10$~dB short term & pfd mask met by one HAPS and by the grid; FS$\to$GW separations no larger than FS$\to$FS \\
\cite{B27} & feeder UL transmitter GW$\to$FWA; feeder DL transmitter P$\to$FWA, 38--39.5~GHz & FWA (5G results in Section~\ref{sec:feeder-mobile}) & gateway at 10$^\circ$; 1:1, shield, site-specific; 9 and 107 HAPS evaluated separately & generic, P.452-17, terrain simulation & single and N:1 & $-109$~dBm/MHz (FWA) & 36~km (generic); shield and terrain reduce to a few km; platform needs none under the domestic pfd mask \\
\bottomrule
\end{tabularx}
\end{table*}

\subsection{Sharing with Terrestrial IMT}
\label{sec:feeder-mobile}

The principal feeder--IMT evidence considered here concerns the 38--39.5~GHz band. This
identification lies inside the 37--43.5~GHz range identified for IMT, so cochannel operation
with terrestrial mobile systems is possible wherever both are deployed~\cite{R10}, and Res.~168
carries a separate pfd mask for the mobile service of other administrations~\cite{R43}. In the
6~GHz gateway band, the mobile service neighbor studied is the intelligent-transport on-board
unit rather than cellular IMT~\cite{B29}; it is noted for scope and not treated as an IMT case.
Within a country, the arrangement is a domestic choice. The two Japanese sources are kept apart:
The 2021 backhaul design assumes terrestrial 5G sharing for gateway-to-HAPS transmission and an
unshared HAPS-to-ground direction~\cite[Sec.~III-A]{B26}, whereas the later committee report
evaluates interference in both directions under its study configurations, including terrestrial
5G emissions into the HAPS station and gateway receivers~\cite[Tables~2.3-4 and 2.4-4]{B27}.
The allocation, IMT identification, domestic conditions, and frequency configuration
assumed by a study are recorded separately (Section~\ref{sec:reg-bands}). This subsection concerns
the feeder gateway and platform feeder payload; the HIBS access-link results of
Section~\ref{sec:access} are not transferred here. Reverse-direction assessments concern
individual terrestrial interferers and do not establish feeder protection against aggregate
terrestrial IMT emissions; hence, the four paths, gateway or platform into IMT BSs and terminals and IMT BSs
or terminals into the platform and gateway receivers, are unevenly covered.


Three situations are distinguished among these paths: a single terrestrial station close to a
gateway, which produces local strong coupling over a ground path; the aggregate of many active
base stations or terminals, which depends on density, activity, and scheduling; and the spatial
coupling between the platform's feeder beam and terrestrial receive antennas, which depends on
the beam footprint, its sidelobes, and the elevation response of base-station and terminal
antennas. Deployment density sets the number of potential sources but decides nothing without
transmit power, siting, and propagation; activity and scheduling decide which stations transmit
on the same frequency at the same time, and a full-load assumption is separated from the actual
load; beam configuration (base-station downtilt, beam sweeping, terminal position, and the
feeder-beam pointing) sets the instantaneous coupling. Studies are compared on the
simultaneously active sources, the power normalization, the number of beams, and the traffic
load; a larger number of platforms or a denser base-station grid does not by itself explain a
difference in results (Section~\ref{sec:fund-agg}).

Gateway and BS sites are fixed, whereas terminal locations, transmit powers, and
serving beams may vary with mobility and traffic. The site-specific evaluation of distance, azimuth,
shielding, and licensing conditions applies to fixed sites, as the district
terrain and building simulation in~\cite{B27} shows, while the terminal contribution needs a
statistical model or time series. A coordination result obtained for fixed sites states
whether the result covers later changes of beams and load: ``the protection requirement is met for the
specified configuration'' is reported apart from ``the exceedance probability is met under the
given traffic distribution.'' In turn, a probabilistic snapshot assessment is distinct from
a traffic simulation that evolves in time. The separation values reported here are taken from
the specified STEP1 and STEP2 configurations of the Japanese report: A gateway at 10$^\circ$
elevation needs 22~km from a 5G BS and 16~km from a 5G mobile station, reduced to 6~km and 4~km, respectively, with a 20~dB shield. The platform at 18~km needs no separation from
either when it meets the proposed domestic pfd mask, also with nine or 107
platforms~\cite[Tables~2.3-2, 2.4-2; Secs.~2.11.3--2.11.4]{B27}. These hold for the terrestrial
receiver as the victim and for the specified station parameters; the mobile-station result is a
single terminal at a fixed position, not a traffic statistic.

\subsection{Mitigation through Gateway and Antenna Design}
\label{sec:feeder-mitig}

Each mitigation is compared by the physical quantity it changes, path it acts on, cost to
the feeder link, and implementation conditions.

Siting changes the station spacing, the gateway elevation, both off-axis angles, and the terrain
blockage on the ground path, and it is decided together with feeder visibility, ground backhaul,
power, and licensing. The studies show the sensitivities: moving the fixed-link antenna's
effective height above clutter from 20 to 5~m, or its off-axis angle from 0$^\circ$ to
30$^\circ$, reduces the required gateway separation at 6~GHz from 22 to 1.4~km and from 10 to
0.4~km respectively~\cite[Table~2]{B20}; the gateway--FWA separation falls from 182 to 5~km as
the FWA antenna azimuth turns from 30$^\circ$ to beyond 150$^\circ$~\cite[Fig.~9]{B21}; and a
28/31~GHz siting study chooses two gateway elevations and reports 53--188~km according to the
FWA azimuth~\cite[Fig.~8]{B8}. These parameter sweeps identify favorable coupling geometries;
changing an incumbent station's height or pointing would require its participation and
preservation of its wanted link, so the lever available to the HAPS operator is the choice of
its own site relative to the existing stations. Three actions differ in time scale: choosing a
site before deployment, switching between deployed gateways, and physically relocating a
station; the first and last are deployment-stage decisions, the second is an operational control
treated in Section~\ref{sec:feeder-avail}.

Both the transmit and the victim's pattern enter, and narrowing a beam, lowering sidelobes,
placing a null, and redistributing power act differently. The gateway's main axis is fixed by the
platform direction and must track the platform within its drift, so the scan range and pointing
error are design quantities, and a gateway antenna is not a free isolation lever to be rotated at
will; the Japanese backhaul design selects a low-sidelobe dielectric lens antenna for the ground
station for this reason~\cite[Sec.~III-B]{B26}. The reference systems fix patterns with a
near-sidelobe level of $-25$~dB at 6~GHz~\cite{R46}, and whether a cited pattern is a reference
envelope, a simulated array, or a measurement is recorded, since an ideal null depth is not an
isolation that holds over time. The relation between interference reduction and wanted-gain loss
is kept for each measure, without repeating the coordinated-beamforming comparison of
Section~\ref{sec:access}.

Shielding acts on the ground path between the gateway and terrestrial stations. Artificial
shielding, building blockage, and natural terrain are distinguished, and an isolation value is
reported with its frequency, azimuth, elevation, and the measurement or simulation condition.
The Japanese report gives three separate results that are not interchangeable: an assumed 20~dB
shield that cuts the calculated gateway-to-base-station separation from 22 to
6~km~\cite[Table~2.3-2]{B27}; a measured average shielding attenuation of 31.13~dB over
38.0--39.5~GHz with the gateway main beam at 20$^\circ$ elevation~\cite[Ref.~1]{B27}; and, for an
FWA victim, a site-specific terrain-and-building simulation that gives approximately 6.2~km against 36~km
under the generic propagation assessment~\cite[Sec.~2.11.4]{B27}. A shield is checked against
platform tracking, low-elevation feeder links, and the directions of backup gateways, and a
measured isolation in one direction is not a protection distance in all directions.

Hardware maximum, clear-sky nominal, and operational power are distinguished, and a fixed cap, an
interference-constrained power control, and fade compensation differ in what they protect. The
6~GHz gateway links specify up to 8~dB of power control~\cite{R46}, the 21.4--22~GHz Resolution
allows up to 20~dB of e.i.r.p. increase to compensate rain under its conditions~\cite{R40},
\cite{B3}, and the 6~GHz sharing study proposes a flat platform e.i.r.p. limit of
$-0.5$~dBW/10~MHz to protect fixed links~\cite[Table~12, Sec.~7]{B29}. Where several gateways
or beams share one power budget, per-link compliance is not sufficient. The relation between
fade compensation and availability is taken up in Section~\ref{sec:feeder-avail}.

Cochannel reuse, frequency division, and adjacent-channel operation are treated separately, and
carrier offset, occupied bandwidth, and the actual guard band are kept apart, with transmit
leakage, receiver selectivity, and reference bandwidth entering as in
Section~\ref{sec:fund-acir}. At 6~GHz a carrier offset of one channel buys tens of dB of INR and
turns a cochannel separation requirement into adjacent-channel operation at a similar distance
(an 11~MHz gateway carrier into a 7~MHz fixed-link receiver: 27.5~dB for a 10~MHz offset, 7~km
cochannel against 6~km adjacent)~\cite[Fig.~4]{B10}; with ACS 56~dB and ACLR 50~dB the adjacent-channel coexistence region on the nadir--gateway line is 10--22~km from
nadir~\cite[Secs.~4.1--4.2]{B12}; and the 6~GHz channel plan itself reserves 2~MHz guard bands
between 11~MHz subchannels~\cite{R46}. Dynamic channel assignment by carrier sensing at the
gateway has been proposed, but under the assumed 1~dB sensing threshold terrestrial carriers are detectable at the gateway only within approximately 6~km in the evaluated geometry~\cite[Fig.~2,
Sec.~5]{B11}, and the resulting channel-assignment performance was not simulated. The isolation
gained is set against bandwidth and feeder capacity lost, and the exchange between separation and
frequency offset is computed from the emission mask and receiver of the case, not from a fixed
ratio.


When measures are combined, the overall coupling is recomputed; the isolation gains reported for
each measure separately are not added.

\subsection{Availability-Aware Coexistence}
\label{sec:feeder-avail}

A static protection condition that holds in clear sky does not show that the feeder service
remains available through weather changes and gateway switching. Four quantities are kept apart:
interference protection compliance at the victim, feeder-link
availability against a demodulation or service threshold, feeder capacity against the demand it
must carry, and end-to-end service availability after feeder, access, and switching act together;
each has its own threshold, time percentage, statistical period, and traffic requirement, and
meeting an $I/N$ or $C/I$ criterion is not end-to-end availability.


Weather changes the loss of the wanted link and of the interference paths, which may trigger
power or modulation-and-coding adjustment, which in turn changes feeder capacity and external
interference. Rain does not affect the two paths equally, since they differ in direction and in
spatial correlation; compensation is bounded by hardware, regulation, and the protection
condition; and once the power cap is reached the system may lower its modulation and coding,
shed load, or switch gateway, depending on its architecture and control capability. The 6~GHz
reference link budget carries a rain downlink margin of 10.3~dB that falls to 9.3 and 8.3~dB
when three and five same-frequency gateways add internal interference, and adaptive modulation
keeps 90\% of the total capacity when one link drops to 16-QAM rate 1/2 at a 12~dB
$C/I$~\cite[Tables~3--4, Sec.~9]{R46}; this is a capacity result for a specified internal
interference and modulation configuration, not an availability result over weather. The
gateway's separation from fixed links grows from 730~m to 1\,850~m when its rain compensation
is active~\cite[Table~12]{B29}. A clear-sky and a rain result are comparable only when they
state whether power was fixed or compensated and whether the interference path also carried the
weather loss; neither ``rain reduces interference'' nor ``compensation always raises the
victim's level'' is assumed.

Three operating modes are distinguished: a primary gateway with a backup, gateway selection by
weather or link state, and several gateways carrying traffic at once; the reference systems
provide for up to five gateways per platform at 6~GHz and up to twenty per zone at
47~GHz~\cite{R46,R49}. They are compared on the weather correlation between sites, on the
protection condition at the backup site itself, on the switching trigger, delay, and traffic
recovery, on whether both gateways transmit during the handover, and, for simultaneous
operation, on the aggregate interference and the capacity split; the internal interference
between same-frequency gateways belongs to Section~\ref{sec:intra}. Diversity does not
necessarily add simultaneous transmitters, but it changes the set of interference states that
can occur, and the Japanese separation method is applied per gateway, so each backup site
carries its own separation requirement~\cite{B27}, \cite{R21}.

Three requirements hold at once: the feeder link operates, the available capacity carries the
specified demand, and interference into other systems meets the protection condition. Three
remedies trade differently against them. Increasing fade margin through higher transmit power
can reduce the external protection margin, while other means of improving the link budget
(receive gain, coding, or implementation improvements) need not have the same interference
cost. More backup sites raise deployment cost and the number of coordination counterparts but
may avoid higher power. Rate reduction or deferral may lower the resources required, but the
protection and connectivity conditions are re-examined in the reduced state rather than assumed
to hold. The reviewed feeder studies evaluate the protection condition under clear-sky and rain
power states~\cite{B29,B3,B27} or the link budget and capacity under internal
interference~\cite{R46}; none evaluates capacity adequacy and external coexistence jointly over
a weather and switching sequence, and no joint conclusion is drawn here beyond what each source
reports.

An optical feeder link is an architectural option that changes the operating states above.
Optical HAPS links provide relevant architectural background~\cite{V67}, but the evidence
examined here does not establish how RF fallback affects coexistence with incumbent systems, so
only generic conditions are stated. A study is read first for whether its optical link is a
feeder; its operating mode (optical primary with RF backup, RF primary with optical
supplement, or both active) is recorded as the source supports it; when optical outage shifts
traffic to RF, the RF transmit power, spectral occupation, active gateways, and protection
condition are re-examined, and an RF receiver brought into operation is also exposed to external
interference. Optical transport can reduce RF feeder activity when it replaces RF transmission,
while fallback and traffic redistribution may change the interference state of the remaining RF
links.

Thus, feeder coexistence design must cover the operating states of normal carriage, fade
compensation, backup switching, and traffic recovery, and state the carried capacity
and the external protection condition for each (Fig.~\ref{fig:feeder}(b)).

\subsection{Summary and Design Implications}
\label{sec:feeder-summary}

Gateway siting, antenna configuration, and frequency planning establish the baseline interference
coupling of feeder links. These factors change slowly and are known before deployment. They include the
locations of candidate gateways and their separation from existing
terrestrial stations; terrain, building blockage, and artificial shielding; antenna
installation parameters, including the usable scan range and sidelobe requirements; frequency configuration,
guard bands, and permitted transmit power; and the locations of backup gateways, each with its own
coordination conditions~\cite{B20,B21,B8,B27,R46}. If all permitted operating states within the
specified ranges of transmit power, pointing direction, and activity meet the protection condition, long-term planning
provides the primary means of ensuring interference isolation, provided that these operating limits remain in force.

Rain affects the feeder-link propagation loss and may trigger
power compensation, modulation and coding adjustments, or gateway switching
(Section~\ref{sec:feeder-avail}). Changes in platform position, attitude, and beam pointing also alter the spatial
isolation established during planning. Meanwhile, changes in terrestrial IMT terminal locations, traffic load, beam
configurations, and scheduling alter the interference state (Section~\ref{sec:feeder-mobile}). Simultaneous gateway operation
or brief overlap during handover changes the aggregate interference level. In addition, switching between
RF and optical links changes the activity and resource occupancy of RF links. An
adjustment during operation is needed when changes in the system state can exhaust the protection margin
reserved during planning or reduce feeder-link capacity below demand. However, the existence of such variations does
not by itself necessitate real-time coordination between systems.

The design distinction that follows is between two approaches: local adaptation and cross-system coordination
(Fig.~\ref{fig:design-flow}). Switching between gateways or reducing the transmit power can be
managed within the HAPS system if the applicable coordination conditions already account for the
resulting operating states, including any overlap during switching
(Section~\ref{sec:feeder-avail}). Cross-system coordination is required when the intended
operation necessitates changes by another system or additional agreement under the applicable
coordination conditions. In the absence of such coordination, operation must remain within the established
protection envelope, potentially requiring transmit-power reduction, resource restriction, or temporary
suspension of the affected transmission.


Three implications follow. First, site selection and spectrum planning must be evaluated together with the
intended operating envelope, including fade compensation and gateway switching. The benefits of dynamic control
should then be assessed under these constraints. Second, interference protection and traffic
delivery must be evaluated together. Once interference has been reduced,
feeder capacity, switching interruptions, and service availability must be verified against
their respective requirements. Third, each conclusion is bounded by the type of evidence supporting it. A static separation
distance, a probabilistic snapshot, and a reference link budget each support an assessment under
their own conditions; none, on its own, demonstrates the effectiveness of dynamic coordination or end-to-end service delivery. The studies reviewed in Sections~\ref{sec:feeder-fs}--\ref{sec:feeder-mitig}
provide the basis for assessing siting, shielding, transmit power, and frequency planning. However, for operational scenarios in
which weather, traffic, and gateway switching conditions change simultaneously, the scope of what each study has verified
must be specified on a case-by-case basis. The central question in feeder-link coexistence is which changes
are already accommodated by the long-term plan, which ones can be managed through local control, and which ones require
cross-system coordination. This is principle~\ref{P:geom} of
Section~\ref{sec:design} in its clearest application, with principle~\ref{P:two} providing the corresponding check:
feeder-link studies establish the protection envelope, and the service delivered within that envelope determines whether
the envelope is adequate.

\section{Coexistence with Satellite Systems}
\label{sec:sat}

The organizing question of this section is who receives, what wanted signal that receiver
carries, and from which direction the interference arrives. The service (FSS, MSS, EESS, and SRS)
specifies the protected receiver and its criterion. The orbit (GSO or non-GSO) explains the geometry,
the visibility, and the speed at which they change. Neither replaces the other.

\subsection{Service Categories and Interference Paths}
\label{sec:sat-paths}

Four victim entities are distinguished: the satellite receiver, satellite earth-station
receiver, HAPS platform receiver, and HAPS ground receiver, each reachable from the
platform, gateway, or access terminal of the other system or from the satellite, its earth station,
or its user terminal (Figs.~\ref{fig:scenario}(d) and~\ref{fig:sat-config}). Whether a path exists
in a given case is determined by spectral coupling, simultaneous transmit--receive state, and geometry.


Service and orbit are then mapped onto the table. FSS, MSS, EESS, and SRS state the function
and the applicable protection condition and involve different receiving functions, so the
protected receiver is fixed path by path; GSO and non-GSO state the spatial geometry,
the visibility, and the rate of change. For passive EESS, the observation band and the
interference criterion are recorded in place of a wanted link~\cite{S21,B1,R42}, and radio
astronomy is cross-referenced as a related protected receiver rather than counted as a
satellite service. Three conventions hold through the section. Gateways, fixed access
terminals, and mobile users are named separately: Fixed access terminals remain access-link
entities even when they operate in a fixed-service HAPS system, so the distributed
user-terminal transmissions studied in~\cite{S13} are treated in
Section~\ref{sec:sat-access}. A receiver analyzed as victim in a study does not thereby hold
regulatory protection; the rules are referred to Section~\ref{sec:reg-bands} and the criteria
to Section~\ref{sec:fund-crit}. A HAPS--satellite link that carries the users' own traffic is
identified as a relay architecture~\cite{S35,S45} and is not the gateway--HAPS feeder link of
Section~\ref{sec:sys-entities}.

\subsection{Coexistence Involving HAPS Feeder Links}
\label{sec:sat-feeder}

The feeder direction and satellite link direction jointly determine the dominant coupling
path and sharing condition.

Two paths run between the platform and the satellite: the HAPS feeder downlink transmitter into
the satellite receiver, and the satellite transmitter into the HAPS feeder uplink receiver.
Both are decided by the two off-axis angles, the platform position, the satellite's coverage
over the HAPS service area, visibility, and the active beams, not by distance alone: A main-beam
approach and a sidelobe coupling differ by orders of magnitude at the same distance. In the 28~GHz designation, the platform downlink reuses
the FSS uplink band, so the platform's sidelobes toward the GSO arc carry the path: One HAPS
adds less than 0.1\% and 95 platforms about 1.5\% to the satellite receiver noise, judged
acceptable~\cite[Sec.~3.1, Fig.~3(a)]{S3}; the same program reports the 95-platform
aggregate below the 1\% criterion for most orbital longitudes and slightly above it near two
longitudes~\cite[Fig.~4]{S62}. Onboard beam shaping lowers side and back lobes by about
5~dB, and an airship-envelope shielding mask (0~dB to 90$^\circ$ from nadir, 15~dB beyond
120$^\circ$) is recommended as a model for this path~\cite[Annex~1]{S4}, \cite{R47}. In the
other direction, the satellite into the platform receiver at 38~GHz gives $I/N$ of at most
$-25.39$~dB in the configuration of Study B~\cite[Annex~3, \S2.3]{S23}.

The ground paths run from the HAPS gateway transmitter into the satellite earth-station
receiver and from the transmitting earth station into the gateway receiver. Two things decide the
separation: the elevation and azimuth of the two antennas, and whether the geometry is a
deterministic worst-case alignment or a statistical pointing model. For the earth station
transmitting into the gateway, the separation falls steeply with the earth-station elevation, from
about 42~km to 1.4~km between the baseline and elevations of 48$^\circ$ and above at
6~GHz~\cite{S18}, and rises from 17 to 29~km from flat to moderately hilly terrain for a 5$^\circ$ earth
station~\cite[Sec.~3, Figs.~4a--4d]{B1}; at 28~GHz, a 3~km exclusion suffices~\cite[Sec.~3.1,
Fig.~3(b)]{S3}. The WRC-19 reports show the spread between the two geometries: 1.2--59.9~km with
both stations always pointing at each other over specific terrain, called a combination of
theoretical worst cases, against statistical single-entry ranges of 0.1--70~km for gateways and
0.1--130~km for conventional FS stations~\cite[Annex~2, \S2.2]{S21}, \cite[Annex~4, \S2.3]{S20};
HAPS ground stations need less separation than conventional FS stations because of their
high-elevation pointing~\cite{S19,S20,S21}, and a transmitting NGSO earth station needs 400~m to 4.31~km from a gateway with 20~dB shielding~\cite[Annex~2, \S2.2]{S21}. For the gateway
transmitting into the earth station at 38~GHz, the same spread appears: 4.7~km under worst-case
main-beam coupling in free space against 0.32--3.9~km in a statistical study~\cite[Annex~3,
\S2.1]{S23}; the CPE results of the same reports, which need larger separations than gateways,
belong to Section~\ref{sec:sat-access}.

Four further paths are covered unevenly by the literature. The gateway transmitting into the
satellite receiver is governed by an e.i.r.p.\ envelope toward the arc: Res.~122 limits the
ground-station e.i.r.p.\ density by elevation at 47~GHz~\cite{S22,R6}, and Res.~150 caps the aggregate pfd of HAPS uplinks on the GSO arc at $-183.9$~dB(W/m$^2$) in 4~kHz at 6~GHz, met by a single-gateway e.i.r.p.\ of at most $-59.9$~dBW/4~kHz within $\pm5^\circ$ of the arc~\cite{R36}; the underlying study states the same value as an
aggregate epfd at the arc~\cite[Table~6, Sec.~6]{B1}, and the two quantities keep their own names.
A 19-platform Monte Carlo study at 26~GHz finds gateway emissions into the satellite below $I/N=-10.5$~dB in all samples~\cite{S24}. The transmitting earth station into the platform receiver is
a main-beam question: margins of $-69.0$ and $-19.1$~dB in main-beam coupling and separations of 0--202~km from the nadir, depending on the earth station's off-axis angle~\cite[Tables~3--4, Sec.~6]{B1}. The platform transmitting into the earth station at 38~GHz
has an upper bound of 109/111~km from the nadir (GSO/NGSO earth station, worst-case alignment)~\cite[Annex~3, \S2.2]{S23}, and the Japanese study keeps platforms from flying within 1.25~km above the earth
stations of a space-cellular feeder link~\cite[Table~2.10-1]{B27}. The satellite into the gateway
receiver at 38~GHz exceeds the criterion only for gateway elevations above 85.7$^\circ$ in the
geometry of Study F, which finds an off-axis separation of 3.7$^\circ$ between the satellite and
HAPS beams sufficient~\cite[Annex~3, \S2.4]{S23}. Single-station and aggregate results are kept
apart: The aggregate of the ground stations of several platforms at 38~GHz meets $-6$ and
$-10$~dB in all cases~\cite[Annex~3, \S1.5]{S23}.

Each result above is bound to its band and direction, service, transmitter, victim, criterion,
propagation and antenna assumption, aggregation scope, and sharing condition; the band locates
the study (see the band table in Section~\ref{sec:reg-bands}). For the studied 6~GHz
earth-station-to-gateway path, the siting, antenna height, and pointing determine the coupling,
while gateway transmissions toward the HAPS require a separate assessment of interference
toward the GSO arc~\cite{S18,B1,R36}; in the assessed 38~GHz satellite-to-gateway
configuration, angular separation can reduce interference at the gateway~\cite{S23}. For the
adjacent passive bands, the feeder transmitter spectrum and filtering set the condition: At
31~GHz, an unwanted-emission level of $-106$~dB(W/MHz) keeps the aggregate from the ground
stations below the EESS criterion, and a fabricated module reached it at 40~MHz from a 20~MHz
carrier~\cite[Sec.~3.2, Fig.~4(b)]{S3}. The WRC-19 study requires 96~dB of unwanted-emission
attenuation on the gateway uplink~\cite[Annex~4, Table~41]{S21}, and Res.~167 caps the
unwanted power density into the ground-station antenna at $-83$~dB(W/200~MHz) in clear sky,
with a rain allowance conditioned on the impact at the passive satellite~\cite{R42}. In the
6~GHz gateway study, for the sensor, frequency range, and deployment it assumes, one gateway in
main-beam coupling exceeds the passive criterion by 67.65~dB and 300 gateway channels of ten
platforms by 13--20~dB; under those conditions, the report judges uplink sharing unlikely and downlink sharing
feasible~\cite[Annex~4, Secs.~4.1.1.1, 5]{B1}.

\subsection{Coexistence Involving HAPS Access Links}
\label{sec:sat-access}

When a HAPS and a satellite serve one area, the question is which users or platforms carry the
interference and what bounds the service gain.

Two downlink paths are compared: the HAPS access downlink into satellite-system users and the
satellite downlink into HAPS users. The variables are the coverage and beam overlap, the user
distribution, the wanted-signal strength, and the terminal's directivity. A HAPS service gain and
the satellite users' performance are reported separately; a HAPS sum-rate increase does not
substitute for a two-way compatibility check. One LEO-MSS and one HAP at 30~GHz give a HAP sum
rate that peaks with traffic load and falls as fewer resource blocks remain, with the fraction
of affected LEO terminals kept below 0.08~\cite[Figs.~3--4]{S25}; a GEO primary at 2~GHz with
NOMA groups shows the secondary rate rising nonlinearly with HAP power because the primary-user
threshold binds, without numerical values~\cite[Figs.~2--5]{S26}; a transmissive BD-RIS front
end shows the secondary rate saturating once the per-user interference temperature binds, with
no primary-side performance reported~\cite[Figs.~4--5, 8]{S29}; and a multilayer LEO-MSS with
HAP hot-spot beams raises both HAP and LEO beam throughput by more than 10\% under joint power
optimization~\cite[Figs.~10--11]{S58}.

The mechanisms are user selection and access-node association, power and frequency allocation,
and beam control with user scheduling. The studies differ in both network organization and interference assumptions. Several impose
interference caps at satellite users~\cite{S25,S26,S29}, whereas others coordinate resources
across integrated layers or neglect one interference direction, as~\cite{S58} does for HAPS
into LEO users; the treatment of satellite interference at HAPS users also differs between
models, and robust beamforming and satellite power-control variants are
reported~\cite{S31,S34,S52,S59,S27}. Their performance gains require interpretation
under the respective assumptions and do not, by themselves, establish regulatory
compatibility; comparisons involving user association must also account for changes in load,
allocated bandwidth, and active resources.

The uplink paths are HAPS access terminals into the satellite receiver and satellite-system
terminals into the HAPS platform receiver, compared on terminal number, activity, power
control, spatial distribution, and transmit--receive antenna coupling. The representative study
of aggregate fixed-terminal interference places 300 random terminals under one HAPS aligned
with the GSO satellite at 47~GHz. Without mitigation, the aggregate exceeds $-150.5$~dB(W/MHz)
at the GEO receiver with probability one for HAPS latitudes above 50$^\circ$ and meets it with
probability 0.1 at 30$^\circ$~\cite[Fig.~6]{S13}. Of the mechanisms, separation alone needs
more than 145~km between the HAPS nadir and the earth station at the equator, 5~dB of terminal
power control meets the criterion at 30--60$^\circ$, and ideal adaptive beamforming allows
co-coverage sharing without power reduction~\cite[Secs.~4--5, Figs.~7, 8, 13--14]{S13}. The
error boundary is that a power-control failure costs up to 5~dB, pointing errors beyond
1$^\circ$ may break the criterion, and the beamforming--power-control hybrid reduces the
required control range~\cite[Figs.~9, 15--16]{S13}. The study evaluates the satellite side only.
The satellite-terminal-into-platform direction is reported for an NGSO service
link~\cite{S56}. The relay architectures of~\cite{S35,S45} admit direct-to-LEO users or
ground-station uplinks as cochannel interferers; in~\cite{S45}, the satellite-side effect is
argued under perfect SIC, not evaluated.

The satellite downlink into the HIBS access uplink receiver is the evidence-driven subtopic.
The ITU-R Working Party~4C working document holds two views~\cite{S57}. Study A aggregates all visible
satellites of a 3\,600-satellite system at 500~km outside a 1\,221~km exclusion circle into one
HIBS at 20~km over two days in 10~s steps and finds $I/N$ of 13.6 and 7.5~dB for the two HIBS
antenna layers against $-6$~dB at 694/698--960~MHz, i.e., 19.6~dB of additional isolation, with
additional isolation also required in the other two ranges. Study B compares a single beam of
one LEO system with free-space loss over 0--90$^\circ$ elevation and finds the interference
into the HIBS lower than into the ground IMT BSs at every angle, concluding that pfd
limits protecting IMT BSs also protect HIBSs. The two differ in aggregation scope, receiver position, residual visible outside the
exclusion circle, time sampling, antenna model, and criterion; one administration disputes the
second conclusion. Both
are bracketed working texts presented as study proposals, not adopted rules, and a single-beam
comparison does not show that the constellation aggregate meets the criterion. HIBSs do not
claim protection from existing primary services in these bands~\cite{R22}.

\subsection{Conventional and Reverse-Band Configurations}
\label{sec:sat-config}

\begin{figure*}[!tp]
\centering
\includegraphics[width=\textwidth]{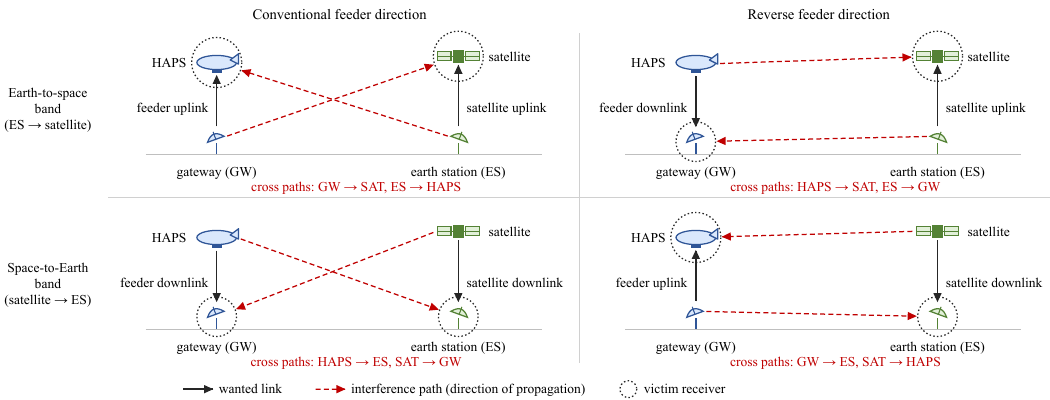}
\caption{Crosspaths under the conventional and reverse feeder-direction configurations with the
satellite link direction fixed. Earth-to-space band: Conventional GW$\to$HAPS gives GW$\to$SAT and
ES$\to$HAPS; reverse HAPS$\to$GW gives HAPS$\to$SAT and ES$\to$GW. Space-to-Earth band:
Conventional HAPS$\to$GW gives HAPS$\to$ES and SAT$\to$GW; reverse GW$\to$HAPS gives GW$\to$ES
and SAT$\to$HAPS. Solid lines are wanted links, dashed lines are interference paths, and dotted rings are the victim receivers.}
\label{fig:sat-config}
\end{figure*}

Exchanging the transmit and receive frequencies of the HAPS feeder link removes some crosspaths
and creates others. The satellite link direction is held fixed, and only the HAPS feeder
direction is exchanged (Fig.~\ref{fig:sat-config}); ``conventional'' and ``reverse'' are the
reference relation of this subsection and not the naming of every source.

The exchange changes the coupling structure path by path. Platform--satellite paths are set by
the two off-axis angles, the beams, and visibility: This is why the 28~GHz designation limits the
platform's downlink sidelobes toward the arc~\cite{S3,S4,R47} and the 24.25--25.25 and
27--27.5~GHz designations cap the per-platform e.i.r.p.\ density at off-nadir angles above
85.5$^\circ$~\cite{R6}, \cite[Annex~4, \S2.2]{S20}. Ground--ground paths are set by siting,
terrain, antenna elevation, and shielding, which is the path studied at 6~GHz and in the
Earth-to-space subbands examined in~\cite{S20,S21}, \cite{S18,B1}. Air--ground paths are set by
the platform position, the ground antenna's pointing, and the region of high coupling; in the
satellite downlink band, the exchange replaces the platform-to-earth-station path with a
gateway-to-earth-station path and the satellite-to-gateway path with a satellite-to-platform
path, and the 38~GHz studies, which use both feeder directions, cover all four~\cite{S23}. An
exchange may weaken one class of path and introduce another strong coupling, so the reverse
configuration is not declared preferable; an early study considered reverse-band sharing with footprint-offset
operation~\cite{S1}.

The applicable conditions are the permitted direction of the band
(Section~\ref{sec:reg-bands}), transceiver capability, filtering and duplex isolation, the
antenna configuration of the platform and ground station, and the coordination interface. A
comparison of the two configurations holds the service demand and resource budget equal.

\subsection{Geometric and Temporal Coordination}
\label{sec:sat-coord}

\begin{figure*}[!tp]
\centering
\includegraphics[width=\textwidth]{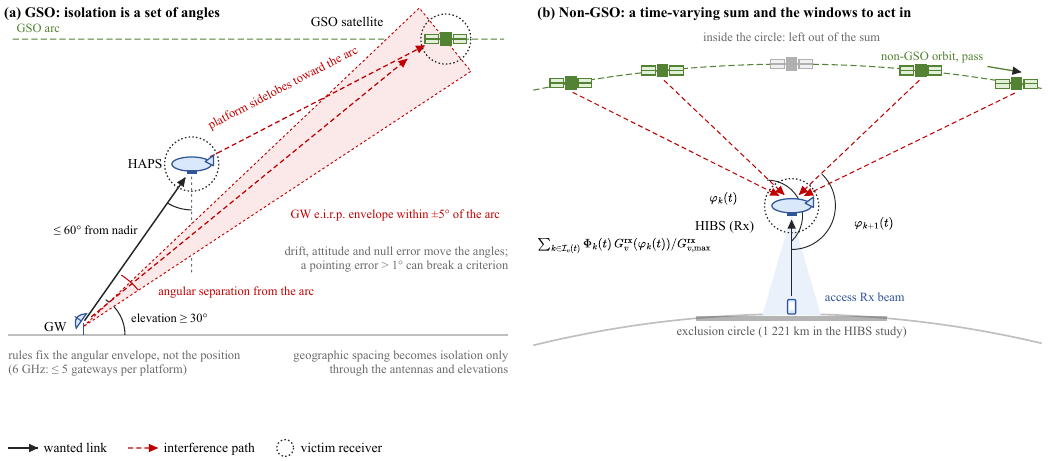}
\caption{Geometric and temporal coordination between HAPS and satellite systems (side views, not to scale). (a) With
a GSO satellite, the isolation is a set of angles: the gateway elevation and the platform antenna angle from nadir
fixed by the 6~GHz rules, the gateway e.i.r.p.\ envelope within $\pm 5^\circ$ of the arc, and the platform sidelobes
toward the arc; platform drift, attitude, and null error move these angles, and a pointing error beyond $1^\circ$ can
break a criterion that ideal beamforming meets~\cite{R36,S13,S23}. (b) With a non-GSO constellation, the visible set
changes with time: The HIBS study sums all satellites outside an exclusion circle over two days in 10~s
steps~\cite{S57}, each weighted by the receive pattern at its arrival angle (the antenna-weighted aggregate of
Section~\ref{sec:fund-crit}, an analysis quantity, not the satellite epfd provision), and the result is a time trace
whose exceedance windows set the duration and time fraction of exceedance and the window in which a direction is
avoided, power reduced, or resources suspended, or beam, gateway, or frequency switched. Solid: wanted link; red
dashed: interference path; dotted ring: victim receiver; gray: satellites left out of the sum.}
\label{fig:sat-coord}
\end{figure*}

The questions are how geometric isolation is maintained, when it must be updated, and who
has control over the aggregate interference (Fig.~\ref{fig:sat-coord}).

For GSO satellites, the platform, the earth station, and the satellite are related by the two
off-axis angles.
Angular exclusion and main-beam approach decide the satellite-to-gateway case at 38~GHz in the
gateway geometry of Study F~\cite[Annex~3, \S2.4]{S23}; fixed-site planning and protection
zones decide the gateway--earth-station cases of Section~\ref{sec:sat-feeder}; platform drift,
attitude, and null error move the angles, so that pointing errors beyond 1$^\circ$ can break a
criterion that ideal beamforming meets~\cite[Fig.~15]{S13}. At 47~GHz, the aggregate from the
same terminal population changes substantially with HAPS latitude under the assumed alignment
with the GSO satellite~\cite[Fig.~6]{S13}, a dependence that reflects the combined
transmit--receive antenna coupling and propagation geometry, and at 28~GHz, the aggregate of 95
platforms varies with the satellite's orbital longitude~\cite[Fig.~4]{S62}. The regulatory
form fixes the angular envelope rather than the position (platform antenna at most 60$^\circ$
from nadir, gateway elevation at least 30$^\circ$, and at most five gateways per platform at
6~GHz~\cite{R36}). Geographic spacing converts into spatial isolation only through the antennas
and elevations of the scenario, so a distance from one scenario is not transferred to another.

For non-GSO systems, the chain is the visible satellite set, the active beams, the window of
high coupling, and the coordination action available in it (Fig.~\ref{fig:sat-coord}(b)). Trajectory-based scheduling arranged
in advance is distinguished from adjustment on real-time state; not every time-varying control
is real-time coordination. The evaluation quantities are the duration and time fraction of
exceedance, the service interruption and resource loss, and the state-update and control delay.
The HIBS study integrates all visible satellites over two days in 10~s steps outside its
exclusion circle~\cite{S57}; at 38~GHz, the NGSO earth-station bounds lie close to the GSO ones
because the worst-case alignment is the same~\cite[Annex~3, \S2.2]{S23}.

Three ways of handling a high-coupling condition are compared: avoiding certain directions or
regions permanently, reducing power or suspending part of the resources within a time window,
and maintaining service by switching beam, gateway, or frequency. The first is the form the
reviewed feeder studies evaluate (exclusion distances, angular separation, and e.i.r.p.\ envelopes).
The access studies evaluate power control, beamforming, and resource allocation under their
respective models~\cite{S13,S25,S58}; extending these mechanisms to time-window control or
gateway switching requires additional assumptions on state updates, switching costs, and service
continuity. The
benefit of a protection measure is evaluated together with its cost in HAPS coverage, capacity,
and availability.

Each aggregate interference result should specify which sources are included in the summation, whether their activities are correlated,
the receiver at which the aggregate interference is evaluated, and the entity that controls the sources (Section~\ref{sec:fund-agg}). The reviewed studies consider a wide range of source populations, from 19 and 95 platforms~\cite{S24,S3,S62} through 300 gateway
channels~\cite{B1} and 300 terminals~\cite{S13} to all visible satellites in a
constellation~\cite{S57}. Three distinctions follow. First, single-entry protection and an aggregate interference budget address different
questions: The 6~GHz passive-service study evaluates both a single gateway under main-beam
coupling and a deployment involving multiple gateway channels, using different geometries and
aggregation assumptions~\cite[Annex~4]{B1}. Second, coordination within a single control domain differs from
negotiation between operators, and coordination across multiple platforms depends on the controller's
authority and the information available across the participating systems. Third, a local exclusion
zone leaves the sources outside it visible; these remaining contributions are the residual that the HIBS study evaluates
outside its exclusion circle~\cite{S57}. The epfd principle is defined in Section~\ref{sec:fund-crit}
and is applied here only to the services and regulatory frameworks for which it is specified; it is not a universal protection threshold
for all HAPS--satellite interference paths.

\subsection{Sharing Mechanisms and Design Implications}
\label{sec:sat-summary}

At the deployment stage, the frequency--direction configuration, siting, antenna
pointing and sidelobes, and transmit spectrum determine the basic coupling. Gateway sites, antenna heights, and shielding can usually be planned. Fixed access terminals
may offer similar geometric predictability, whereas mobile-user locations and activity require
statistical modeling. Tracking, power, and resource settings may still vary during operation.
The aggregate-terminal study accordingly turns on power control, beamforming, and error
sensitivity rather than on siting~\cite{S13}.

At the operation stage, power control responds to variations in wanted and interfering levels,
subject to measurement accuracy, signaling, and update delay; beam control handles the angular
relation and needs CSI or pointing information with its error; frequency and time scheduling
handle satellite visibility and traffic activity and need orbit prediction or traffic state. A
shared controller's authority and the cross-system information interface bound what any of them
can do, and feeder studies provide the protection conditions within which such an adjustment
would operate rather than evaluations of the adjustment itself.

The evidence boundary is stated per conclusion: whether both directions were evaluated; whether
multisource aggregation was included; whether pointing, estimation, and synchronization errors
were checked; whether the service cost was reported; and whether the mechanism was implemented
or tested under field conditions. Fig.~\ref{fig:landscape} places these mechanisms according to the information and authority they
require and gives their evidence status. Read against Section~\ref{sec:design}, the satellite scenarios
separate the principles by protected receiver: Earth stations and passive sensors are planned for
under principle~\ref{P:geom}, moving satellites and user terminals are coordinated under
principles~\ref{P:info} and~\ref{P:auth}, and the regulatory form of the protection decides between
systems under principle~\ref{P:rule}. A comparison of HAPS and LEO systems under an epfd-type constraint belongs to the
constrained case of Section~\ref{sec:case}, with its service, band, and baseline stated there.

\section{Inter- and Intra-HAPS Coexistence}
\label{sec:intra}

Reuse among platforms, beams, and links adds usable resource; the question is how much and what
spatial resolvability, receive processing, and coordination capability are needed to carry the
interference it adds. Three levels are distinguished by the information and resources that can
be shared rather than by interference alone. Between HAPS systems under separate control,
only the information each system agrees to exchange and the resources it agrees to negotiate are
available. Within a coordinated multi-HAPS network, a shared controller or cooperative scheme
can act, with the capability set by the actual interfaces. Within one platform, beams, gateways,
and links usually share data and control information more easily but still within the limits of
processing location, synchronization, and hardware. Two statements hold throughout:
Interference between platforms does not imply a HAPS--HAPS communication link, and a common
operator does not by itself imply joint precoding or joint reception.

\begin{figure*}[!tp]
\centering
\includegraphics[width=\textwidth]{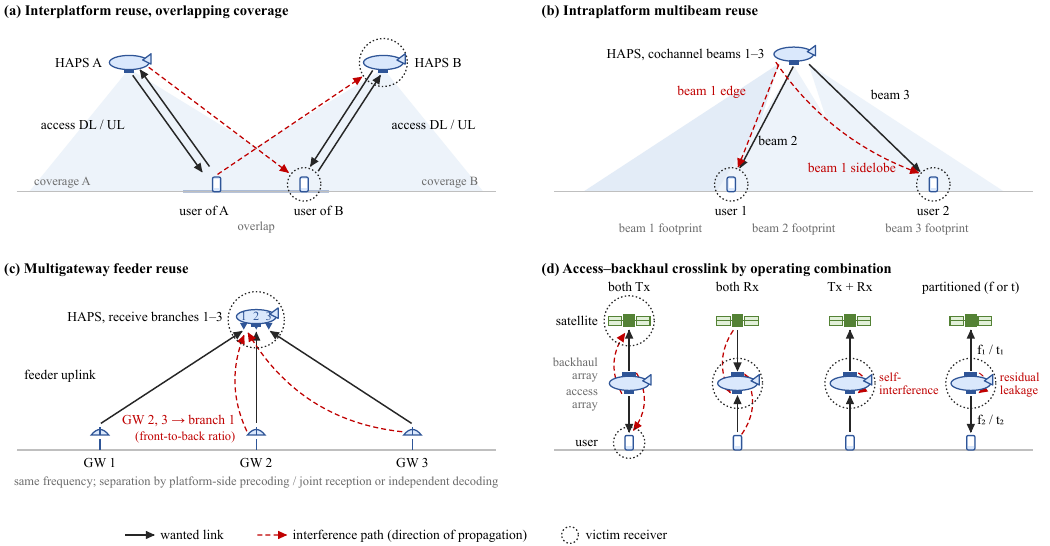}
\caption{Reuse scenarios of this section: (a) platforms with overlapping coverage reuse one band, with
platform-to-other-user and user-to-other-platform paths; (b) cochannel beams of one platform, with
beam-edge and sidelobe coupling; (c) same-frequency gateways of one platform; and (d) a platform's
backhaul and access links in one band under the four operating combinations: both links
transmitted (one beam leaks into the other link's remote receiver), both received (mixing at the
platform receiver), one transmitted and one received (platform-internal leakage and
self-interference), and partitioned in frequency (residual adjacent leakage) or time (guard
interval, switching transients, and possible overlap). Solid lines are wanted links, dashed lines are
interference paths, and dotted rings are the victim receivers.}
\label{fig:intra-reuse}
\end{figure*}

\subsection{Interference between HAPS Systems under Separate Control}
\label{sec:intra-separate}

Without a common resource controller, each network must maintain its own service and limit its
effect on the neighbor. The access paths are platform A's downlink into users served by
platform B, the uplink of network A's users into platform B's receiver, and, under unaligned
duplexing, platform-to-platform and user-to-user paths; feeder crosspaths enter only where a
study names the gateways. Geographical overlap is not severe interference by itself:
In the railway deployments in~\cite{O24}, more visible platforms did not lower the user's
carrier-to-interference-plus-noise ratio (CINR)
because 5$^\circ$ user antennas and terrain kept interplatform interference below thermal noise
(Fig.~2, Section~IV). The frequency and duplex configuration then determine which transmit--receive
combinations coincide (Section~\ref{sec:fund-dup}): Whether the systems share a time reference,
whether they exchange uplink--downlink slot configurations, and which same-direction paths
remain after alignment. For adjacent HAPS systems with regenerative payloads sharing one TDD
band, the synchronization methods of terrestrial TDD are reported as possibly not
applicable~\cite{O7}; the record is an abstract and supports no specific path or value.

Coordination is organized by increasing information need: platform position, service area, and
frequency occupation; power, beam direction, load, and slot state; interference feedback or an
interference budget; and, only where a study supports it, finer CSI, scheduling, or data
sharing. Autonomous avoidance, bilateral parameter negotiation, and joint optimization control
different sets of nodes, and a result states which. The objectives compared are meeting both
systems' minimum performance, bounding the neighbor's loss, allocating frequency or slots, and
handling traffic asymmetry in a shared resource; a total-capacity figure is not read as a fair
cross-operator allocation or an implementable agreement. The reviewed studies provide limited evidence on coordination between independently
controlled systems. The neighboring-HAPS evaluation~\cite{O2} and the TDD study~\cite{O7}
establish the problem but do not state the operator relation; the multiplatform models that
mention single or multiple operators~\cite{O29,O31} do not distinguish them in the model; and
the remaining studies assume one network. Separate control is the framework of this
subsection, and a study whose control relation is not stated is not classified under it. The
results of Section~\ref{sec:intra-coord} transfer to separately controlled systems only where
their information-exchange and resource-control assumptions can be implemented through the
available coordination interfaces.

\subsection{Coordinated Multi-HAPS Networks}
\label{sec:intra-coord}

The coverage, diversity, and capacity gained from several platforms vary together with
interplatform interference and cooperation cost.

Common coverage, adjacent coverage, and deployments along a route differ in how platform spacing
sets the angular separation at the user, how altitude, position, and coverage radius move the
wanted and interfering paths together, and how user-antenna directivity bounds the number of
platforms that can be supported. For fixed users with directive dishes, narrow user beams, and
perfect station keeping, the 48~GHz constellation studies find an optimum spacing radius of a few
kilometers (about 4~km for a 5$^\circ$ user antenna, 4--11~km for 5--15$^\circ$ beamwidths), a
capacity that grows almost pro rata up to 8--10 platforms, and a median CIR capped by the user
antenna's $-30$~dB sidelobe floor~\cite[Figs.~4, 6--7, Sec.~V]{O20}, \cite[Fig.~4]{O33}; with
2$^\circ$ dishes, the pro-rata growth continues to 16 platforms, while a narrower platform beam
widens the CINR spread rather than raising it for all~\cite[Figs.~17--18, 22--23]{O29}. Along a
railway, overlap between platforms provides selection diversity and adds cochannel sources at
once: Across the evaluated deployments, the diversity availability runs from 17\% to 97.2\% of the
path and the path-average CINR from 4.6 to 11.3~dB as the overlap and the platform count
change together~\cite[Sec.~IV, Table~II]{O24}. In the large-scale stochastic model, higher
platform density improves uplink coverage under cellular association, while downlink coverage under
random LoS association falls about linearly with density~\cite[Figs.~10--11]{O6}, and in a
patrol-ring model, raising the per-ring population from 1 to 10 lowers coverage from about 84\% to
26\% through same-ring interference~\cite[Fig.~5a]{O31}.

Selecting one serving platform, selecting or switching among several, and being served jointly
by several are distinguished, and differ in association criterion, load, edge performance, and
resource occupation. Best-platform selection raises the minimum CINR over the coverage area
from 14.2 to 18~dB for 16 platforms~\cite[Fig.~8]{O20}. In~\cite{O6}, ``cell-free'' denotes
association to a random platform in line of sight, not joint transmission, and the
strongest-average-power (cellular) association outperforms it (Figs.~6--7); the term is not read
with its joint-transmission meaning.

The mechanisms are ordered by the capability they require: directional suppression toward the
neighboring platform's service area, CSI-based coordinated precoding, joint transmission or
reception, and interference alignment under a specific channel structure; for each, the sharing of user
data, CSI, a phase reference, and received signals is the implementation condition. A two-stage precoder
with subarray grouping and nullforming toward other platforms' service areas has been
proposed~\cite{O9}. Antenna configuration changes the coupling before any coordination: In a
seven-HIBS cluster, larger MIMO panels raise the average downlink SINR from $-7.61$ to 11.43~dB
and the average spectral efficiency from 0.10 to 1.54~bit/(s$\cdot$Hz), with little gain for the worst
10\% of users~\cite[Table~VI, Figs.~8--9]{O8}. Precoding-based cancellation recovers most of the
SINR lost to interplatform reuse in the 4- and 9-platform cases of~\cite[Fig.~2]{O25}; the
mechanism is not developed in that system model, so the result is not evidence for a specific
cooperation interface or implementation capability. Interference
alignment results keep their X-network, channel, and antenna assumptions: With a tethered-balloon
relay and no CSIT, 2--3 platforms serving 3 ground stations gain 34.8\% in sum rate at
$\kappa_l=20$~dB and need about 1\,125~m of separation at 48~GHz for uncorrelated
channels~\cite[Fig.~2, Sec.~III-A]{O13}; a $2\times2$ X network with three antennas per node
reaches 4/3 degrees of freedom against 1 for TDMA under exact CSI and a Rician
channel~\cite[Fig.~4]{O22}.

Orthogonal allocation, full reuse, and partial reuse are compared with the total bandwidth, the
total power, or the per-platform power held fixed and with the hardware added by each platform
counted. In the mixed RF/FSO design with ground base stations as RF terminals, joint optimization
of placement, association, and power gives 10.02~Gbit/s end-to-end for 4 platforms and 24 base stations against 9.813, 9.290, and 8.890~Gbit/s for the three reported baselines, and the rates fall from 7.401/5.894 to 1.612/1.517~Gbit/s (DL/UL) as the interference beam gain rises from 0 to 0.1, so that sidelobes below $-30$~dB keep most of the
throughput~\cite[Tables~IV--V, Fig.~5]{O11}. Over a 24-hour traffic profile, 9 platforms give 38\%
higher per-user throughput than 4 and 268\% higher than 1~\cite[Fig.~5]{O25}, with each
platform's power and antenna counted in.

Network throughput, minimum user performance, and coverage continuity are set against CSI
acquisition and update, control information exchange, user data sharing, and the delay of
centralized solution and execution. None of the studies above measures these costs; they are
recorded as implementation conditions, and no overhead value is supplied here.

\subsection{Interbeam Spectrum Reuse}
\label{sec:intra-beam}

Adding cochannel beams to one platform raises service capability in some regimes and mostly
adds internal interference in others.

The platform's total coverage, the single-beam footprint, and the set of simultaneously active
cochannel beams are distinguished; layouts are fixed cellular or generated from user clusters,
single-tier, two-tier, or offset; and the reuse arrangement is full reuse, a reuse factor, or a
resource-block split. ``Reuse factor'' is used here as the number of channel groups in a
cluster, since sources use opposite conventions. A larger cluster buys a few dB of CIR at every
point of the cell: In a 121-cell layout with $-40$~dB sidelobes, cluster size 4 gives CIR from 15~dB at cell edges to 27~dB at cell centers and cluster size 7 from 19 to 30~dB~\cite[Sec.~IV]{N16}. A second tier helps the worst users and hurts the best: Two-tier full
reuse gives over 30\% higher 5th-percentile throughput than one tier, while at the 95th
percentile, intertier interference makes one tier better than two-tier full reuse and
resource-block partitioning between tiers better than both~\cite[Figs.~6--7, Sec.~5.1.1]{N8}. More
cochannel beams per platform trade coverage for capacity: Four per subband reduce downlink
coverage only slightly for a fourfold capacity in the stochastic model~\cite[Fig.~12]{O6}, and in
the seven-platform design, growing the cells per platform from 7 to 21 raises the median user's interference by about 15~dB and the throughput at an 80~km radius from 277~Mbit/s to about 1.1~Gbit/s~\cite[Figs.~19, 21]{O12}.

At the beam overlap, the wanted gain and the neighbor's gain approach each other; the sidelobe
floor sets a residual that scaling wanted and interfering power together with fixed patterns
cannot remove; and narrowing a beam lowers interference while
losing gain for users away from the beam center. Lowering the sidelobe floor from $-40$ to
$-50$~dB raises the maximum CIR by 10~dB and improves most of the area with seven channels but
mainly the cell centers with four~\cite[Fig.~12]{N16}; under full reuse with two cochannel
beams, the outage saturates at a floor set by the main-lobe-to-sidelobe gain difference as power
grows, whereas under orthogonal allocation, it keeps falling~\cite[Figs.~2--3]{N20}; and with
angular-cluster beams, the minimum spectral efficiency is highest for an $8\times8$ array and
falls for larger arrays, whose narrower beams cut interference but lose gain off
center~\cite[Fig.~4]{N7}. In the 4-platform multibeam case, the user's own platform's intercell
interference dominates the interplatform contribution~\cite[Figs.~9--10]{O20}.

Among the clustering, precoding, and joint-service choices within one platform, steering
each cluster beam at its worst user outperforms centroid steering~\cite[Fig.~3]{N7}. User-centric
JT-CoMP within one platform removes almost all of the 12\% of users below the 1.8~dB operating
CINR, three-cell CoMP exceeds two-cell, intercell interference coordination (ICIC) performs worst, and mean capacity per user falls
when the CoMP threshold exceeds 10~dB because joint service consumes resources~\cite[Figs.~10--11,
17--18]{N11}; this same-platform joint transmission shares data and a synchronization reference
inside one payload and is kept apart from the interplatform joint transmission of
Section~\ref{sec:intra-coord}. UL CoMP between two cells of one platform extends the usable
platform radius from 65 to 80~km in the seven-platform design, with the uplink evaluated by SNR
rather than by a full interference assessment~\cite[Figs.~10, 13]{O12}.

RSMA, NOMA, and SIC act on specific signals. In~\cite{N20}, RSMA handles intrabeam multiuser
interference while interbeam interference is treated as noise, which is why the outage floor
under full reuse persists. In~\cite{N7}, RSMA is applied on resource blocks reused across angular
clusters and raises the median per-user spectral efficiency from about 0.12 to 0.55~bit/(s$\cdot$Hz) over
the same clustering without it (Fig.~3); its decoding groups and treatment of intercluster
interference are distinguished from the per-beam model of~\cite{N20}.

Across these layouts and schemes, an SINR improvement does not entail a throughput improvement
when frequency partitioning or joint service occupies more resources. ICIC improves two-tier full
reuse by about 10\%, yet tier partitioning still exceeds it by over 12\%~\cite[Figs.~9--12]{N8};
moving a 19-cell WiMAX layout from reuse 3 to reuse 1 raises capacity by about 138\%, while the grade of service falls from 97.45 to 92.65~\cite[Sec.~6]{N14}.

\subsection{Multigateway Feeder-Link Reuse}
\label{sec:intra-gw}

When several gateways of one platform operate on one frequency, the question is which signals can
be separated spatially and where the separation is computed. Feeder uplink (several gateways into
the platform's receive antennas or processing point) and feeder downlink (the platform
transmitting several streams to distributed gateways) are modeled separately, and independent
decoding, centralized joint reception, and transmit precoding are named rather than grouped as
``MIMO interference cancellation.'' Spatial separation depends on the gateways' angular
separation; the platform's antenna arrangement, patterns, and front-to-back ratio; and platform
motion. A large geographical distance between gateways does not by itself make the effective
channels independent, and channel correlation, conditioning, and stream separability are
compared, with rank or degrees of freedom reported only where the source gives them.

The representative case is the three-gateway study of~\cite{N1}, whose ``reverse link'' is the
feeder downlink HAPS\,$\to$\,gateway in the naming of Section~\ref{sec:sys-entities}. Three
closely mounted platform antennas 120$^\circ$ apart serve three gateways 120$^\circ$ apart on a
100~km circle at 31~GHz, and each gateway receives the other two streams through the finite
front-to-back ratio. The ``transmission canceller'' is platform-side zero-forcing precoding per
subband, so the processing sits at the platform and the gateways decode independently; joint
reception across the distributed gateways would need additional connectivity, delay, and clock
conditions. With a 15~dB front-to-back ratio, the precoder reduces the interference by at least
20~dB over the band with one subband and raises the average SINR by 15~dB over the platform's
rotation angle; with a 10~dB ratio, the SINR rises from 6~dB to 25, 27, and 28~dB with 1, 2, and 3
subbands, the gain hardly changing beyond three, and the suitable subband count is 3, 2, and 1
for ratios of 5, 10, and 20~dB~\cite[Figs.~12--14, Sec.~V.B]{N1}. The subband division handles
the frequency-dependent channel, and its benefit varies with computation and power together.
The study estimates the channel from pilots in the other direction under a frequency-mapping
assumption rather than strict reciprocity. Further implementation checks concern frequency and
phase errors, CSI aging, and antenna-pattern mismatch; these are not effects quantified by the
reported simulations. The study's conclusion that the feeder
spectral efficiency can be tripled holds for three gateways under its geometry and ratios; the
number of gateways does not scale capacity in the same proportion in general, and the companion
canceller study~\cite{N2} does not state its link direction and is not used as evidence for the
other direction.

\subsection{Access--Feeder and Access--Backhaul Spectrum Reuse}
\label{sec:intra-cross}

When different links of one platform share a spectrum, interference arises either at a remote
receiver or at the platform's own receiver. Two architectures are kept apart: the ground
gateway--HAPS feeder-link sharing with HAPS access, proposed for a UAV command-and-telemetry
relay with a space-, frequency-, and time-domain multiple-access scheme~\cite{N10,N19}, and
HAPS--satellite backhaul sharing with HAPS access~\cite{N3,N4,N5,N6,N9}. The same band does
not imply the same time--frequency resource at the same instant. The crosslink paths follow
from the transmit--receive combination (Fig.~\ref{fig:intra-reuse}(d)): When the platform
transmits on both links, one transmit beam leaks into the other link's remote receiver; when it
receives on both links, the signals mix at the platform receiver, and their separability is the
question; when it transmits on one link and receives on the other, platform-internal leakage and
self-interference arise with the related remote crosspaths. Under frequency partitioning,
the residual adjacent leakage remains, and under time partitioning, the guard interval, switching
transients, and possible overlap remain, both with a resource loss. The
simultaneous transmission to the satellite and ground users in~\cite{N4} is of the first
kind, not platform full-duplex self-interference.

The backhaul--access studies at 28~GHz place two arrays on one platform, a satellite-facing
uplink array and a ground-facing downlink array, and suppress the uplink array's side and back
lobes toward the ground users with zero-forcing nulls. A codebook of 128--256 null patterns with
up to 10 nulls reaches a user satisfaction rate of 0.7511 at 256 patterns, matching an exhaustive
search with 8 instead of at least 255 pattern searches~\cite[Figs.~8--12, Sec.~IV.B]{N4}; a
DDPG beamformer with a RIS gains 11.34\% and 10.99\% in sum rate over the codebook zero
forcing~\cite[Table~II]{N5}; and DDPG with LCMV and a $20\times20$ RIS reaches 97.96\% of the
brute-force sum rate, its Gaussian-trained policy losing 0.004~bit/(s$\cdot$Hz) under the Gaussian and
Cauchy CSI-error settings tested~\cite[Tables~III--IV]{N6}. In each case, the satellite-facing array affects the ground
users, the ground-user SINR is evaluated, and the satellite side is not: \cite{N5} includes the
satellite in the null constraint without evaluating it, and \cite{N6} models the user beams'
coupling into the satellite uplink but argues it is the smaller term. In~\cite{N6}, the RIS
phases follow geometric steering and are not optimized, and the simulated areas of~\cite{N5,N6}
are small. The gains are
attributed to the control variables and constraints that change between methods, not to the
solver's name, and the earlier directivity-control results~\cite{N3,N9} are abstract-level
entries on the same path.

Simultaneous reuse is compared with orthogonal arrangements by counting the access or feeder
resource lost to partitioning, and the preferred metric is the end-to-end traffic the platform
can carry, so that an access rate gain is not credited while backhaul is the bottleneck.
Two transmit arrays on one platform are bounded by power, calibration, and mutual coupling, and
the transmit-and-receive combination additionally requires self-interference isolation and
cancellation with sufficient receiver dynamic range. None of the cited studies verifies such
hardware capability; it is recorded as an implementation
requirement and a gap (Section~\ref{sec:open}).

\subsection{Scalability and Practical Limits}
\label{sec:intra-scale}

Three scale variables are examined. More platforms add coverage, selection diversity, and
parallel service against the interplatform aggregate, angular resolvability, and association
and cooperation costs; more cochannel beams add spatial reuse and service granularity against
beam overlap, array resources, off-center user gain, and scheduling; more cochannel gateways add
parallel feeder streams against channel correlation, precoding conditioning, estimation,
synchronization, and processing power. Their growth trends are kept apart from laws. The near-pro-rata capacity growth in~\cite{O20,O33} holds for fixed users
with narrow dishes, perfect station keeping, and a given spacing; the density dependence of
coverage in~\cite{O6} holds for its association rules and beam model; and the 4/3 degrees of
freedom in~\cite{O22} belong to a specific X network with three antennas per node and are not a
degrees-of-freedom result for multi-HAPS networks in general. Growth is reported against the
resource budget it assumes: fixed total bandwidth, total power, per-platform power, array size,
or user density. When adding platforms adds power and antennas, the whole gain is not credited
to coordination; in~\cite{O25}, each platform brings its own beam and power, and in~\cite{O11}, the
platforms' altitudes and placements are themselves optimized.

The nominal antenna count alone does not determine the number of usable spatial streams.
Channel rank and conditioning constrain stream separation, as the 1\,125~m decorrelation
distance in~\cite{O13} shows for its geometry and the front-to-back-ratio dependence
discussed in~\cite{N1} shows for its precoder; sidelobe leakage, power allocation, and implementation errors
constrain the SINR achieved by these streams, as the sidelobe-floor caps
discussed in~\cite{O33,N16,N20} show in their settings. The computational and signaling burden is compared by
the state each architecture needs, its update rate, and the data exchanged, for centralized
processing, clustered coordination, and local control. A small iteration count is not a real-time
implementation, and a codebook search that reduces online searches~\cite{N4} is reported with
its offline generation cost and validity range.

Four implications follow. Basic coupling is reduced
first by deployment, pattern design, and reuse planning; joint processing is then applied to the
links that need it most and have the interfaces for it; reuse is evaluated by the service it
delivers, not by the number of beams or gateways; and implementation boundaries are stated
separately for crossplatform control and processing inside one platform. These are
principles~\ref{P:geom}, \ref{P:info}, \ref{P:two}, and~\ref{P:auth} of Section~\ref{sec:design}
applied inside one operator's network, where the authority exists but the information and
processing budget are the binding limits.

\section{Cross-Scenario Comparison and Design Guidelines}
\label{sec:design}

Sections~\ref{sec:access}--\ref{sec:intra} provide a basis for choosing among schemes
under stated conditions. This section answers the following question: For a given protected receiver,
protection requirement, deployment condition, and control authority, which mechanisms can be
implemented, at what cost, and how is their effectiveness verified?

\subsection{A Unified View of Coexistence Decisions}
\label{sec:design-layers}

\begin{figure*}[!tp]
\centering
\includegraphics[width=\textwidth]{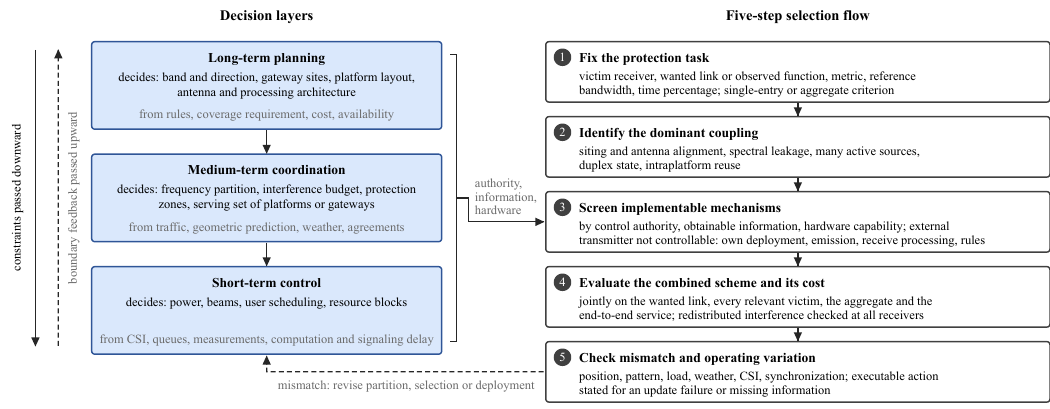}
\caption{Decision layers and selection flow. Left: long-term planning, medium-term coordination,
and short-term control, with constraints passed downward and boundary feedback passed upward.
Right: five-step flow of Section~\ref{sec:design-flow}, from the protection task to the check
of mismatch and operating variation; the screening step reads layer authority and
resources, and the mismatch step feeds back to them. CSI: channel state information.}
\label{fig:design-flow}
\end{figure*}

Coexistence design is a set of mutually constraining decisions on three typical time scales
(Fig.~\ref{fig:design-flow}, left). Long-term planning fixes the band and its direction,
gateway sites, platform layout, and antenna and processing architecture under the
applicable rules, coverage requirement, cost, and availability; it determines the usable
resource, basic coupling, and control capability of everything that follows.
Medium-term coordination sets frequency partitions, interference budgets, protection zones, and
the serving set of platforms or gateways, from traffic distribution, geometric prediction,
weather, and intersystem agreements. Moreover, it bounds the actions and resource budget of the
short term. Short-term control adjusts power, beams, user scheduling, and resource blocks from
CSI, queues, measurements, and the computation and signaling delay, within the resources and
protection conditions already granted. These are typical scales, not fixed categories: Gateway
selection can be preplanned or fault-triggered (Section~\ref{sec:feeder-avail}), and a protection
zone can be fixed or updated as geometry changes (Section~\ref{sec:sat-coord}). The actual
layer is set by the update mechanism.

The constraints run downward. The band and direction configuration decides which interference
paths can exist at all (Sections~\ref{sec:fund-dup} and~\ref{sec:sat}); the antennas, RF chains, and
payload processing bound the beam and joint processing actions (Section~\ref{sec:intra}); the
medium-term partition and budget bound the range of short-term scheduling; and a short-term
algorithm cannot exceed an applicable emission constraint or exercise a nonexistent coordination
authority. Feedback runs upward: When short-term control repeatedly reaches a power,
protection, or capacity boundary, the question is whether the partition, gateway selection,
or deployment should change, rather than whether the algorithm should become more complex.
Coexistence design is thus a multilayer decision, not the choice of an isolated interference
suppression algorithm.

\subsection{Mechanism Comparison}
\label{sec:design-mech}

In the common representation of Section~\ref{sec:fund-model}, a mechanism acts on one or more
of the activity state, transmit power, antenna coupling, propagation path,
spectral coupling, and receive processing; association and joint transmission also change
the wanted link and set of interferers. Table~\ref{tab:design-mech} compares the mechanisms
according to what they change, what they need, who must control them, and what they cost.

\begin{table*}[!tp]
\caption{Mechanism comparison according to action, information, control authority, and cost, with representative evidence}
\label{tab:design-mech}
\centering\footnotesize
\begin{tabularx}{\textwidth}{@{}>{\raggedright\arraybackslash}p{0.17\textwidth}XXXX@{}}
\toprule
Mechanism & Main action & Information required & Control authority & Main cost and boundary; evidence \\
\midrule
Geographical separation, exclusion zones, and shielding & Changes propagation and angular coupling; limits the active region & Sites, terrain, antennas, and trajectories & Deployment or regional operating authority & Site constraints, coverage loss, and relocation cost~\cite{B20,B27,S23} \\
Time or frequency partitioning, guard bands & Reduces simultaneous cochannel activity or spectral coupling & Spectrum occupation, transceiver configuration, leakage, and selectivity & Resource allocation and any cross-system coordination needed & Bandwidth, duty-cycle, and delay costs~\cite{B10,N8,A62} \\
Power control & Changes the interferer power and wanted signal & Link quality, coupling, or victim feedback & Transmitter power controllable & Coverage, rate, or availability loss; dynamic control~\cite{S13,R46}, as distinct from a fixed power constraint~\cite{B29} \\
Beamforming, nulling, and transmit precoding & Changes the directional coupling & Positions, angles, or CSI; array calibration & Relevant array controllable & Service gain, spatial resources, error sensitivity~\cite{A21,S13,N4}; platform-side per-subband precoding to gateways~\cite{N1} \\
Receiver-side suppression and cancellation & Changes the residual after processing & Channel and interference structure; some methods need decoding information & Victim receiver modifiable & Computation, dynamic range, error propagation; no verified HAPS-specific evidence among the reviewed studies \\
User association and traffic steering & Changes the serving link, load, and active resources & Link quality, traffic demand, node capacity & Association and scheduling authority & Handover, load migration, and feeder bottleneck~\cite{O20,S25}; association and load scheduling without quantified crosslayer interference~\cite{A39} \\
Joint transmission, reception, and resource coordination & Jointly adjusts resources or processes signals & Multinode state; shared data, phase reference, or signal representation as the scheme needs & Shared control or executable agreement & Transport, synchronization, computation, and coordination delay; intraplatform JT-CoMP~\cite{N11}, cooperative reception over an ideal forwarding link~\cite{A91}, interplatform precoding reported as a phenomenon without a developed interface~\cite{O25} \\
\bottomrule
\end{tabularx}
\end{table*}

The same mechanism acts differently on different paths. Gateway siting changes the physical
coupling geometry and is typically planned over longer periods with terrain and licensing,
whereas user association changes the serving link, load, and active resources with traffic and
link state; the two require different information and control interfaces. Transmit nulling and
receiver-side suppression can address the same interference path but require different control
interfaces and satisfy different sets of constraints. The backhaul-array nulls of
Section~\ref{sec:intra-cross} protect the platform's own users, not the satellite. Combinations are recomputed, not summed:
Shielding, power control, and beam adjustment can change the dominant path, traffic activity,
and resource allocation, so the improvements reported for each alone do not add
(Sections~\ref{sec:feeder-summary} and~\ref{sec:fund-agg}). Moreover, improving reception does not
satisfy a transmit-side condition: Cancellation at a receiver does not replace an applicable
limit on the transmit-power spectrum, directional radiation, or pfd at a protected location
(Section~\ref{sec:fund-crit}), which binds regardless of what the victim can suppress.

\subsection{Information Requirements and Coordination Feasibility}
\label{sec:design-info}

Whether a published mechanism can run depends on the information, authority, and interfaces it
assumes. Information is organized by use, not by rank. Position and antenna information supports
site evaluation, directional limits, and geometric prediction; long-term statistical CSI supports
statistical resource allocation and probabilistic protection; instantaneous CSI supports fine
precoding, receive processing, and fast resource control; traffic load supports association,
steering, and platform or gateway selection; the counterpart's scheduling state supports slot
coordination and activity-window avoidance; and user data or received signals support specific
joint transmission and reception schemes. These types do not substitute for one another in
sequence: An exact position does not replace the instantaneous channel that a zero-forcing null
needs.

\begin{figure*}[!tp]
\centering
\includegraphics[width=\textwidth]{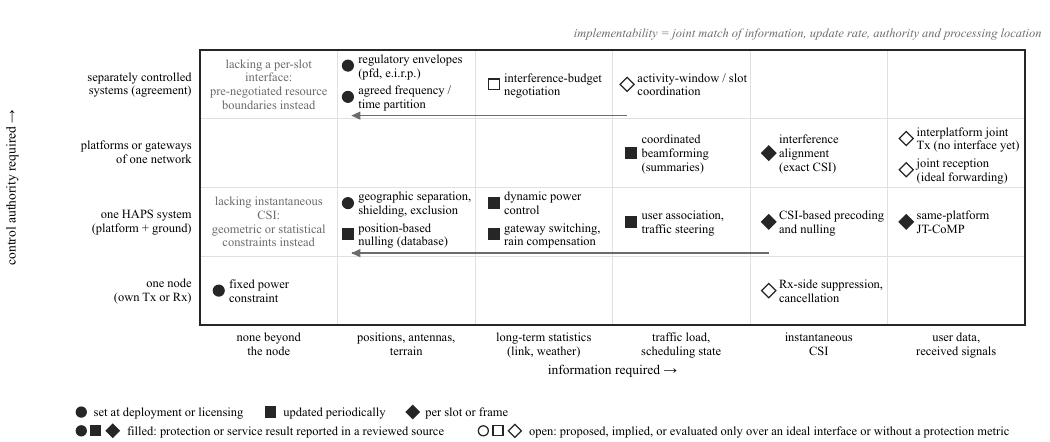}
\caption{Coexistence mechanisms classified according to the information and control authority they require (Sections~\ref{sec:design-mech}
and~\ref{sec:design-info}). Marker shape gives the typical update rate (circle: set at deployment or licensing;
square: updated periodically; diamond: per slot or frame); a filled marker means that a protection or service result
after the mechanism is reported in a reviewed source, an open marker that the mechanism is proposed, implied, or
evaluated only over an ideal interface or without a protection metric. The dashed arrows are the substitutions named
in the text when information or an interface is lacking. Placement is by the typical form of each mechanism in the
reviewed studies; a mechanism that spans two cells is drawn at the lower one. CSI: channel state information; JT-CoMP: joint-transmission coordinated multipoint; Tx: transmitter; Rx: receiver; pfd: power flux-density; e.i.r.p.: equivalent isotropically radiated power.}
\label{fig:landscape}
\end{figure*}

Four conditions are checked for each type of information: who measures or generates the information; whether it can be
obtained and with what error; whether its update and transport delay match the action it
drives; and whether the holder has the authority to adjust the nodes concerned. Knowing the
counterpart's action is not the authority to change it. Feasibility is then checked by the control
scope. Within one HAPS system, processing may be shared at the platform or through
ground-network interfaces: The multigateway study places the processing at the platform
transmitter, which avoids the signal transport interface that joint reception across
distributed gateways would need, while still depending on feeder CSI~\cite{N1}. The
codebook-based nulling scheme requires channel or directional information for its transmit
constraints rather than shared received-signal samples~\cite{N4}. Across the platforms or
gateways of one network, coordinated beamforming may exchange geometry, interference summaries,
or CSI, depending on the scheme; coherent joint transmission additionally requires shared user
data and phase consistency; and joint reception requires an interface for the signal
representation used by the receiver, which may comprise samples, symbols, or soft information.
These are different interfaces and are not grouped as ``information sharing''~\cite{N11,O22}.
The interface need not carry the full transmitter state: \cite{A21} replaces precoding-matrix
exchange with parameters of an interference estimation model used by terrestrial BSs
for scheduling, sharing the information needed for the decision without exposing the full
transmitter state, under the model and geometry evaluated. Between separately controlled
systems, the available information is what has been agreed, and the reviewed studies give
limited evidence on such coordination (Section~\ref{sec:intra}). Where information is lacking,
statistical or geometric constraints replace instantaneous CSI control, and prenegotiated
resource boundaries replace per-slot joint scheduling; each substitute is re-evaluated for its
protection effect and resource cost rather than assumed equivalent to the ideal scheme.
Implementability is the joint match of information, update rate, control authority, and
processing location; Fig.~\ref{fig:landscape} places the mechanisms of Table~\ref{tab:design-mech} according to the
information and authority they require, with the substitutions above drawn as arrows.

\subsection{Comparison of Analytical and Algorithmic Approaches}
\label{sec:design-methods}

Section~\ref{sec:fund-eval} describes the evaluation methods; their role in the design
flow is stated by what each can and cannot conclude. Deterministic protection analysis
establishes bounds under specified geometry and activity (with power caps, isolation
requirements, and permitted regions as outputs) and does not by itself give the exceedance
probability of a deployed network. Stochastic modeling and statistical analysis explain the
effects of density, activity, position, and error, with coverage probability, interference
distributions, and trends as outputs, and do not by themselves give an executable operating
policy. Centralized optimization configures resources under shared information and control
(with feasible configurations, objective values, and constraint margins as outputs) and does not
show implementability for independent systems or a general global optimum. Distributed
optimization and games handle local information, decentralized decisions, or differing
objectives (with local policies, convergence points, or equilibria as outputs) and do not
automatically satisfy protection, incentive, or global performance requirements. Learning-based
control adapts actions to observations or approximates complex decisions (with a policy and its
performance in the tested scenarios as outputs); this performance does not by itself establish
protection under distribution change.

Three distinctions follow. Analytical models and control algorithms sit at different layers:
Stochastic geometry identifies the effect of density and association, online control decides
the action at a given instant, and the two combine. Distributed optimization and game formulation
differ: The former can serve a common objective, the latter needs the objectives, information, and
strategy relations of each agent stated, and convergence to a point is neither social optimality
nor satisfaction of every protection constraint. Learning methods need an independent check of
protection behavior beyond the average reward: constraint violations, unseen scenarios,
observation error, online inference cost, and the cost of acquiring the state. Algorithms are
compared only on the same problem, resource budget, information condition, and metric; a
heuristic is not automatically a weak baseline, and a solution returned by a centralized
algorithm is not automatically a global optimum or a performance upper bound, which requires a
justified global solution or relaxation under matched constraints and information assumptions.

\subsection{Fundamental Design Trade-Offs}
\label{sec:design-tradeoffs}

Five trade-offs recur across the scenarios: coverage extent against interference extent, reuse
gain against protection cost, null depth against wanted gain, feeder availability against
emission limits, and coordination gain against information cost.

Raising power, widening a beam, adding
beams, changing altitude, and adding platforms extend coverage by different means and change the
interferer set and the two off-axis angles differently (Sections~\ref{sec:access}
and~\ref{sec:intra}). The comparison is on effective service coverage, edge performance, and the
externally affected region, not on geometric area.

Reuse adds parallel transmission opportunities and
may raise the aggregate, the protection-zone requirement, or the processing burden. The net
service gain counts bandwidth, activity fraction, edge users, and feeder capacity, and a higher
reuse count is not a proportional throughput increase (Section~\ref{sec:intra}).

For nulling, the number of victim directions, their angular proximity
to the served directions, the array configuration, and the errors decide the exchange between
residual interference and wanted gain; the antenna count is not the realizable null count, and
ideal-pattern results are kept apart from results with calibration, pointing, and CSI
error~\cite{S13,A21,N6}.

For feeder availability, increasing transmit power raises both the
wanted and the interfering received power when the other conditions are fixed; under fading, the
net change depends on the attenuation of each path, so compensation of the wanted link does not
imply equal attenuation along the interference path. Modulation adjustment, gateway diversity,
and resource redistribution change the operating state instead of the power; availability,
carried capacity, and external protection are reported at once, and a hybrid RF/optical
transfer is judged by the RF activity state after the transfer, not by single-link availability
(Section~\ref{sec:feeder-avail}).

Joint processing and resource control can
lower interference but depend on state acquisition, data transport, synchronization, and
computation; the service gain and constraint behavior after these costs are the comparison, and
under information aging, a more complex coordination is not necessarily better than a simpler
scheme with reliable updates (Sections~\ref{sec:intra} and~\ref{sec:design-info}).

\subsection{Practical Design Guidelines}
\label{sec:design-flow}

The comparisons above give a five-step selection flow (Fig.~\ref{fig:design-flow}, right).
First, the protection task is fixed: the victim receiver, its wanted link or observed function,
the applicable metric, reference bandwidth and time percentage, and whether the criterion is
single-entry or aggregate (Section~\ref{sec:fund-crit}). Second, the dominant coupling is
identified as siting and antenna alignment, spectral leakage, many active sources, duplex state, or
intraplatform reuse. Third, the implementable mechanisms are screened on control authority,
obtainable information, and hardware capability before their performance is compared; where the
external transmitter cannot be controlled, the choice lies in own deployment, own emission, own
receive processing, or negotiable rules. Fourth, the combined scheme and its cost are evaluated
jointly on the wanted link, every relevant victim, the aggregate, and the end-to-end service, so
that any interference redistribution is checked against the criteria of all affected
receivers. Fifth, the scheme
is checked against mismatch and operating variation in position, pattern, load, weather, CSI, and
synchronization, with the executable action stated for an update failure or missing
information.

The conditional conclusions are as follows. For a few fixed victim sites with known positions, siting,
azimuth, and directional isolation provide a planning baseline, and dynamic coordination is then
assessed for residual variation or additional resource utilization
(Sections~\ref{sec:feeder-summary} and~\ref{sec:sat}). For many dispersed sources with
time-varying activity, the aggregate statistics and local strong source are evaluated
together, not a single worst path (Sections~\ref{sec:access} and~\ref{sec:fund-agg}). Within one
network with shared interfaces, joint association, resource control, and signal processing can be
studied, with the feeder and processing bottlenecks counted (Section~\ref{sec:intra}). Between
separately controlled systems, the exchangeable information, negotiable parameters, and
executable boundary are fixed before a coordination algorithm is chosen. Where geometry varies in
time, prediction accuracy, information update time, execution delay, and protection margin are
matched (Section~\ref{sec:sat-coord}). For simultaneous transmission and reception on one
platform, hardware isolation and receiver dynamic range are confirmed before digital processing
gains are credited (Section~\ref{sec:intra-cross}). Where complete information or a stable
interface is lacking, verifiable planning constraints are compared with control schemes of lower
information need, and ideal joint optimization is not the default deployment assumption.

Stated as principles that later studies can test, with the evidence each rests on and the
condition under which it fails, the conclusions are as follows.
\begingroup\renewcommand{\theenumi}{P\arabic{enumi}}\renewcommand{\labelenumi}{\theenumi}
\begin{enumerate}
\item\label{P:geom} \emph{Geometry first.} Where the victims are few, fixed, and known, deployment-stage
isolation (siting, pointing, terrain, and sidelobe) meets the protection condition for every operating
state inside the permitted envelope, and dynamic coordination earns its cost only for the variation
that the envelope does not cover (Sections~\ref{sec:feeder-summary} and~\ref{sec:sat-summary}). It fails
when the victims move, are many, or lie inside the service area (Section~\ref{sec:access-summary}).
\item\label{P:agg} \emph{The criterion is determined by its scope.} A single-entry check predicts the
outcome only while one path dominates; with many active sources, correlated paths, or a
constellation, the aggregate and its correlation decide, and the same criterion gives a different
answer for a different modeled extent of the interfering network
(Sections~\ref{sec:fund-agg}, \ref{sec:access-summary}, and~\ref{sec:case-same}).
\item\label{P:info} \emph{Gain is bounded by information obtainable at the required rate.} Mechanisms
that rest on positions and long-term statistics keep their gain under error and aging; mechanisms
that rest on instantaneous CSI lose it with estimation error, mobility, and delay, and the
substitutions of Fig.~\ref{fig:landscape} apply (Sections~\ref{sec:design-info},
\ref{sec:access-coord}, and~\ref{sec:intra-scale}).
\item\label{P:auth} \emph{Only own-side actions are executable across separately controlled systems.}
Between operators, the choice lies in own deployment, own emission, own receive processing, and
negotiable rules; a joint optimization over both systems is an upper bound, not a design, until an
interface and the authority to act on it exist (Sections~\ref{sec:access-coord}, \ref{sec:sat-summary},
and~\ref{sec:case-lessons}).
\item\label{P:two} \emph{A protection result on one side is not a coexistence result.} Meeting a
protection metric, obtaining a null, or raising a sum rate each describes one side; the service cost
on the other side, the aggregate, and the end-to-end link are counted with it
(Sections~\ref{sec:access-summary}, \ref{sec:feeder-summary}, and~\ref{sec:intra-scale}).
\item\label{P:rule} \emph{The form and scope of the rule can outweigh the physics.} Whether a criterion is
statistical or deterministic, single-entry or aggregate, and whose receivers it protects can
determine the outcome between two systems with the same propagation and victims
(Section~\ref{sec:case-lessons}).
\end{enumerate}\endgroup
Each principle is conditional on the evidence named with it, and Fig.~\ref{fig:landscape} shows
where this evidence is thin: Open markers mark mechanisms whose placement rests on proposals or
ideal interfaces, and the principles that lean on them (\ref{P:info} and~\ref{P:auth}) are the ones
most exposed to new results. The
open questions these conditions leave are listed in Section~\ref{sec:open}.

\section{Case Study: HAPS and LEO Systems under GSO Protection Rules}
\label{sec:case}

HAPS and nongeostationary (non-GSO) satellite systems share spectrum with GSO fixed-satellite
networks, and each must protect them under different rules (Sections~\ref{sec:reg-bands}
and~\ref{sec:sat}). A LEO user link in the Ka band must meet the epfd limits of Article~22 of the Radio
Regulations at every GSO earth station~\cite{case_RR}; a HAPS in 38--39.5~GHz must meet the pfd mask of
Resolution~168 on the territory of other administrations~\cite{R43}. Non-GSO operators contest the
Article~22 limits. In its RM-11990 petition, SpaceX estimated that the long-term epfd limits overprotect GSO
networks by 5.5--11~dB in the Ku-band downlink relative to a $-6$~dB $I/N$ benchmark; it asks for performance
criteria in place of the epfd limits, not for a relaxation by a given number of decibels~\cite{case_SpaceXRM}.
The United States has already replaced epfd compliance with performance criteria through the Report and Order FCC~26-26 of the Federal Communications Commission (FCC), adopted
on 30~April~2026 and effective from 13~July~2026 except \S\S~25.146(a)(3) and 25.289(a)(2), which await
Paperwork Reduction Act approval: a 3\% throughput degradation, a 0.1\% increase in unavailability, $-10.5$~dB
$I/N$ for 80\% of the time on links without adaptive coding and modulation, and a 3$^\circ$ GSO-arc avoidance angle. It applies only
within the United States and does not change the Radio Regulations~\cite{case_FCC2626}. At the ITU,
Resolution~813 contains no agenda item reviewing the current Ku- and Ka-band limits; the WRC-23 plenary
minutes invite ITU-R to study them and to inform WRC-27, without regulatory consequences~\cite[n.~25]{case_FCC2626};
agenda item~1.4 is a formal item, but on epfd it only concerns limits for 17.3--17.7~GHz (Regions~1 and~3);
and Resolution~76 (Rev.~WRC-23) itself invites WRC-27 to review the Bureau's implementation report~\cite{R11}.
Draft proposals are also pursued under agenda items~9.2 and~10~\cite{case_WAC}. This
section asks two questions from the HAPS side. Do the current rules favor a HAPS over a LEO system that
serves the same users, and does that survive a relaxation of Article~22? Is any such advantage a property
of the HAPS or of the rules? The case is a comparison of regulatory constraints, not a study of interference
between the two systems: The HAPS and LEO systems do not interfere with each other in the model, each
is evaluated against its own GSO protection rule, and the interference path (each system toward GSO
receivers) is held fixed so that only the protection criterion axis of the taxonomy
(Section~\ref{sec:taxonomy}) varies. The case thereby exercises the first and third steps of the
selection flow of Section~\ref{sec:design-flow}, the definition of the protection task and screening
of what each operator can control, on a question that the reviewed studies do not ask. The models,
parameters, and checks are given in two case reports provided as supplementary material; an
interactive explorer of the case, in which the relaxation, terminal, latitude, and
distance to a border can be changed and the resulting advantage read off, is provided with a
self-contained technical description and user manual~\cite{case_explorer}. Table~\ref{tab:case-map}
places the case against the axes of Sections~\ref{sec:fund} and~\ref{sec:design}.

\begin{table*}[!tp]
\caption{The three comparisons of the case study and the rule applied to each system}
\label{tab:case-rules}
\centering\footnotesize
\begin{tabularx}{\textwidth}{@{}>{\raggedright\arraybackslash}p{0.13\textwidth}>{\raggedright\arraybackslash}p{0.17\textwidth}>{\raggedright\arraybackslash}p{0.11\textwidth}XX@{}}
\toprule
Comparison & Bands, direction & GSO victim & LEO rule & HAPS rule \\
\midrule
Crossband (current use) & LEO 19.7--20.2~GHz, HAPS 38--39.5~GHz; both downlink & Earth station & Art.~22, Table~22-1C: epfd not exceeded for given percentages of time at reference antennas of 0.7--5~m, valid at every GSO earth station, including inside the LEO service area~\cite{case_RR} & Res.~168 \emph{resolves}~5: pfd mask against the angle to the GSO arc, at maximum e.i.r.p., only on the territory of other administrations~\cite{R43} \\
Same band, downlink & 38--39.5~GHz, both downlink & Earth station & No.~22.5L with Res.~770: unavailability of each generic GSO link may rise by at most 3\% and its spectral efficiency fall by at most 3\% (single entry)~\cite{case_RR,R11} & As above \\
Same band, uplink & 47.2--47.5 and 47.9--48.2~GHz, both uplink & Satellite & As above, generic uplinks & Res.~122 \emph{resolves}~1: e.i.r.p.\ density of the HAPS ground station by elevation, in clear sky~\cite{R38} \\
\bottomrule
\end{tabularx}
\end{table*}

\begin{figure*}[!tp]
\centering
\includegraphics[width=0.78\textwidth]{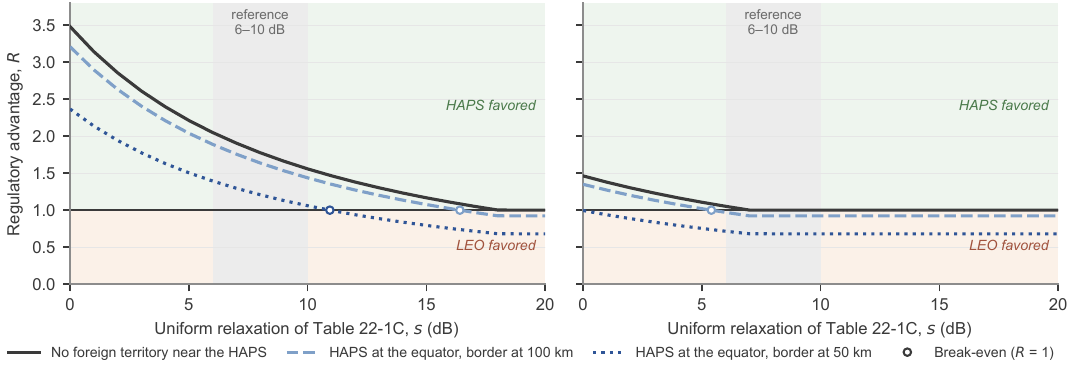}
\caption{Crossband: regulatory advantage $R$ of the HAPS, defined in (\ref{eq:case-R}), against a uniform relaxation $s$ of the epfd limits of Table~22-1C (Article~22 of the Radio Regulations)
for (a) a small and (b) a 1~m LEO terminal. Lines: no foreign territory near the HAPS, and the HAPS at the
equator with a border at 100 or 50~km. The shaded band (6--10~dB) is shown for reference only and is not a
requested value. Open circles mark where a line crosses $R=1$ (break-even).}
\label{fig:case-relax}
\end{figure*}

\begin{figure*}[!tp]
\centering
\includegraphics[width=0.82\textwidth]{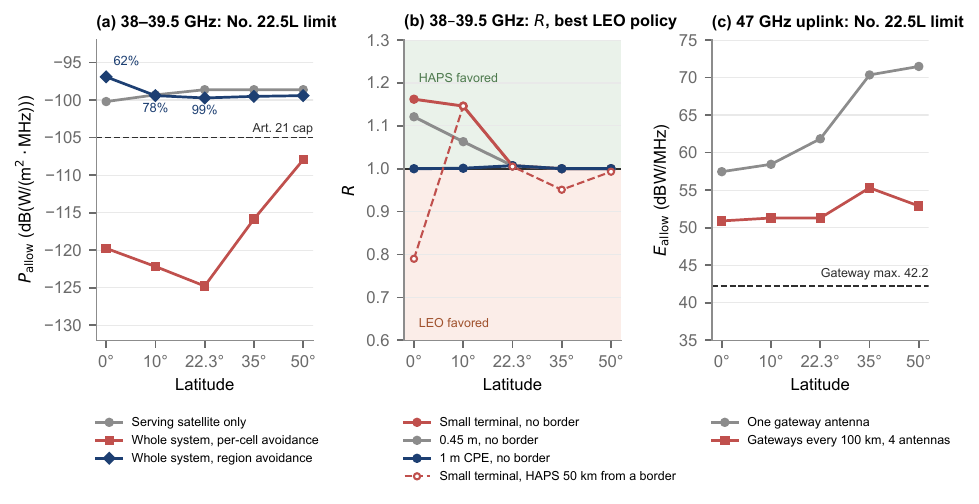}
\caption{Same band, whole LEO system. (a) 38--39.5~GHz: ground pfd allowed by No.~22.5L for the serving
satellite only and for the whole system under per-cell and 600~km region avoidance (labels: availability
under region avoidance). (b) Advantage $R$ under the LEO's best avoidance policy for each terminal, without
foreign territory near the HAPS (solid) and, for the small terminal, with the HAPS 50~km from a border
(dashed). (c) 47~GHz uplink: gateway e.i.r.p.\ density allowed for one antenna and for gateways every
100~km with four antennas each.}
\label{fig:case-agg}
\end{figure*}

\begin{table}[!tp]
\caption{Regulatory losses and advantage $R$ of the HAPS in the three comparisons}
\label{tab:case-results}
\centering\footnotesize
\begin{tabularx}{\columnwidth}{@{}>{\raggedright\arraybackslash}p{0.27\columnwidth}>{\raggedright\arraybackslash}X>{\raggedright\arraybackslash}p{0.27\columnwidth}@{}}
\toprule
Comparison & $\Pi_{\rm L}$ / $\Pi_{\rm H}$ & $R$ \\
\midrule
Crossband, current rules & 71\% (small), 32\% (1~m)/0, up to 32\% near a border & 3.5; 2.4 worst border \\
Crossband, $s=6$/10~dB & Small terminal & 2.05/1.56 \\
Same band, serving satellite & 0/0, up to 32\% near a border & 1; 0.68--1 near a border \\
Same band, whole system & 14\%/12.8\% (small, 0$^\circ$/10$^\circ$), 10.8\%/5.9\% (0.45~m), $\le$0.7\% otherwise/as above & 1.16/1.15 (small), 1.12/1.06 (0.45~m); 1.00--1.007 otherwise; 0.68--0.79 near a border at the equator \\
Same band, 47~GHz uplink & 0/0 below 28.6~dB rain fade & 0.998--1.000 \\
\bottomrule
\end{tabularx}
\end{table}

\begin{table*}[!tp]
\caption{The case placed against the axes of Sections~\ref{sec:fund} and~\ref{sec:design}}
\label{tab:case-map}
\centering\footnotesize
\begin{tabularx}{\textwidth}{@{}>{\raggedright\arraybackslash}p{0.15\textwidth}XX>{\raggedright\arraybackslash}p{0.13\textwidth}@{}}
\toprule
Element & LEO system (Art.~22; No.~22.5L in the control) & HAPS (Res.~168; Res.~122 uplink) & Where treated \\
\midrule
Protected receiver & GSO FSS earth station (downlink), GSO satellite (uplink) & The same & Section~\ref{sec:taxonomy} \\
Spatial scope & Every GSO earth station, including those inside the LEO service area & GSO earth stations on the territory of other administrations only & Section~\ref{sec:fund-crit} \\
Entry counted & The whole non-GSO system (all visible satellites) & One HAPS & Section~\ref{sec:fund-agg} \\
Form of the constraint & Statistical epfd mask over time percentages, plus 100\%-time rows; in the control, a 3\% bound on the degradation of generic GSO links & Deterministic pfd mask against the angle to the GSO arc, at maximum e.i.r.p.\ and over the station-keeping volume & Section~\ref{sec:fund-crit}, Table~\ref{tab:crit} \\
Information needed to show compliance & Ephemerides, beam patterns, reference earth-station pattern, and time statistics (Rec.\ ITU-R S.1503) & Platform position tolerance, pattern, maximum e.i.r.p., and geometry to the nearest border & Section~\ref{sec:design-info} \\
Control available to the operator & Ground pfd, arc-avoidance angle and region, and scheduling & e.i.r.p.\ back-off within the power-control range, beam and terminal placement, and platform siting & Section~\ref{sec:design-info} \\
Control not available & The rule itself: A change of Article~22 is a decision of the WRC or of a national regulator & The rule itself: Res.~168 is revised only by a WRC & Section~\ref{sec:design-layers} \\
What the result depends on & Terminal size (saturation of $\eta$), the reading of the mask, and the size of the modeled constellation & Distance and azimuth to foreign territory, latitude (plane of the GSO arc) & Sections~\ref{sec:case-cross} and~\ref{sec:case-same} \\
\bottomrule
\end{tabularx}
\end{table*}

\subsection{Setup and Metric}
\label{sec:case-setup}

Both systems serve the same area of radius 30~km with one cofrequency resource of 100~MHz. The HAPS is
System~4a of Report ITU-R F.2439~\cite{R3}: a platform at 20~km with four cofrequency beams (Rec.\ ITU-R
F.1245-3 pattern~\cite{iturf1245}) serving fixed terminals with 1~m antennas. The LEO system is a Walker
model of a 3\,236-satellite Ka-band constellation~\cite{case_FCC20102}, with a minimum elevation of
35$^\circ$ and the serving satellite chosen by elevation subject to a minimum angle $\alpha_{\min}$ from the
GSO arc. The two systems do not interfere with each other in the model; each is evaluated only against its
own GSO protection rule. The regulatory loss of system $X$ is the share of capacity its rule removes, and
the regulatory advantage of the HAPS is the ratio of what is left:
\begin{equation}\label{eq:case-R}
\Pi_X=1-\frac{C_X(\text{rule applied})}{C_X(\text{rule removed})},\qquad
R=\frac{1-\Pi_{\rm H}}{1-\Pi_{\rm L}},
\end{equation}
with $C_X=B\,\mathbb E[\eta(\gamma)]$, $\eta$ the spectral efficiency of Rec.\ ITU-R S.2131-1, Eq.~(3)
(saturating at 5.944~bit/(s$\cdot$Hz) above $\gamma=25.02$~dB)~\cite{case_S2131}, and $R>1$ meaning that the rules
favor the HAPS. $R$ is a relative regulatory capacity retention ratio comparing what each system keeps
of its own capacity under its own rule. It is not a capacity, coverage, or spectral efficiency advantage of
a HAPS over a LEO system, and absolute capacities are not compared because they mainly reflect the
architecture (four HAPS beams against one LEO beam). In the crossband comparison, the two systems also
differ in frequency, propagation, and link budget. As each loss is normalized by the capacity of the
same system without its rule, these differences cancel in $\Pi_X$ and enter $R$ only through the
saturation of $\eta$, so $R$ measures what the rules remove and nothing else. Each operator uses the best setting its rule allows: The LEO chooses the
ground pfd $P_g$, $\alpha_{\min}$, and, where relevant, a region of arc avoidance (Section~\ref{sec:case-same});
the HAPS absorbs the first 14~dB of any power cut in its power-control range at the cost of rain margin
only~\cite{R3}.

Three comparisons are made (Table~\ref{tab:case-rules}). The crossband comparison is today's situation:
LEO user links operate in the Ka band, and no LEO user link operates in 38--39.5~GHz. The two same-band
comparisons use the only bands in which HAPS and non-GSO FSS share spectrum with GSO FSS in the same
direction and serve as a control: There, the LEO rule is No.~22.5L, which limits the degradation of a
global set of generic GSO links (Resolution~770, Rec.\ ITU-R S.2157~\cite{R11,case_S2157}) instead of the
epfd itself. A LEO user downlink in 37.5--39.5~GHz is an assumption of the control.

\subsection{Crossband: LEO Ka User Links against HAPS at 38~GHz}
\label{sec:case-cross}

Under the current epfd limits of Table~22-1C in Article~22 of the Radio Regulations~\cite{case_RR}, a small LEO terminal ($G/T=10$~dB/K, with $G/T$ the ratio of receive antenna gain to system noise temperature) loses 71\% of its capacity and a 1~m
terminal ($G/T=21$~dB/K) 32\%. What binds is not the in-line exclusion near the equator but the low-percentage statistical
part of the mask: A GSO earth station sees the LEO in a far sidelobe most of the time, and the 0.9~m
reference antenna then caps the ground pfd near $-124$~dB(W/(m$^2\cdot$MHz)) at every latitude, about 19~dB below
what the small terminal would otherwise receive. The epfd sample is computed with the reference pattern of
Rec.\ ITU-R S.1428-1~\cite{case_S1428} and the mask read as a continuous curve, linear in dB against a
logarithmic time scale; checking only the knots of the table changes the loss by up to about 6~dB of pfd
and gives $R\approx2$ instead of 3.5. The HAPS loses nothing unless foreign territory lies within about
100~km. Near a border, Resolution~168 requires 12--34~dB less maximum e.i.r.p.; beyond the 14~dB
power-control range, this costs clear-sky capacity, up to 32\% at the equator with a border 50~km to the
east or west, where a foreign earth station sees the HAPS in the plane of the GSO arc. The current rules
therefore give $R=3.5$ away from borders and 2.4 in the worst case.

A relaxation of Article~22 is modeled as a hypothetical uniform increase $s$ of all limits of Table~22-1C because the
size of any change is open. Away from borders, with the LEO ground pfd $P_g=-124.2+s$~dB(W/(m$^2\cdot$MHz)), the
LEO user SNR $P_g+121.15+G/T$ in dB, and $\Pi_{\rm H}=0$,
\begin{equation}\label{eq:case-cond}
R>1\iff s<19.2~\text{dB}\quad\text{and}\quad G/T<28.04-s~\text{dB/K},
\end{equation}
where 19.2~dB brings $P_g$ to the Ka ground pfd ceiling of $-105$~dB(W/(m$^2\cdot$MHz)) used as a proxy, and the
second condition keeps the LEO SNR below the saturation of $\eta$. Figure~\ref{fig:case-relax} provides a plot of $R$
against $s$. For a small LEO terminal, $R=2.05$ at $s=6$~dB and 1.56 at $s=10$~dB, and the break-even
relaxation is at least 7.9~dB in every variant tested (spectral efficiency model, ceiling proxy, border
case) and at least 14.2~dB away from borders. For a 1~m LEO terminal, whose SNR already approaches the
saturation of $\eta$, the advantage ends at $s\approx7$~dB. If the statistical part of the mask is replaced
by performance-based criteria, $R\approx1$ away from borders and 0.6--0.97 near them because
Resolution~168 stays a hard limit at maximum power.

\subsection{Same Band: A Control}
\label{sec:case-same}

\subsubsection{Serving Satellite Only}

In 38--39.5~GHz, the No.~22.5L test convolves the rain-fade distribution of each generic GSO link
(Rec.\ ITU-R P.618-13~\cite{case_P618}) with the LEO epfd distribution, as in Attachment~1 of
S.2157~\cite{case_S2157}, and finds the largest LEO power that passes on every valid link. Counting the
serving satellite only, with $\alpha_{\min}=10^\circ$, it allows a ground pfd of $-98.6$ to
$-100.2$~dB(W/(m$^2\cdot$MHz)), above the Article~21 cap of $-105$~dB(W/(m$^2\cdot$MHz))~\cite{case_RR}, so $\Pi_{\rm L}=0$.
The HAPS cost is that of the crossband case: zero away from borders and up to 32\% near one. Hence, $R=1$
away from borders and 0.68--1 near them. In the 47~GHz uplink, neither rule binds: No.~22.5L allows a LEO
gateway of 57--71~dBW/MHz, at least 15~dB above its maximum of 42.2~dBW/MHz, and the e.i.r.p.\ limit of
Resolution~122 binds a HAPS gateway only in rain fades above 28.6~dB; $R=0.998$--1.000.

\subsubsection{The Whole LEO System}

No.~22.5L, like Article~22, applies to the epfd of the whole non-GSO system~\cite{case_RR,case_S1503}, so
the single-entry result is a lower bound on the LEO burden (Section~\ref{sec:fund-agg}). In the aggregate
model, every cofrequency cell within 600~km (121 cells of radius 30~km, reuse factor~4) is served at the
same ground pfd by its own satellite, each beam following Rec.\ ITU-R S.1528-1 \emph{recommends}~1.2 with
a near-in sidelobe level of $-25$~dB~\cite{case_S1528}. The HAPS side is unchanged because Resolution~168
applies per HAPS. With per-cell avoidance ($\alpha\ge10^\circ$ seen from the served cell), No.~22.5L now
allows only $-108.0$ to $-124.8$~dB(W/(m$^2\cdot$MHz)): Satellites that serve other cells pass in line with the
GSO dish, and their sidelobes enter its main beam. Avoiding the arc as seen from every cell within a radius
$\rho$ restores the single-entry limit for $\rho\approx600$~km, but where the GSO arc crosses the sky above
35$^\circ$ elevation, this costs availability: 38\% at the equator and 22\% at 10$^\circ$ latitude. A
smaller $\rho$ keeps availability and needs a lower pfd. Over a grid $\alpha_{\min}\in\{5,7,10\}^\circ$,
$\rho\in\{300,450,600\}$~km (50\,000 time samples at 0$^\circ$ and 10$^\circ$; 20\,000 against 50\,000 samples
changes the allowed pfd by at most 0.5~dB in the five policies rechecked, and not at all at the best
policies of the small and 0.45~m terminals), the LEO is given the policy with the smallest loss for each
terminal.

Under the abovementioned best policy (Fig.~\ref{fig:case-agg}b), $R=1.00$--1.007 at latitudes of 22.3$^\circ$ and above, and for 1~m
terminals at all latitudes. The exception is small and 0.45~m terminals at 0--10$^\circ$: Small terminals
lose 14\% and 12.8\% of their capacity ($R=1.16$, 1.15), and 0.45~m terminals lose 10.8\% and 5.9\% ($R=1.12$, 1.06).
A 1~m terminal loses at most 0.14\% at 0--10$^\circ$: It accepts a pfd 8--12~dB below the cap with full
availability and stays above the SNR at which $\eta$ saturates. With the HAPS 50~km from a border, the Resolution~168 loss
dominates at the equator ($R=0.68$--0.79). In the uplink, 508 cofrequency gateway antennas (sites every
100~km, four antennas each) still allow 50.9--55.3~dBW/MHz, at least 8.7~dB above the gateway maximum
because the narrow receive beam of the GSO satellite limits the number of gateways that add up.

\subsection{What the Case Shows}
\label{sec:case-lessons}

Table~\ref{tab:case-results} summarizes the results. Four points carry over to the rest of the survey.

\begin{itemize}
\item \emph{The advantage lies in the type of rule, not in the platform.} Across bands, the HAPS is favored
by a factor of about 3.5 because the binding part of Table~22-1C is statistical and about 25~dB stricter
than what the performance-based No.~22.5L allows. With the same physics and a performance-based LEO rule,
the two rules are close to neutral.
\item \emph{Scope matters as much as level.} Article~22 protects GSO earth stations everywhere, including in
the LEO service area; Resolution~168 protects only those abroad, but as a hard limit at maximum power. The
HAPS therefore pays only near a border, where the asymmetry turns in favor of the LEO.
\item \emph{Single-entry checks understate a constellation.} A check that does not bind for one satellite
binds for the system, and the cost depends on where the GSO arc stands in the sky. This is the aggregation
issue of Section~\ref{sec:fund-agg} seen from the regulatory side: The same criterion gives different
answers depending on the modeled extent of the interfering network.
\item \emph{The HAPS advantage depends on the outcome of the Article~22 discussion.} For small LEO terminals,
it survives a relaxation of up to about 8~dB in every variant tested. If performance-based criteria such as
No.~22.5L are extended to the Ka band, as FCC~26-26 did domestically, the advantage disappears unless
Resolution~168 also moves toward performance-based criteria.
\item \emph{In the terms of Section~\ref{sec:design}, the asymmetry is in the protection task, not in the
mechanism.} Both operators control only their own emissions and neither controls the rule; what differs
between them is the scope and the entry of the criterion (Table~\ref{tab:case-map}). Comparing mechanisms
without first fixing the protection task, the first step of Section~\ref{sec:design-flow}, would attribute
to the platform what belongs to the rule.
\end{itemize}

Two checks were made on the crossband result, which carries the largest number. The binding constraint
is the 3.9\% point of the 0.9~m mask, which the LEO meets through the far sidelobes of the reference
pattern. The allowed ground pfd ($-124.0$~dB(W/(m$^2\cdot$MHz))) and $\Pi_{\rm L}$ (71.0\%) are identical for
5\,000, 10\,000, 20\,000, and 40\,000 time samples and three independent epochs at 0$^\circ$ and
22.3$^\circ$ latitude because the binding sample lies on the sidelobe floor of the pattern and not in a
sampled tail. Reading the mask between knots as linear in dB against percentage or holding the stricter
knot value until the next knot moves $R$ between 3.36 and 3.52; only a check at the table knots alone,
with no interpolation, gives $R\approx2.0$, bound by the 71.4\% point of the 0.7~m mask.

The case has limits. The epfd computation uses our own propagation and reference patterns and a
colocated worst-case earth station, not the validation software of Rec.\ ITU-R S.1503~\cite{case_S1503},
and has not been compared against it. The other cross-border conditions of Resolution~168, namely the pfd limits that protect the fixed service (\emph{resolves}~1) and the mobile service (\emph{resolves}~3) of other administrations and the explicit-agreement distance that protects non-GSO FSS earth stations (\emph{resolves}~6), are not modeled; hence, the HAPS cost near a border is a lower bound. The Ku band
of current LEO user links is not modeled either. A LEO user downlink at 38~GHz is assumed in the control, and
interference between the HAPS and LEO systems is outside the question asked.
\section{Open Problems and Research Directions}
\label{sec:open}

The directions below are organized by the condition remaining unresolved, the design
decision its resolution would support, and the way a result would be verified. The boundaries
stated are those of the literature reviewed in Sections~\ref{sec:access}--\ref{sec:intra}:
Two-way analyses, aggregate models, robust beamforming, and joint resource allocation exist
there, and the open parts are the combinations of conditions they have not yet covered
(Table~\ref{tab:gaps}).

\begin{table*}[!tp]
\caption{Open problems of this section against the scenario groups of Sections~\ref{sec:access}--\ref{sec:intra}}
\label{tab:gaps}
\centering
\includegraphics[width=\textwidth]{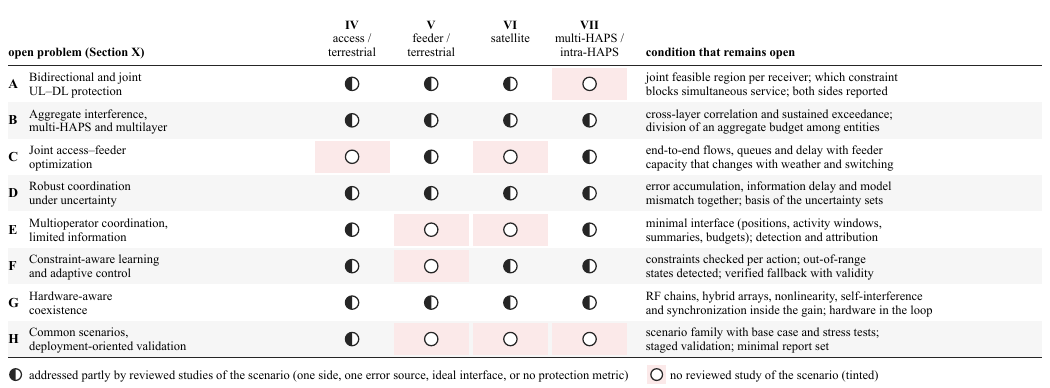}
\begin{flushleft}\scriptsize
\cH: reviewed studies of that scenario address the condition only under a restriction named in the text (one side only, one error source, an ideal interface, or no protection metric); \cN\ on a tinted cell: no reviewed study of that scenario addresses the condition. No cell is covered in full. The right column states the condition that remains open in each row; the subsections give the studies behind each cell. UL: uplink; DL: downlink.
\end{flushleft}
\end{table*}

\subsection{Bidirectional and Joint Uplink--Downlink Protection}
\label{sec:open-bidir}

Two-way analyses exist, such as the Japanese 38~GHz study, which evaluates both terrestrial and
HAPS receivers~\cite{B27}, and the WRC-19 sharing studies~\cite{S23}. However, several reviewed
studies evaluate one victim only, as the aggregate-terminal study does for the satellite
receiver~\cite{S13} and the cognitive downlink studies do for the secondary rate~\cite{S25,S29},
or compute the two directions without configuring the resources jointly. A one-way protection
result does not show that a complete service path is feasible. Three related problems are kept
apart: bidirectional coexistence protection, in which the HAPS and the other system are each
interferer and victim; joint access uplink--downlink design, in which the two HAPS access
directions are configured together; and the duplex crosslinks that arise under particular
transmit--receive configurations (Section~\ref{sec:fund-dup}).

The central question is whether both sides' minimum service requirements and protection
constraints can be met at once and, when not, which direction and which constraint prevent it.
Two further questions follow: how service continuity is kept, with switching and control cost
counted, when uplink and downlink use different association, power, or resource policies, and
whether a protection measure in one direction moves interference or capacity pressure to the
other, including through a change of duplex state. A joint feasible region defined per receiver,
with explicit feasibility assessment and identification of the constraints that prevent
simultaneous service, is the natural object; direction-specific association with joint resource
allocation and duplex coordination are the design variables; and trade-off frontiers that expose
both sides' gains and losses, rather than a single weighted objective value, are the form of the
result. Where the region is empty, frequency partitioning, service degradation, and deployment
change are the alternatives to compare. Validation compares against one-direction optimization,
fixed association, and fixed duplexing, and reports, where applicable, both sides' uplink and
downlink service metrics, constraint violations, and resource cost separately.

\subsection{Aggregate Interference in Multi-HAPS and Multilayer Networks}
\label{sec:open-agg}

Aggregate models exist for platform populations~\cite{O6,O31}, terminal populations~\cite{S13},
and satellite constellations, the last including the residual aggregate outside an exclusion
circle~\cite{S57}. They differ in the visible source set, activity, spatial distribution,
and beam direction they assume, and crosslayer correlation and sustained exceedance are
covered thinly. Three objects are distinguished: the sum of several sources at one instant, the
time series of interference, and several victim receivers affected at once.

The first question is under which spatial, activity, and beam-correlation conditions the
interference tail shifts from single-source dominance to collective exceedance, and how
synchronized scheduling, shared traffic hot spots, platform formations, and common weather move
that boundary. The second is how exclusion regions should be sized and updated when the residual
aggregate outside them remains significant, and how a total aggregate budget is divided among
platforms, gateways, satellite systems, and operating entities. The third is how exceedances of
equal probability but different duration differ in their effect on service. Spatial models with
activity, beam, and power marks can state the correlation explicitly; linking orbit, platform
motion, and traffic scheduling to the interference computation produces the time series;
rare-event sampling estimates low-probability exceedance efficiently if its reliability is
checked; and conditional analysis separates the strong-source and the many-source regimes.
Validation compares at least independent and correlated activity, checks the convergence of the
aggregation region, the visibility cutoff, and the source count, and reports interference
quantiles, exceedance probability, and duration with confidence intervals rather than mean
interference alone.

\subsection{Joint Access--Feeder Coexistence Optimization}
\label{sec:open-af}

A joint configuration of access and backhaul resources exists in the reviewed literature for a
mixed RF and free-space optical architecture~\cite{O11} and for same-band backhaul and access
transmission~\cite{N4}; the ground gateway feeder and the satellite backhaul remain different
architectures. What these designs do not yet cover is the end-to-end path: Traffic flows and
queues couple the access and feeder decisions; hence, raising each segment's rate separately
does not represent flow conservation, delay, or loss. Switching and weather make the available
feeder capacity vary in time through gateway switching, rain compensation, or an RF/optical
transfer, each of which also changes the external interference state
(Section~\ref{sec:feeder-avail}). The reviewed feeder studies evaluate these states for
protection or link budget but not for the delivered traffic~\cite{R46,B29}. Access-side
association and offloading can make the feeder the new bottleneck, and asymmetric uplink and
downlink traffic needs a resource ratio that neither segment fixes alone. A joint design is
evaluated on the traffic it delivers and on external protection together, with an
end-to-end model of flows, queues, and link service, a layered treatment of long-term gateway
configuration, medium-term association and short-term scheduling, and state-dependent modeling
of weather and switching. Validation compares separate optimization, fixed partitioning, and
joint design and reports delivered throughput, delay distribution, loss or rejection,
availability, and external protection. The minimum of two segment rates stands for the end-to-end
capability only when the simplifying conditions that justify it hold.

\subsection{Robust Coordination under Uncertainty}
\label{sec:open-robust}

Pointing error~\cite{S13}, CSI error~\cite{N6}, and platform rotation or front-to-back
limits~\cite{N1} are each treated in the reviewed studies; however, single-error analyses do not cover
error accumulation, information delay, and model mismatch together, and the error distributions
and uncertainty sets themselves need a basis. The questions are which errors most readily change
the dominant path or destroy a null; whether platform position, attitude, CSI, and antenna
errors are correlated; how the protection margin varies with measurement accuracy, update period,
and prediction horizon; which representation of unknown terrestrial load is supported by the
available measurements and operational dynamics; and how a configuration that remains feasible
under the stated uncertainty assumptions is recovered when a prediction fails.

Four routes apply under different conditions and can be combined. Set-based robust design suits
a credible error range with an emphasis on protection within it and states the basis and the
conservatism of the set. Chance constraints suit cases evaluated on a stated probability with a
credible statistical model and state the distribution, the sample size, and the
probability-estimation error. Distributionally robust design suits limited data with an
uncertain distribution for which a justified ambiguity set can be built and states the set
construction and the out-of-sample behavior. Predictive control suits geometry or load with
predictable dynamics and periodic updates and states model error, solution delay, and recursive
feasibility. Validation tests single and combined errors, nominal and mismatched distributions,
and timely and delayed updates and reports the protection margin, the service loss, and the
recovery after a failure.

\subsection{Multioperator Coordination and Limited Information Sharing}
\label{sec:open-ops}

Physical interference models for neighboring HAPS systems exist~\cite{O2,O7,O29}; however, the
operator identity, sharing authority, and coordination interface are mostly not stated
(Section~\ref{sec:intra}), and a joint optimum obtainable by one controller is not thereby an
operating agreement acceptable to independent systems (Section~\ref{sec:design-info}). One
interface design already exists as a starting point: the exchange of interference model
parameters in place of precoding matrices in~\cite{A21}.

The questions are which transmitters, frequencies, beams, and scheduling actions each party
controls and how a protection obligation becomes a measurable budget, boundary, or action rule;
which information must be disclosed and which can be replaced by statistics or interference
summaries, and how exceedance is detected and attributed without the counterpart's full internal
state; and how efficiency, fairness, and willingness to participate are handled together when
resource demands are asymmetric. A minimal information interface of positions, activity windows,
interference summaries, and budget margins is the first object of study; the technical
feasibility constraints are kept separate from the resource negotiation; game, bargaining, or
mechanism models apply where distinct interested parties exist; and shared control, limited
negotiation, and fully autonomous avoidance are compared as organizational forms. Mandatory
protection constraints remain distinct from negotiable resource allocations and economic
incentives. Validation checks physical protection, resource efficiency, participation, the
volume of disclosed information, and the protocol overhead separately; a model that assumes
truthful reporting says so, and a study of strategic reporting verifies its incentive
conditions separately.

\subsection{Constraint-Aware Learning and Adaptive Control}
\label{sec:open-learn}

Learning-based control in the reviewed literature reports resource allocation gains for
backhaul--access beamforming~\cite{N5,N6} and satellite uplink scheduling~\cite{S45}, with
validation limited to sum rate or user satisfaction in the simulated scenarios and, in the latter,
no satellite-side metric. An average reward does not show that protection constraints are met,
and the training distribution, online observation, decision delay, and fallback process can
change the outcome.

Three questions organize the direction: (i) which constraints can be checked before each action is
executed and which only statistically, and whether exploration and online updating introduce
unacceptable interference; (ii) how a policy recognizes that unknown load, user distribution, weather,
or platform motion lies outside its training range, and whether inference, state acquisition, and
execution delay invalidate the action; and (iii) how the policy refuses or degrades service when
protection and service objectives cannot both be met. Known resource and emission constraints
can be written into the action space or a feasibility check; learning can approximate costly
decisions while an independent module checks the critical constraints; uncertainty estimation,
change detection, and bounded online updating can be combined; and a verified conservative
configuration can serve as fallback with stated trigger and recovery conditions. The fallback
must have a stated validity range: If no configuration satisfies the protection constraints, the
controller restricts or suspends the affected transmissions and reports the resulting service
loss. The effect of an action projection or checking module depends on its own model and
information and does not by itself establish zero violation in the real system. Validation
compares against fixed planning, simple adaptation, heuristics, and suitable optimization
baselines under the same information and reports the frequency, magnitude, and duration of
constraint violations together with training samples and cost, online delay, signaling overhead,
and the service loss during fallback.

\subsection{Hardware-Aware Coexistence}
\label{sec:open-hw}

Antenna patterns and pointing error~\cite{S13,A21}, panel configuration~\cite{O8}, and
front-to-back limits~\cite{N1} appear in the reviewed studies; however, ideal arrays, ideal channel
estimation, and ideal cancellation can overstate the gain. Digital algorithmic capability, RF
implementation capability, and platform operating limits are three different things. The
questions are as follows: (i) How does a limited number of RF chains and hybrid beamforming architectures bound
simultaneous service, nulling, and reuse? (ii) How do amplitude and phase error, finite precision,
mutual coupling, and wideband effects change the main lobe and sidelobes? (iii) How do amplifier
nonlinearity and operating point changes affect out-of-band leakage and the guard band needed?
(iv) How do residual self-interference and receiver dynamic range bound the usable transmit power when
one platform transmits and receives at once (Section~\ref{sec:intra-cross})? (v) How does
synchronization error across nodes affect joint transmission, reception, and cancellation? (vi) Do
computation, power, and thermal limits bound the update rate and the processing scale?
Measured or calibrated patterns, RF error, and residual interference models belong in the design;
array architecture, RF chains, power operating point, and resource policy are chosen jointly;
channel estimation, control delay, and the suppression chain are verified with hardware in the
loop; and ideal models, constrained implementations, and measurements are compared to locate the
main loss. Validation reports wanted gain, null depth and bandwidth, sidelobes, out-of-band
leakage, residual interference, power consumption, and processing delay, and keeps antenna
count, channel rank, realizable null count, and delivered stream count as separate quantities.

\subsection{Common Simulation Scenarios and Deployment-Oriented Validation}
\label{sec:open-scen}

Studies in the same band can differ in endpoints, antenna patterns, traffic activity, reference
bandwidth, and time percentage. Thus, differing results do not necessarily mean conflicting methods; the
difference may come first from the problem definition (Section~\ref{sec:fund-eval}). A minimal
scenario report set makes the definition visible (Table~\ref{tab:open-report}). A study that
evaluates one direction states that scope; parameters a source does not state are not inferred
to complete the table.

\begin{table}[!tp]
\caption{Minimal scenario report set for coexistence studies}
\label{tab:open-report}
\centering\footnotesize
\begin{tabularx}{\columnwidth}{@{}>{\raggedright\arraybackslash}p{0.27\columnwidth}X@{}}
\toprule
Item & Minimum information \\
\midrule
Entities and paths & Interfering transmitter, victim receiver, wanted link or observed function \\
Spectrum and duplexing & Frequency range, bandwidth, overlap relation, simultaneous transmit--receive condition \\
Deployment and motion & Altitude, position, coverage, sites, trajectory and attitude assumptions \\
Antennas and propagation & Both-end patterns, pointing, polarization, loss, weather, and correlation \\
Activity and aggregation & Source count, spatial distribution, traffic load, scheduling, aggregation scope \\
Protection basis & Metric source, reference bandwidth, time percentage, spatial location, single-entry or aggregate \\
Control and information & Controllable nodes, input information, errors, update period, exchange interface \\
Resource budget & Bandwidth, power, antennas and RF chains, feeder and computing resources \\
Outputs and reproducibility & Both sides' performance, constraint violations, overhead, random seeds, parameter files \\
\bottomrule
\end{tabularx}
\end{table}

A family of common scenarios serves comparability better than a single ``standard scenario.''
Four classes cover the reviewed material: HAPS access links with terrestrial mobile and fixed
systems; HAPS feeder links with terrestrial fixed and mobile systems; HAPS with satellite
services; and multi-HAPS and intraplatform reuse. Each holds a base configuration and a few
stress tests (high load, strong coupling, pointing error, delayed updates, or enlarged
aggregation). Common scenarios raise comparability; they do not stand for configurations
endorsed by a standards body. Validation then proceeds in stages, from analytical bound checks
through link- and system-level simulation to hardware in the loop and field trials, each stage
answering a different question and stating how parameters and errors pass to the next. A trial
on a substitute platform states its differences from the target HAPS in altitude, angular
distribution, propagation, motion, and payload; a single ground or low-altitude trial does not
extrapolate to stratospheric performance. Reports distinguish simulated assumptions,
experimentally verified components, and unavailable inputs, so that readers can assess the
deployment conditions supported by the evidence.

The value of future work on these directions lies in which key assumptions it removes, which
executable interfaces it adds, and what new evidence of protection and service it provides.

\section{Conclusion}
\label{sec:conclusion}

The dominant interference path in HAPS coexistence is determined by the transmit and receive roles,
antenna coupling at both ends, simultaneous activity, and aggregation scope, not by the band
or distance alone. In wide-area access, platform radiation and the
aggregate of ground transmitters reach different victims. In directional feeder links and
satellite-related paths, the pointing of both ends and the direction of the transmit and receive
frequencies fix where the strong coupling lies. In multiplatform and intraplatform reuse, the
set of active links and the spatial resolvability of the arrays bound the gain that reuse can
deliver. Every sharing conclusion binds a specific transmitter, a specific victim
receiver, and that receiver's wanted link and is not extended from one path to the whole system.

The availability of a sharing mechanism rests first on the protection requirement and
control authority. A receive performance metric and a transmit-side constraint bound different
objects; a single-entry result does not replace an aggregate assessment, nor an average
performance the time or probability basis a criterion prescribes; and a receive-processing gain
does not by itself meet an applicable radiation limit. Mechanism selection weighs the
protected receiver, controllable nodes, and obtainable information together, and a
performance gain demonstrated in one scenario is not a compatibility proof in another.

Three principles transfer across the scenarios. Deployment planning and operational control are
combined: The basic coupling and the feasible resource range are identified first, and the gain
of dynamic adjustment is evaluated within them. Protection and traffic delivery are evaluated
jointly: The relevant victims, access and feeder bottlenecks, and bandwidth, power, and
coordination overhead are checked together. The depth of coordination follows the information and
hardware actually available: The gain of ideal joint processing is read together with state
updates, errors, synchronization, and processing location. What transfers is these judgments,
not a particular separation distance, reuse factor, or improvement percentage.

The direction that follows is to move further, from compatibility analysis under specified
geometry and single links toward system design that simultaneously considers multisource aggregation,
bidirectional service, access--feeder coupling, and limited coordination interfaces;
multiplatform and joint studies already exist, and the next step is bringing their conditions
together under stated protection requirements. Progress should be demonstrated as continuous service
delivery under explicit protection conditions, using the information actually obtainable and the
payload capability actually realizable, with comparable simulation and deployment-oriented
validation that states the boundary within which the result applies. This survey offers a common
basis for understanding interference paths, explaining sharing conditions, and choosing
among design schemes; it does not claim that the coexistence problems themselves are solved.

\FloatBarrier
\bibliographystyle{IEEEtran}
\bibliography{refs_submit}
\end{document}